\documentclass[acmsmall,screen]{acmart}

\setcopyright{none}                                  % no copyright statement
\renewcommand\footnotetextcopyrightpermission[1]{}   % no permission/copyright footnote

\usepackage[T1]{fontenc}
\usepackage{graphicx}
\usepackage[inline]{enumitem}
\usepackage{xcolor}
\usepackage{amsmath}
\usepackage{wrapfig}
\usepackage{listings}
\usepackage{mathpartir}
\usepackage{mathtools}
\usepackage{pftools}
\usepackage{booktabs}
\usepackage{longtable}
\usepackage{array}
\usepackage{ragged2e}
\usepackage[capitalise]{cleveref}
\usepackage[most]{tcolorbox}

\usepackage[normalem]{ulem}

\usepackage{tikz}
\usetikzlibrary{positioning}

\usepackage{definitions}

\begin{document}

\title[Automatic Induction-Reduction for Concurrent Object Proofs]{Automating Induction-Reduction for Concurrent Object Proofs}

\author{Mihai Nicola}
\orcid{0000-0003-0204-1626}
\affiliation{%
  \institution{Stevens Institute of Technology}
  \city{Hoboken}
  \country{USA}
}
\email{lnicola@stevens.edu}

\author{Constantin Enea}
\orcid{}
\affiliation{%
  \institution{Ecole Polytechnique, LIX}
  \city{Paris}
  \country{France}
}
\email{cenea@lix.polytechnique.fr}

\author{Eric Koskinen}
\orcid{0000-0001-7363-634X}
\affiliation{%
  \institution{Stevens Institute of Technology}
  \city{Hoboken}
  \country{USA}
}
\email{eric.koskinen@stevens.edu}

\author{}

\begin{abstract}
% Problem
A principal challenge in reasoning about concurrent objects is to develop an intuitive correctness argument that nonetheless applies to unboundedly many threads.
Two key strategies for tackling this unbounded domain are induction (e.g. over a trace or over threads) and Lipton's reduction (re-ordering a trace based on commutativity)
and recent works are increasingly incorporating both strategies.

%It would be appealing to combine the powers of these strategies but, to date, those combinations have been somewhat ad hoc.

In this paper we integrate induction over traces with unbounded left/right reductions at each step, and show how to reduce this combination to standard building blocks: Hoare logic and contextual commutativity, along with a few automaton operations.
The upshot is that concurrent object proofs can be organized around a few user-provided scenarios written as ``induction-reduction'' steps or ``IRSteps'' (which extend to unbounded thread interleaving) and, through new proof rules, they can be automatically verified. 
We implemented a prototype tool that automatically verifies all of the semantic and syntactic conditions and show that IRSteps reduce reasoning about difficult concurrent objects (e.g. the Michael-Scott Queue, the Hendler {\it et al.} Elimination Stack, the Harris {\it et al.} RDCSS, the SLS Reservation Queue) to a few intuitive canonical executions.

\end{abstract}

\maketitle              % typeset the header of the contribution

\section{Introduction}
\label{sec:intro}

Lock-free concurrent implementations of standard abstract data types, often called ``concurrent objects'', leverage efficient hardware primitives for performance. Formalizing their correctness proofs, e.g., establishing the standard linearizability property~\cite{DBLP:journals/toplas/HerlihyW90}, continues to be challenging and requires substantial effort. 

A large and successful body of work tackles such proofs using program logics like Owicki-Gries~\cite{DBLP:journals/cacm/OwickiG76},
Rely/Guarantee~\cite{DBLP:conf/ifip/Jones83}, or extensions of concurrent separation logic~\cite{DBLP:journals/tcs/Brookes07,DBLP:journals/tcs/OHearn07}. These logics are powerful and highly developed: they enable thread-local reasoning, wherein the effects of threads are captured in state invariants, and provide expressive mechanisms, e.g., additional ghost variables, to track the relative order between steps of different threads when necessary.

In this paper, we pursue a complementary direction, inspired by a different style of reasoning. The informal proofs or intuitive arguments accompanying these implementations (typically in the distributed computing literature) establish global properties---e.g., invariants or trace properties---by explicitly analyzing the orders in which steps of concurrent threads can interleave. Such analysis stays tractable because it silently relies on a reduction argument: only certain ``canonical'' orderings are considered, while the rest are implicitly treated as equivalent because of commutativity arguments. Consider, for instance, a scenario of the~\citet{DBLP:conf/podc/MichaelS96} queue (paraphrasing~\citet{TAOMPP}): many threads read concurrently, one enqueuer takes a read path that finds the tail pointer outdated and then succeeds at a compare-and-swap (CAS), causing the others' CASs to fail. This description fixes no order among the concurrent reads or among the failed CASs, since these steps commute. It even permits reading the failed CASs as occurring immediately after the successful one: a failed CAS that actually occurs later in the execution can be commuted left, past intervening steps, to directly follow the CAS that caused it to fail.

Proofs based on program logics can also rely on commutativity-based reduction arguments to simplify assertions, but these arguments are mostly limited to a local form of Lipton's reduction~\cite{DBLP:conf/popl/Lipton75}, which makes it possible to soundly assume that certain sequences of steps of a single thread execute without interruption (as an atomic section)~\cite{DBLP:conf/cav/HawblitzelPQT15,DBLP:conf/popl/ElmasQT09,DBLP:conf/esop/GangamreddypalliEQ26}. In contrast, the informal proofs mentioned above use a more global form of reduction that concerns interleavings between steps of multiple threads (see the example above).

Recent work~\cite{DBLP:journals/pacmpl/EneaK24} formalizes such global reductions, introducing a small context-free ``quotient language'' for describing the set of canonical interleaved executions, e.g., by arranging the actions of any number of threads into a small number of canonical patterns. As a result, the whole set of executions of a concurrent object can be described as a relatively small collection of ``scenarios'' that more closely resemble the intuitive, operational correctness arguments given by algorithm designers. That work, however, provides no clear path to automation, leaving users to write \emph{ad hoc} proofs.

To make this concrete, consider our running example: the lock-free concurrent counter of Fig.~\ref{fig:counter},
%\begin{figure}[t]
\begin{wrapfigure}[12]{r}[7pt]{5.1cm}
\vspace{-4mm}
\begin{minipage}[t]{0.4\textwidth}
\begin{lstlisting}[xleftmargin=-1.0ex,numbers=none]
int increment() {
 while (true) {
   int c = ctr;
   if (cas(ctr,c,c+1)) return c;
  } }

int decrement() {
 while (true) {
  int c = ctr;
  if (cas(ctr,c,c-1)) return c;
 } }
\end{lstlisting}
%\end{lstlisting}
%\end{minipage}\\
%\begin{minipage}[t]{0.4\textwidth}
%\begin{lstlisting}[xleftmargin=-1.0ex,numbers=none]
\end{minipage}
\vspace{-5mm}
\caption{Lock-free concurrent counter}
%; both methods return the previous value of \code{ctr}. Each method retries reading \code{ctr} and updating it with a compare-and-swap \code{cas(ctr,c,c')}, which atomically assigns \code{c'} to \code{ctr} and returns \emph{true} if \code{ctr} still equals \code{c}, and otherwise leaves \code{ctr} unchanged and returns \emph{false}.
\label{fig:counter}
\end{wrapfigure}
%\end{figure}
whose \code{increment} and \code{decrement} methods each read a
shared variable \code{ctr} and attempt to update it with a CAS, retrying on failure. Modulo commutativity, every interleaved execution of the counter collapses to a canonical sequence of fragments we call \emph{layers}: in each layer, many threads read \code{ctr} concurrently, then one increment or decrement succeeds its CAS, and immediately afterward all the threads that read \code{ctr} earlier fail theirs. Reasoning about correctness then reduces to analyzing this \emph{quotient} set of executions rather than every interleaving; for the counter, for instance, linearizability follows because each such layer has the same net effect as a single atomic increment or decrement.

The main contribution of this paper is an automatable \emph{induction-reduction} scheme for establishing the soundness of such quotient sets, i.e., that every execution is equivalent, modulo reorderings of commutative actions, to one in the quotient set. Induction-reduction combines two ingredients: a \emph{reduction}, which rearranges commutative actions to bring an execution closer to the canonical form defining the quotient, and an \emph{induction} over the occurrences of a chosen action, which applies such a rearrangement repeatedly---once for each occurrence. Induction is essential because an execution may contain unboundedly many threads and steps, so these reorderings must be applied an unbounded number of times.

Our scheme realizes this idea through a collection of \emph{Induction-Reduction Steps} (IRSteps). Each IRStep captures a single inductive proof that soundly reorders commutative actions around each occurrence of a chosen induction action, and thus reads as a lemma. Composing several of them---subject to side conditions presented later---builds a stronger, still-sound reduction, i.e., one that yields a smaller set of executions. For the counter, four IRSteps suffice: two \emph{atomic} IRSteps, inducting over the successful CASs, group each successful read--CAS--return into an atomic block, and two \emph{cooperative} IRSteps arrange the reads and failed CASs of the remaining threads around the successful update that caused their failure. Their composition reduces every interleaved execution of the counter to a sequence of layers, i.e., to the quotient above. We develop this example in full in Sec.~\ref{sec:ov}.

\smallskip
\noindent
{\bf Challenges and Contributions.} 
Turning induction-reduction into an automated method raises two main challenges: expressing induction-reduction arguments in a form that supports sound composition, and validating each argument automatically, without reasoning directly about unboundedly many threads. Our contributions address these challenges and demonstrate the resulting method:

1. \emph{Induction-Reduction.} (Sec.~\ref{sec:irspecs}) We define schemas for induction-reduction in the form of IRSteps. IRSteps come in two classes: \emph{atomic} (\textsf{atom}) IRSteps, which group a single thread's steps into an atomic section, and \emph{cooperative} (\textsf{coop}) IRSteps, which group the steps of other threads around such a section. We show that a collection of IRSteps can be \emph{composed} together in a calculus that applies a series of IRStep reduction steps following a precedence order (an \textsf{atom} step before the \textsf{coop} steps that use its block as anchor).
%(such as an \textsf{atom} step occurring before a corresponding \textsf{coop} step). 
Finally, we define \emph{orthogonality} of IRSteps to prevent them from ``competing'' with each other, and \emph{coverage} to ensure enough IRSteps have been provided to cover all paths of the object's implementation.

% \red{not a unique quotient, but coverage/orthogonality ensures:}
% \red{minimal model (like a quotient) that is trace equivalent with the original}

2. \emph{Proof rules.} (Sec.~\ref{sec:proof-rules}) Validating an IRStep involves reasoning about the behavior of unboundedly many threads. We introduce proof rules for \textsf{atom} and \textsf{coop} IRSteps that reduce induction-reduction to automation-friendly primitives: Hoare logic, contextual commutativity (commutativity conditioned on a thread's local context), predicate transformers, and syntactic conditions reducible to finite-state automata operations.
%In addition, the proof rules can also be used to \emph{derive} a canonical description of the set of all interleavings of an object that in general, over-approximates a sound reduction.

% \red{cut:} Roughly, the proof rules identify contexts as Hoare triples $\{B\} \kAnc \{B'\}$ around the anchor $\kAnc$, and commutativity conditions that $\kMovR$ can ``big-step'' commute~\cite{DBLP:journals/pacmpl/FarzanM24} to the right up to context $B$, and that $\kMovL$ can commute to the left up to context $B'$. Finally, we show that the other conditions above (bijection, orthogonality, and coverage) can be described as purely syntactic automaton/language queries involving inclusion/intersection/etc.}

% \red{we assume base facts (pair-wise action stuff) - build execution equivalence on top of that up to a Context.}
% \red{bijection - sound checkable formulation (i) and (ii).} 
% \red{orthog - IRSteps don't interfere with each other.}
% \red{coverage - method implementation is contained in the starred-union.}

3. \emph{Implementation and user-interactivity.} (Sec.~\ref{sec:impl}) We provide an end-to-end automated prototype \Tool{}, written in OCaml, that takes a concurrent object implementation and user-provided IRSteps, and validates all semantic obligations by translating them into queries to the Veracity commutativity verifier~\cite{DBLP:journals/pacmpl/ChenFKP22} and all syntactic obligations by translating them to automaton queries dispatched to libmata~\cite{libmata}. Failed checks guide the user: \Tool{} reports paths of the implementation not yet covered by any IRStep, pairs of IRSteps that are not orthogonal, and movers that do not commute far enough and call for finer-grained IRSteps.
%\Tool{} constructs the necessary automata in OCaml, and uses \texttt{libvata}~\cite{libvata} to perform automaton operations/queries, and CVC5~\cite{DBLP:conf/tacas/BarbosaBBKLMMMN22} to generate counterexample paths.

% NO-suffix closure, prefix closure, intersection, emptiness
% NF- containment.
% BI- construction of Any.a.Any, containemnt, intersection, emptiness.
% Cov- starred union, containment.

4.  \emph{Evaluation.} (Sec.~\ref{sec:cases}) Finally, we provide an evaluation showing that IRSteps reduce reasoning to a canonical representation for a variety of notorious concurrent objects (including the Michael-Scott queue~\cite{DBLP:conf/podc/MichaelS96}, Treiber's Stack~\cite{IBMTR:Treiber86}, the Hendler {\it et al.}~Elimination Stack~\cite{DBLP:conf/spaa/HendlerSY04}, the Harris {\it et al.}~Restricted Double-Compare, Single-Swap (RDCSS)~\cite{DBLP:conf/wdag/HarrisFP02} and the Scherer-Lea-Scott Reservation Queue~\cite{Scherer2006}). We discuss user-interactivity on the MSQ and report that \Tool{} can validate all of the 9,379 semantic and syntactic conditions from across all those objects' IRSteps within a few minutes.

% \smallskip
% \emph{Limitations.} \Tool{} implements the key checks for orthogonality, some notion of bijection described later, and coverage which are new aspects of the theory and assumes that users provide left/right movers that commute up to the post/pre (resp.) contexts of each anchor. Checking those commutativity conditions can be accomplished with known techniques/tools (e.g. ~\cite{DBLP:journals/pacmpl/ChenFKP22,DBLP:conf/atva/ChenFNPBK23}). We thus leave integration with those tools to future work and instead manually provided the necessary contexts for the case studies (see Apx.~\ref{apx:contexts} of the supplement).

\smallskip
\emph{Supplement.} Included with the supplement is the Appendix as well as the source code of our prototype tool \Tool{}, which we plan to submit for artifact evaluation and to release publicly.

\section{Overview}
\label{sec:ov}
% NOTE: New Overview holding the running example moved out of the intro.
% The old (duplicated) Overview still follows below, left untouched per request.
% When deleting it, reconcile labels (sec:overview, eq:quotient, ln:*) with this section.

We now develop the counter of Fig.~\ref{fig:counter} in full, showing how four IRSteps capture its unboundedly many interleavings.

\subsection{From unbounded interleavings to a layered quotient}
\label{sec:ov-quotient}

The executions of the counter are interleavings of an arbitrary number of increment and decrement invocations from an arbitrary number of threads. Recall from the introduction that, modulo commutativity, they reduce to a quotient set whose elements are sequences of layers. To formalize this quotient, we represent counter methods as Kleene Algebra with Tests (KAT) expressions, with a symbol for each atomic statement and the CAS operation split into two cases depending on success:
\[\begin{array}{l}
\left(\mcodesym{c:=ctr}{R} \;
(
 \mcodesym{cas(ctr,c,c+1)/true}{I} \;
 \mcodesym{return c}{X}
\;+\;
  \mcodesym{cas(ctr,c,c+1)/false}{F} 
)\right)^*\\
\left(\mcodesym{c:=ctr}{S} \;
(
 \mcodesym{cas(ctr,c,c-1)/true}{D} \;
 \mcodesym{return c}{Y}
\;+\;
  \mcodesym{cas(ctr,c,c-1)/false}{G} 
)\right)^*
\end{array}\]
Above we have given shorthand names for each symbol such as $R$ for \code{c:=ctr}. We intentionally distinguish between identical statements occurring in different program locations (e.g. $R$ versus $S$). 

The quotient set can be written as the following KAT expression:
%\left((R+S)^* (RIX) (F+G)^* \;\;+\;\; (R+S)^* (RDX) (F+G)^*\right)^*
\begin{align}\label{eq:quotient}
\left((R+S)^* (RIX + SDY) (F+G)^*\right)^*.
\end{align}

Reading this expression from the inside out, each layer $(R+S)^* (RIX + SDY) (F+G)^*$ begins with a block $(R+S)^*$ of concurrent reads by increment and decrement threads, followed by exactly one successful operation---a complete increment $RIX$ or decrement $SDY$---and then a block $(F+G)^*$ of failed CASs from the threads that read \code{ctr} earlier. The outer Kleene star concatenates such layers into a complete execution.

The principal benefit of quotients is that reasoning about correctness can be reduced to analyzing only executions in the quotient. Every layer contains exactly one successful CAS---the increment's $I$ or the decrement's $D$---which is the only step that modifies \code{ctr}; the surrounding reads ($R$, $S$) and failed CASs ($F$, $G$) leave it unchanged. Each layer thus has the same effect as a single atomic increment or decrement, with the successful CAS as linearization point, and Sec.~\ref{sec:ov-lin} turns this observation into a proof that the counter is linearizable w.r.t. an \emph{atomic} specification in which each method updates the counter in one indivisible step.

We now show how to establish the soundness of this quotient (that every interleaved execution is equivalent, modulo commutativity, to one of its layer sequences) through induction-reduction.

Each IRStep has the form $(\indAct, \mathrm{atom}/\mathrm{coop}(\kMovR \triangleright \kAnc \triangleleft \kMovL))$ and denotes \emph{an induction together with a reduction applied at each inductive step}:
(i) $\indAct$ is an \emph{induction action} (or a set of actions, for cooperative IRSteps) that may be taken by unboundedly many threads; the induction proceeds over its occurrences;
(ii) the tag $\mathrm{atom}$ or $\mathrm{coop}$ fixes the kind of reduction: $\mathrm{atom}$ forms atomic sections within a single thread, whereas $\mathrm{coop}$ forms ``layers'' of optimistic concurrency in which several threads attempt an update but only one succeeds;
(iii) at each step $k$ of the induction---the $k$th occurrence of $\indAct$---the reduction is given by three KAT expressions: an anchor $\kAnc$ of actions that stay in place, actions $\kMovR$ that may move right up to the anchor, and actions $\kMovL$ that may move left up to it.
A \emph{bijection} side-condition ensures that each occurrence of the induction action pins down exactly which step sequences (matching $\kAnc$, $\kMovR$, or $\kMovL$) are handled at that step. Separate proof rules state when these reorderings are sound and how IRSteps compose.

An IRStep can thus be read as an \emph{operator on sets of traces} that returns a smaller set (i.e., a reduction). For the counter, we use four:
\[\begin{array}{llllll}
\alpha_{incS} &\equiv& (I, \mathsf{atom}(R \triangleright I \triangleleft X)), 
&\alpha_{incF} &\equiv& (\{I,D\}, \mathsf{coop}(R \triangleright (RIX+SDY) \triangleleft F)), \\
\alpha_{decS} &\equiv& (D, \mathsf{atom}(S \triangleright D \triangleleft Y)), 
&\alpha_{decF} &\equiv& (\{I,D\}, \mathsf{coop}(S \triangleright (RIX+SDY) \triangleleft G)).
\end{array}\]
% It turns out that
% \emph{any} arbitrary interleaved execution $\varepsilon$ of unboundedly many threads concurrently acting as the Counter can be reduced to a simple canonical form by using these four IRSteps. 
The first IRStep, $\alpha_{incS}$, inducts over each occurrence $I_k$ of an increment's successful CAS operation \codesym{cas(ctr,c,c+1)/true}{I}. At step $k$ it moves the matching read $R$ right up to the anchor $I_k$ and the matching return $X$ left up to it, so that every successful increment's read-CAS-return is grouped together. The second, $\alpha_{decS}$, does the same for decrements' successful CASs.
%grouping each $S_k \triangleright D_k \triangleleft Y_k$. 

What remains are the iterations that \emph{fail} their CAS because another thread succeeded---now grouped as $RIX$ or $SDY$. The $\mathsf{coop}$ IRStep $\alpha_{incF}$ handles failed increments: inducting over the successful $I$ (or $D$) in these groups, at step $k$ it moves each failed thread's read $R$ right and its failure $F$ left, up to the anchor $(RIX)_k$ or $(SDY)_k$; the bijection condition guarantees this is well-defined. Symmetrically, $\alpha_{decF}$ moves failed decrements' reads $S$ right and failures $G$ left, up to each $(RIX)_k$ or $(SDY)_k$.
The two cooperative IRSteps share the anchor $RIX+SDY$ and their movers commute pairwise ($R$ with $S$, $F$ with $G$); they are therefore merged into a single IRStep $(\{I,D\}, \mathsf{coop}((R+S) \triangleright (RIX+SDY) \triangleleft (F+G)))$, whose layers are exactly those of \cref{eq:quotient}.
Composed in this order, the atomic IRSteps first and then the merged cooperative one, they reduce every unbounded, arbitrarily interleaved execution to a sequence of such layers, i.e., to the form in \cref{eq:quotient}.

\subsection{Automating soundness of IRSteps}

The crux of this paper is a set of proof rules for establishing that IRSteps such as the four above are indeed sound reductions, and for composing them. The rules reduce the combination of induction \& reduction to primitives that are amenable to automated verification: Hoare triples, contextual commutativity, predicate transformers, and syntactic conditions on control paths. Roughly, the two main rules have the shape shown below.
In the conclusions, the pattern $[\kexp]$ describes executions in which each control path of $\kexp$ is run by a single thread as an uninterrupted block, while $\llangle \kMovR [\kAnc] \kMovL \rrangle$ describes the cooperative layers of \cref{eq:quotient}: several threads run paths of $\kMovR$, one thread runs the anchor $\kAnc$, and the former threads continue with paths of $\kMovL$. A conclusion $r \refordinv_\alpha r'$ states that restricting executions with block structure $r$ to the block structure $r'$ is a sound reduction.
\begin{mathpar}
\inferrule*[left=\textsc{Atom}]{
  \indAct \leftrightarrow \kMovR \kAnc \kMovL \\
  \asst{Q}\, \kAnc\, \asst{Q'} \\
  \commRM{\kMovR}{Q} \\
  \commLM{Q'}{\kMovL} \\
  \ldots
}{
  [\kAnc] \refordinv_\alpha [\kMovR \kAnc \kMovL]
}
\and
\inferrule*[left=\textsc{Coop}]{
  \indAct^{\cup} \leftrightarrow \kAnc \\
  Q = \spost(\kMovR) \\
  Q' = \spost(\kAnc, Q) \\
  \commRM{\kMovR}{Q} \\
  \commLM{Q'}{\kMovL} \\
  \ldots
}{
  [\kMovR + \kAnc] \refordinv_\alpha \llangle \kMovR\, [\kAnc]\, \kMovL \rrangle
}
\end{mathpar}
 These sketches are for intuition only: they elide several premises and the quantification over threads; Sec.~\ref{sec:proof-rules} gives the formal rules and proofs.

The {\sc Atom} rule reduces the process of forming atomic blocks out of successful ``happy paths'' to Hoare logic and contextual commutativity (along with some syntactic automata conditions discussed below). When this rule is instantiated for
$\alpha_{incS}$, it proceeds by induction over the occurrences of the successful CAS action $\indAct = I$: at each occurrence, the matching read and return are moved next to the anchor, grouping $RIX$ as an atomic section, thus reducing interleavings, yet maintaining trace-refinement. The Hoare triple $\asst{Q} \kAnc \asst{Q'}$ summarizes the effect of the anchor on the local view of the thread executing it, and the commutativity conditions move the read operations (specified by $\kMovR$) to the right up to guard $Q$, and the return statement (specified by $\kMovL$) to the left down to guard $Q'$. For the counter, $Q$ is $c = ctr$, stating that the thread's local copy of the counter is still current when the anchor executes, and $Q'$ states that $ctr$ has just been incremented while $c$ still holds the pre-update value. These are ``big-step'' movers (see also~\cite{DBLP:journals/pacmpl/FarzanM24}): an action may cross several actions of other threads with which it does not pairwise commute, as long as it commutes with their combined effect, captured by the guard $Q$/$Q'$.

The second {\sc Coop} rule works in tandem with {\sc Atom}, and lets us further group the other threads (such as those that fail their CAS in $\alpha_{incF}$) around the previously-grouped successful atomic sections, inducting over the set $\indAct^\cup$ of their induction actions (for the counter $\indAct^\cup = \{I, D\}$). In this rule the guards are not free parameters: $Q$ is the strongest postcondition of the failing thread's prefix $\kMovR$, and $Q'$ is the strongest postcondition of the anchor from $Q$, so it is precisely the anchor, another thread's successful update, that switches the failing thread from $Q$ to $Q'$. For the counter, $Q$ is $c = ctr$, which disables the failing CAS, and $Q'$ implies $c \neq ctr$, i.e., the failing thread's earlier read has become stale. The elided premises additionally require the guard $Q$ to be stable under all interference other than the anchors', and the moved paths to commute among themselves.
Because {\sc Coop} groups threads around the atomic sections formed by {\sc Atom}, IRSteps are applied following a precedence order: every cooperative IRStep is preceded by the atomic IRSteps that provide its anchors, e.g., $\alpha_{incS} \prec \alpha_{incF}$ and $\alpha_{decS} \prec \alpha_{incF}$ for the counter.

To use these rules, there are three remaining conditions and we show that they are all amenable to syntactic automaton reasoning.
First, each IRStep must be well-formed in the sense that there is a \emph{bijection} between the occurrences of its induction action $\indAct$ and the occurrences of the paths it pins down (the pattern $\kMovR \kAnc \kMovL$ of an atomic IRStep, the anchor $\kAnc$ of a cooperative one). The induction action does not need to be exactly that path but rather, intuitively, whenever the induction action occurs, there must inevitably be a corresponding path in the implementation (and vice versa), even if it starts earlier or ends later.
Second, IRSteps should not ``compete'' with each other so they must be \emph{orthogonal}: a prefix of one IRStep's pattern should not be a suffix of another's (nor of its own). Nor should one be a KAT-factor of another.
Finally, a collection of IRSteps should have enough \emph{coverage} so that all of the object's behaviors are captured.

If a collection of IRSteps satisfies all of these conditions, then its IRSteps can be \emph{composed} together, following the precedence order, \added{with cooperative IRSteps that share an anchor merged as in Sec.~\ref{sec:ov-quotient}.
Theorem~\ref{th:main} states that the resulting canonical executions are described by the Kleene star of the patterns of the maximal (merged) IRSteps, which for the counter is exactly the quotient in \cref{eq:quotient}, and that this quotient represents the set of all unbounded interleaved executions of increment/decrement invocations.}

\emph{Automation.}
Our prototype \Tool{} (Sec.~\ref{sec:impl}) takes a concurrent object implementation and its IRSteps and discharges all of the conditions above: the semantic ones (movers, Hoare triples, stability) by translation to the Veracity commutativity verifier~\cite{DBLP:journals/pacmpl/ChenFKP22}, and the syntactic ones (bijection, orthogonality, coverage) by automaton queries dispatched to \texttt{libmata}~\cite{libmata}.
Failed checks guide the user in writing IRSteps: a failed coverage check yields a path of the implementation not covered by any IRStep, failed bijection or orthogonality checks point to the IRSteps to refine, and movers that do not commute far enough call for splitting a path into finer-grained IRSteps.
Across the six objects of Sec.~\ref{sec:cases}, all of the 9,379 resulting conditions are discharged within a few minutes.

%!TEX root = paper.tex
% Overview subsection: from the quotient to linearizability (counter of Fig. 1).
% Proof sketch only; no theorem environments, no appendix (per authors' choice).
% Macros local to this subsection; move to definitions.sty if reused elsewhere.
\providecommand{\hist}{\mathit{hist}}
\providecommand{\Hist}{\mathit{Hist}}
\providecommand{\evinv}{\mathit{inv}}
\providecommand{\evres}{\mathit{res}}
\providecommand{\SpecCtr}{\mathit{Spec}_{\mathit{Ctr}}}
\providecommand{\cobjCtr}{\cobj_{\mathit{Ctr}}}
\providecommand{\retv}{\mathit{ret}}

\subsection{From the quotient to linearizability}
\label{sec:ov-lin}

Theorem~\ref{th:main} will show that applying the four IRSteps yields a \emph{canonicalization} $\cobjnf$ of the counter (Sec.~\ref{sec:quotient}): an object equivalent to it modulo commutativity, whose traces are sequences of the layers of \cref{eq:quotient}. We now use this to prove linearizability~\cite{DBLP:journals/toplas/HerlihyW90} with obligations that never mention interference.
Besides the statements of Fig.~\ref{fig:counter}, an execution records an invocation event $\evinv_t$ when a thread $t$ enters a method and a response event $\evres_t$, which delivers to the client the value stored by the return statement ($X$ or $Y$), when it leaves.
Both are identity actions that no IRStep mentions and no condition of the proof rules depends on; we omit them everywhere else (from the KAT expressions of the methods, from IRSteps, and from \Tool{}'s input) and make them explicit here only because they define histories.
The \emph{history} $\hist(\tau)$ of a trace $\tau$ is its projection onto these events, and $\Hist(\cobj)$ is the set of histories of an object $\cobj$.
The atomic specification alluded to above is the object $\SpecCtr$ with the same two methods over an integer $n$, implemented by the single atomic steps $\langle \retv := n;\; n := n+1 \rangle$ and $\langle \retv := n;\; n := n-1 \rangle$; its histories are those in which each operation takes effect at one point between its invocation and its response.
The counter is linearizable iff $\Hist(\cobjCtr) \subseteq \Hist(\SpecCtr)$.

\emph{Histories survive the quotient.}
IRSteps reorder a trace by moving $\kMovR$-paths to the right and $\kMovL$-paths to the left across the events of other threads, up to an anchor.
The moved actions are statements of the methods (the return statement $X$ only stores the result); invocation and response events are never moved, since no IRStep mentions them, and a moved action never crosses an event of its own thread, so the order among invocations and responses is unchanged.
A trace and its reorderings therefore have the same history, so $\Hist(\cobjCtr) = \Hist(\cobjnf)$ and it suffices to show $\Hist(\cobjnf) \subseteq \Hist(\SpecCtr)$.
The same remark transfers any property of histories, not only linearizability, to the quotient.

\emph{Layers.}
Writing $x_t$ for the action $x$ executed by thread $t$, a layer of \cref{eq:quotient} with anchor thread $t$ and failing threads $j_1, \ldots, j_m$ reads
$R_{j_1} \cdots R_{j_m}\; R_t I_t X_t\; F_{j_m} \cdots F_{j_1}$,
where a failing decrement contributes $S_j$ and $G_j$ instead of $R_j$ and $F_j$, a decrement anchor runs $S_t D_t Y_t$, and $m$ may be $0$.
By Theorem~\ref{th:main}, every complete canonical trace is, once invocation and response events are deleted, a concatenation of layers; those events may sit anywhere in between and serve only to position the abstract steps.

\emph{One obligation per layer.}
We relate a concrete state to an abstract state $n$ by $ctr = n$, and nothing else: no per-thread component and no ghost record of past reads.
The {\sc Atom} rule makes this possible: since $R$ is grouped with $I$ and $X$, the value a successful thread returns is computed inside its layer from the current \code{ctr}, and the relation need not know what a pending thread read earlier.
Each layer must then act as one atomic step: started in a state with $ctr = n$, the layer above must end with $ctr = n+1$ and $\retv_t = n$ (with $n-1$ for a decrement anchor), where $n$ is a logical variable and $\retv_t$ the return variable of $t$.
As a straight-line program a layer is unboundedly long, since $m$ is arbitrary, but this triple follows from six obligations on single paths, one per $\kMovR$-, $\kAnc$- and $\kMovL$-path of the IRSteps, with labels read as the statements they stand for, as in Sec.~\ref{sec:impl} ($R$ is \code{c:=ctr}, $I$ is \code{assume(ctr=c);ctr:=c+1}, $X$ is \code{ret:=c}):
\[
\begin{array}{l@{\quad}l@{\qquad}l}
\text{(O1)} & \asst{ctr = n}\; R\; \asst{ctr = n} & \asst{ctr = n}\; S\; \asst{ctr = n}\\[2pt]
\text{(O2)} & \asst{ctr = n}\; R\,I\,X\; \asst{ctr = n+1 \wedge \retv = n} & \asst{ctr = n}\; S\,D\,Y\; \asst{ctr = n-1 \wedge \retv = n}\\[2pt]
\text{(O3)} & \asst{ctr = n}\; F\; \asst{ctr = n} & \asst{ctr = n}\; G\; \asst{ctr = n}
\end{array}
\]
(O1) and (O3) make the paths of the failing threads \emph{silent}: they leave \code{ctr} unchanged and contain no \code{return}, so no operation completes outside an anchor.
The layer triple is the sequential composition of $m$ instances of (O1), one instance of (O2), and $m$ instances of (O3) with $n$ replaced by $n \pm 1$.
The induction on $m$ is immediate because the silent triples have identical pre- and postconditions, and it is the only place where unboundedness enters the linearizability argument.
Four of the six obligations are syntactic, since $R$, $S$, $F$ and $G$ write no global variable, and the two anchor triples are three-statement programs whose weakest precondition is literally $ctr = n$. 
% \Tool{}, which knows which paths of an IRStep are $\kMovR$, $\kAnc$ and $\kMovL$, can generate all six for the backend that discharges its other semantic conditions.
% [[TO CONFIRM: QRef does not currently generate (O1)-(O3); the text says "can generate". Change to "generates" only after an actual run.]]

\emph{From layers to linearizability.}
Walk through the layers of a complete canonical trace, maintaining $ctr = n$ at layer boundaries, starting from $ctr = n = 0$.
At a layer whose anchor thread $t$ runs $RIX$, let $\SpecCtr$ take one atomic \code{increment} step on behalf of $t$, placed at $I_t$: the layer triple re-establishes the relation with $n+1$, and the abstract return value $n$ is the value that $t$ stores at $X_t$ and reports at $\evres_t$.
Decrements are symmetric.
The failing threads of the layer take no abstract step; their operations stay pending and are linearized in the layer where they are the anchor.
Since $\evinv_t$ precedes $R_t$ and $\evres_t$ follows $X_t$ in program order, every abstract step lies between the invocation and the response of its operation, so the history of the trace with these steps inserted at the anchors is a trace of $\SpecCtr$.
Incomplete executions reduce to complete ones: $\Hist(\SpecCtr)$ is closed under prefixes, and every finite execution of the counter extends to a complete one, since a pending thread run alone succeeds its next CAS.
Hence $\Hist(\cobjnf) \subseteq \Hist(\SpecCtr)$, and the counter is linearizable.
The anchor is the linearization point, and the IRStep says where it is.

\emph{What disappeared.}
The argument is a forward simulation whose relation is the abstraction function alone: there is no stability obligation, no rely condition, no quantification over the local states of other threads, and no assertion to be shown interference-free, since each of (O1)--(O3) is a sequential Hoare triple over one path of one thread.
In an Owicki--Gries or rely/guarantee proof of Fig.~\ref{fig:counter}, each assertion must still be checked against each CAS of each other thread, the part of a proof that grows with the object; here the quotient has pushed all interference to layer boundaries, where only the global state matters.
Similar kinds of obligations, with an abstraction function and the object's invariant in place of $ctr = n$, apply to the objects of Sec.~\ref{sec:cases}.

\section{Preliminaries}
\label{sec:prelims}

\subsection{Concurrent Objects}

\paragraph{Kleene Algebra with Tests (KAT)}
KAT~\cite{Kozen97} offers an algebraic framework for modeling and reasoning about programs, which we adopt in this work to model concurrent object operations.
\begin{definition}
  A KAT is a pair $(\mathcal{K}, \mathcal{B})$, where $\mathcal{K} = (K, +, \cdot, {}^*, 0, 1)$ is a Kleene Algebra and $\mathcal{B} = (B, +, \cdot, {}^{-}, 0, 1)$ is a boolean algebra of tests, together with a homomorphic embedding of $\mathcal{B}$ into $\mathcal{K}$. 
  The set of KAT terms is generated from a finite alphabet of primitive actions $A$ and primitive tests $B$, its syntax being given by the following grammar $KAT \ni \kexp ::= a \in A \,|\, b \in B \,|\, 0 \,|\, 1 \,|\, \kexp + \kexp \,|\, \kexp \cdot \kexp \,|\, \kexp ^* $.  
\end{definition}
KAT expressions model the behavior of concurrent objects by representing statements as actions and conditionals as tests.
Multiplication corresponds to sequential composition, addition to nondeterministic choice, and the Kleene star to iteration.
We further conservatively extend KAT with the notation $[b \cdot a]$ to syntactically encode atomic operations consisting of a primitive test $b$ followed immediately by a primitive action $a$, with no other actions in between.
While it introduces a restriction of interleavings (defined below), by considering an identity relation for the two symbols $[$ and $]$, the semantics is not impacted.

%We use $\kcon$ to denote the sequential sub-expression relation on KAT terms, that is, $k_1 \kcon k_2$ whenever $k_2$ accepts a factorization $k'k_1k''$ for some $k'$, $k''$.

\paragraph{State and guards}
A state $\sigma : Var \to Val$ is a map from a countably infinite set of variables $Var$ to a domain of values $Val$.
We use $S$ to denote the domain of all states. Given a finite subset $V \subseteq Var$, we write $ \sigma_V : V \to Val$ for the restriction of $\sigma$ to $V$. 
We represent sets of states $\sigma_V$ by state predicates $Q_V = S \to \mathbb{B}$ over the free variables $V$, which we call \textit{guards}. 
The sets $XG$ and $XL^\cup = \bigcup_{t \in \tids} XL_t$ denote the global variables and thread-local variables, respectively. We assume w.l.o.g. that $XG \cap XL^\cup = \emptyset$, and that $XL_{t_i} \not\eq XL_{t_j}$ for all distinct threads $t_i \not\eq t_j$.
For convenience, we write $\sigma_{X,Y}$ ($Q_{X,Y}$) for a state (guard) restricted to the union $X \cup Y$, $\sigma_{G}$ for $\sigma_{XG}$, and $\sigma_{t}$ ($Q_t$) for $\sigma_{XG, XL_{t}}$ ($Q_{XG,XL_{t}}$).

\paragraph{Concurrent objects}
A concurrent object $\cobj$ is defined by a finite set of operations that can be invoked concurrently by multiple threads.
For each such operation, we assume that its implementation is encoded as a KAT expression. 
The behavior of concurrent objects is modeled in terms of a labeled transition system $\mathcal{M}_{\cobj} = (\mathcal{C}, \xrightarrow{}, \evs, C_0)$, under a most general client that makes an arbitrary number of invocations from an arbitrary number of threads. Let $\tids$ denote the set of thread identifiers.
A configuration $C \in \mathcal{C}$ consists of two components: a state $\sigma_{XG,XL^\cup}$ over global and local variables, and a thread pool $T : \tids \to KAT \cup \{\bot\}$ capturing the remaining computation per thread, where $\bot$ represents the end of code.
When clear from the context, we omit the subscript of the state component and simply write $\sigma$ for $\sigma_{XG,XL^\cup}$.
We write $st(C)$ and $threads(C)$ for the state $\sigma$ and the thread pool $T$ components of $C$, respectively.
The transition relation $\xrightarrow{} \subseteq \mathcal{C} \times \evs \times \mathcal{C}$  is nondeterministic and it involves a set of events $\evs \subseteq \tids \times \mathcal{L}$.
An event $e$ is a thread-label pair $(t,x)$, written as $x_t$, with labels $x$ being drawn from the set $\mathcal{L} = A \cup B \cup \{[ b \cdot a ] \,|\, b \in B, a \in A \}$ of actions, tests, and atomic read-modify-write operations (e.g., compare-and-swap).
Each method implementation is enclosed by invocation and response actions in $A$, whose semantics is the KAT identity.
These are never reordered, and our analysis treats labels modulo invocations and responses.
Throughout this paper, we refer to any sequence $\pi \in \mathcal{L}^*$ of labels as a \emph{path}.
We write $C \xrightarrow{e} C'$ whenever $(C, e, C') \in\; \xrightarrow{}$, and denote by $\tostar$ the transitive closure of the transition relation.
For brevity, we use $C \overset{e_1 \cdots e_n}{\tostar} C'$ to mean that there exist configurations $C_0, C_1, \ldots, C_n$ such that $C = C_0$, $C' = C_n$, and $C_{i-1} \xrightarrow{e_i}C_i$ for every $1 \leq i \leq n$. 

 An execution of $\mathcal{M}_{\cobj}$ is a sequence of alternating configurations and events, $\rho = C_0e_1C_1e_2 \ldots$, starting from an initial configuration $C_0 \in \mathcal{C}_{init}$, such that $C_i \xrightarrow{e_{i+1}} C_{i+1}$ for all $i$.
A configuration $C$ is reachable, denoted by $Reach(C)$, if there exists an execution ending in $C$.
An execution is complete if it ends in a configuration $C$ such that $threads(C)(t) = \bot$ for all $t \in \tids$.
By projecting an execution onto its events, we obtain a \emph{trace}, usually denoted by $\tau$.
Throughout this paper, we restrict attention to finite executions, and hence to finite traces.
A \emph{trace fragment} refers to any contiguous sub-sequence of a trace, and we write $\frags$ for the set of all trace fragments.
We write $Traces$ for the universe of all traces and $Traces(\cobj) \subseteq Traces$ for the trace language of an object $\cobj$.

% Reduction primer
\subsection{Reductions}

Reduction, a well-established paradigm in concurrency verification, is based on identifying a representative subset of execution interleavings that soundly preserve the behaviors of concurrent systems.
Our method builds upon this principle, proposing a new class of reductions inspired by semi-commutative Mazurkiewicz traces~\cite{DBLP:books/ws/95/DR1995}. 

In the standard setting, we assume an irreflexive, not necessarily symmetric, semi-independence (also called semi-commutativity) relation $I \subseteq \mathcal{L} \times \mathcal{L}$ on labels, which we expect to be semantically sound, meaning that $(x,y) \in I$ only if:
\[
  \forall\, t, t' \in \tids. t \neq t' \implies
  \forall\, C_1, C_2, C_3 \in \mathcal{C}.\;C_1 \xrightarrow{x_{t}} C_2 \xrightarrow{y_{t'}} C_3 \implies \exists\,C_4.\; C_1 \xrightarrow{y_{t'}} C_4 \xrightarrow{x_{t}} C_3.
\]

Drawing on the insight that trace equivalence admits coarser formulations~\cite{DBLP:journals/pacmpl/FarzanM24}, we generalize semi-commutativity from pairs of labels to pairs consisting of a label and a \emph{language} of trace fragments.

\begin{definition}
  Let $x \in \mathcal{L}$, $t \in \tids$, and let $Z \subseteq \frags$ be a language of trace fragments.
  The label $x$ executed by $t$ \emph{semi-commutes to the right} (resp.\ \emph{left}) of $Z$ if for every
$\tau \in Z$ that contains no events of thread $t$ and all $C_1, C_2, C_3 \in \mathcal{C}$:
\[
  C_1 \xrightarrow{x_t} C_2 \overset{\tau}{\tostar} C_3 \implies \exists C_4.\ C_1 \overset{\tau}{\tostar} C_4 \xrightarrow{x_t} C_3 \quad
    (\text{resp.\ } C_1 \overset{\tau}{\tostar} C_2 \xrightarrow{x_t} C_3 \implies \exists C_4.\ C_1 \xrightarrow{x_t} C_4 \overset{\tau}{\tostar} C_3).
\]
\end{definition}

We use $\commRMiC{t}{x\,}{Z}$ (resp. $\commLMiC{t}{Z}{x}$) as shorthand notations for right (resp. left) semi-commutations of $x$ and $Z$ for $t$.
The set $\mathcal{U} = \{(x, t, Z) \mid \commRMiC{t}{x}{Z}\} \cup \{(Z, t, x) \mid \commLMiC{t}{Z}{x}\}$ defines all such triples for a concurrent object.
It is immediate to see that the independence relation $I$ is a specialization of $\mathcal{U}$, which is obtained by restricting $Z$ to single-event words.

Swapping labels with fragments induces a preorder on traces; since a swap may depend on the configuration (Apx.~\ref{sec:contextual-comm}), we check it on executions:
$\tord$ is the smallest preorder on traces such that $\tau' x_{t} \tau \tau''  \tord \tau' \tau x_{t} \tau''$ whenever $\tau$ contains no events of $t$ and some execution $C_0 \overset{\tau'}{\tostar} C_1 \xrightarrow{x_t} C_2 \overset{\tau}{\tostar} C_3 \overset{\tau''}{\tostar} C_5$ admits $C_4$ with $C_1 \overset{\tau}{\tostar} C_4 \xrightarrow{x_t} C_3$, and symmetrically for swaps to the left.
Every $(x,t,Z) \in \mathcal{U}$ (resp. $(Z,t,x) \in \mathcal{U}$) with $\tau \in Z$ enables such a swap in every execution.
Given a language of traces $\mathit{Tr}$, its \emph{downward closure} with respect to $\tord$ is defined as:
$
  \downarrow\!\mathit{Tr} = \{\tau' \;|\; \exists \tau \in \mathit{Tr}.\ \tau' \tord \tau\}
$.

\newcommand{\lts}{\mathcal{M}}
\newcommand{\tscobj}{\mathcal{M}_{\cobj}}

\begin{definition}[Reduction]
  Let $\cobj$ be a concurrent object, and let $T, T' \subseteq Traces(\cobj)$.
  We say that $T'$ is a \emph{reduction} of $T$, written $T' \reford T$, if $T' \subseteq T \;\text{and}\; T \subseteq \;\downarrow\! T'$.
\end{definition}

This definition characterizes reductions as trace restrictions that preserve representative behav-
iors, thereby simplifying the verification of properties preserved by the underlying trace relation.
\added{Since we reduce stepwise from a concrete implementation, we mostly use the inverse relation $\refordinv$, with the less-reduced trace set (exhibiting more interleavings) on the left.}

%%% Local Variables:
%%% TeX-master: "paper"
%%% End:

%!TEX root = paper.tex
\section{Induction-Reduction Steps: IRSteps}
\label{sec:irspecs}

\newcommand{\varsgl}{X_{gl}}
\newcommand{\varslo}{X_{lo}}
\newcommand{\meths}{\mathbb{M}}
\newcommand{\cfg}{C}
\newcommand{\cfgs}{\mathcal{C}}
\newcommand{\vals}{\mathbb{D}}
\newcommand{\tcov}{\lessdot}
\newcommand{\tcovat}{\lessdot^{\mathsf{at}}_{\ircdt}}
\newcommand{\tcovco}{\lessdot^{\mathsf{co}}_{\ircdt}}
\newcommand{\tprefat}{\preceq^{\mathsf{at}}_{\ircdt}}
\newcommand{\tprefco}{\preceq^{\mathsf{co}}_{\ircdt}}

% keywords:
% * concurrent object, methods, method signatures, method name, parameters, return values,
% * semantics, labeled transition system, transition relation,
% * state, variables,

%\textcolor{red}{Here, introduce IR \emph{steps}, defined as tuples $\alpha=...$, which represent subsets of traces. Define the meaning/semantics of an IR step as a subset of traces. Use "restriction patterns" instead of "reduction patterns".}

In this section, we introduce \emph{Induction-Reduction Steps} (IRSteps), a construct for characterizing single reductions.
Each IRStep focuses on a recurring pattern of thread interactions and is defined by two components: a restriction pattern and a set of actions.
We discuss the composition of IRSteps in a later section.

\paragraph{Restriction patterns}
Let $\kexp$ range over KAT expressions.
The set $Red$ of path-pattern expressions, called \emph{restriction patterns}, is defined by the following grammar:
$$Red \ni r ::= [\kexp] \,|\, \llangle\kexp [\kexp] \kexp \rrangle \,|\,r + r \,|\,r \cdot r \,|\,r^*.$$

We define the semantics $(\!|r|\!) : Red \to 2^\mathcal{F}$ of restriction patterns in terms of context-free languages of trace fragments.
Given a language $L \subseteq \mathcal{L}^*$ of paths and a thread identifier $t$, we write $L_t$ for the image of $L$ under the homomorphism $\mathcal{L}^* \to (\tids \times \mathcal{L})^*$ that tags every label in $\mathcal{L}$ with $t$.
For a finite set of threads $J \subseteq \tids$, assuming a fixed total order on $\tids$, we denote by $\overrightarrow{\prod}_{t \in J} L_t$ (resp. $\overleftarrow{\prod}_{t \in J} L_t$) the ordered (resp. reverse-ordered) product of the thread-indexed languages $L_t$, with the product taken to be language concatenation.
Using the path-language semantics $[\![\kexp]\!]$ of KAT expressions (obtained by reading $\kexp$ as a regular expression over $\mathcal{L}$, with primitive actions, primitive tests, and atomic operations as letters), we define $(\!|r|\!)$ as follows:
\[
  \begin{array}{l@{\hspace{20pt}}r}
    (\!|\,[\kexp]\,|\!) \triangleq \bigcup_{t \in \tids}[\![\kexp]\!]_{t}
    & 
      (\!|\,\llangle\kexp_1 [\kexp_2] \kexp_3\rrangle\,|\!) \triangleq \bigcup_{t \in \tids} \bigcup_{J \subseteq_{\mathit{fin}} \tids \backslash \{t\}}(\overrightarrow{\mathrm{\Pi}}_{t_j \in J}[\![\kexp_1]\!]_{t_j})[\![\kexp_2]\!]_t(\overleftarrow{\mathrm{\Pi}}_{t_j \in J}[\![\kexp_3]\!]_{t_j}) \\[7pt]
    \multicolumn{2}{c}{
    \begin{array}{c@{\hspace{20pt}}c@{\hspace{20pt}}c}
      (\!|r_1 + r_2|\!) \triangleq (\!|r_1|\!) \cup (\!| r_2 |\!)
      & (\!|r_1 \cdot r_2|\!) \triangleq (\!|r_1|\!) (\!| r_2 |\!)
      & (\!|r^*|\!) \triangleq \bigcup_{n \in \mathbb{N}}(\!|r|\!)^n
      \end{array}
    }  
    % }
  \end{array}
\]
Each basic restriction pattern specifies a canonical ordering for sequences of events.
An \emph{atomic} pattern $[\kexp]$ represents the set of thread-indexed paths described by $\kexp$, where all labels along a path share the same thread identifier.
Thus each such path is executed by a single thread without interruption.
A \emph{cooperative interaction pattern} $\llangle\kexp_1 [\kexp_2] \kexp_3\rrangle$ represents trace fragments capturing interactions between a distinguished thread executing a $\kexp_2$-path in isolation and an arbitrary finite set of other threads executing surrounding paths described by $\kexp_1$ and $\kexp_3$, each without interruption.
Recall the counter example from Section~\ref{sec:ov}.
A thread successfully incrementing the counter must execute the actions \lstinline{c:=ctr}, \lstinline{cas(ctr, c, c+1)/true}, and \lstinline{return c}.
Let $R$, $I$, and $X$ denote these actions, respectively.
The atomic pattern $[RIX]$ restricts executions in which a thread executes this sequence without interruption.
Now consider a thread whose increment fails.
Such a thread first executes \lstinline{c:=ctr} ($R$), and later executes \lstinline{cas(ctr, c, c+1)/false}, denoted by $F$.
The cooperative interaction pattern $\llangle R [RIX] F \rrangle$ captures the interaction in which a successful increment by one thread occurs between these two actions.
However, an increment attempt may also fail due to a another thread successfully decrementing the counter.
Let $S$, $D$, and $Y$ be the symbols corresponding to the actions comprising the successful decrement.
Thus, the pattern $\llangle R [RIX + SDY] F \rrangle$ accounts for all possible forms of interference, and restricts executions to those whose events follow ordering prescribed by the pattern.

The composite expressions of $Red$ are formed using the standard regular expression operators of
choice ($+$), sequencing ($\cdot$), and Kleene star (${}^*$).

%\textcolor{red}{Here, we should go directly and define the semantics of an IR step as the set of traces $ \{\tau \in Traces(\cobj) \;\mid\; |\tau|_{r} = |\tau|_{\indAct^{\cup}}\}$. The notation $Traces(\cobj[\indAct^{\cup},r])$ seems a detour to me that is not needed.}

\paragraph{Trace restrictions}
Restriction patterns determine trace restrictions.
Given a trace $\tau$ and a thread $t$, we write $\tau|_t$ for the \emph{projection} of $\tau$ onto $t$, obtained by erasing all events executed by other threads.
A trace $\tau$ \emph{realizes} a basic restriction pattern $r$ if, for every thread $t$, every factor of $\tau|_t$ in
\begin{itemize}
\item $[\![\kexp]\!]_t$, when $r = [\kexp]$ is atomic, or
\item $[\![\kexp_2]\!]_t$ or $[\![\kexp_1\kexp_3]\!]_t$, when $r = \llangle\kexp_1 [\kexp_2] \kexp_3\rrangle$ is cooperative,
\end{itemize}
is contained in a factor of $\tau$ that belongs to $(\!|r|\!)$.
The \emph{trace restriction} of a trace set $T$ by $r$ keeps the traces that realize $r$:
\[
  T\langle r\rangle \triangleq \{\tau \in T \mid \tau \text{ realizes } r\}.
\]
We abbreviate $T\langle[\kexp]\rangle$ as $T[\kexp]$ and $T\langle\llangle\kexp_1 [\kexp_2] \kexp_3\rrangle\rangle$ as $T\llangle\kexp_1 [\kexp_2] \kexp_3\rrangle$.
Intuitively, $T[\kexp]$ keeps the traces in which every $\kexp$-path executes without interruption.
$T\llangle\kexp_1 [\kexp_2] \kexp_3\rrangle$ keeps the traces in which every $\kexp_2$-path executes in isolation and every $\kexp_1\kexp_3$-path surrounds such a $\kexp_2$-path executed by another thread.
Realization is a property of individual traces, so $T\langle r\rangle = T \cap Traces(\cobj)\langle r\rangle$.
Hence, as trace sets, $T\langle r_1\rangle\langle r_2\rangle = T\langle r_2\rangle\langle r_1\rangle$.
For atomic patterns, $T[\kexp_1][\kexp_2] = T[\kexp_1 + \kexp_2]$.
For cooperative patterns sharing an anchor, $T\llangle \kMovRi{1}[\kAnc]\kMovLi{1}\rrangle\llangle \kMovRi{2}[\kAnc]\kMovLi{2}\rrangle$ and $T\llangle (\kMovRi{1}+\kMovRi{2})[\kAnc](\kMovLi{1}+\kMovLi{2})\rrangle$ differ in general: the latter admits blocks that mix both kinds of surrounding paths.
For this reason, \cref{sec:main} merges cooperative IRSteps that share an anchor into one with the combined pattern.

\paragraph{Semantics of IRSteps}
An IRStep is a tuple $\alpha = (\indAct^\cup, r)$ that pairs a restriction pattern $r$ with a set of labels $\indAct^{\cup} \subseteq \mathcal{L}$, called \emph{induction actions}.
Its semantics $[\![\alpha]\!] : 2^{Traces(\cobj)} \to 2^{Traces(\cobj)}$ is the restriction by its pattern:
\[
  [\![\alpha]\!](T) \triangleq T\langle r\rangle.
\]
The induction actions do not filter traces.
Instead, they identify the actions on which the soundness argument for $\alpha$ proceeds by induction.
They also appear in the definition of the precedence order (\cref{sec:quotient}) and in the premises of the proof rules (\cref{sec:proof-rules}).
Two IRSteps with the same pattern define the same restriction, but their soundness may be provable for one and not for the other.
When every induction action in a trace lies on a completed path, the bijection premises of the proof rules pair each occurrence of an induction action with exactly one block matching $r$.

Depending on the form of its restriction pattern $r$, an IRStep $\alpha$ is either \emph{atomic} or \emph{cooperative}.

We write $\alpha = (\indAct, \mathsf{atom}(\kMovR \triangleright \kAnc \triangleleft \kMovL))$ for an atomic IRStep.
It consists of a singleton label set, written for brevity without set braces, paired with an atomic restriction pattern $[\kMovR \kAnc \kMovL]$.
The pattern is formed by the sequential composition of three KAT expressions $\kMovR$, $\kAnc$, and $\kMovL$, describing \emph{right-moving}, \emph{anchor}, and \emph{left-moving paths}, respectively.
Analogously, $\alpha = (\indAct^{\cup}, \mathsf{coop}(\kMovR \triangleright \kAnc \triangleleft \kMovL))$ denotes a cooperative IRStep.
Its restriction pattern is $\llangle \kMovR [\kAnc] \kMovL \rrangle$, and $\indAct^\cup$ may contain multiple labels.
We write $\redproj(\alpha)$ for the restriction pattern of $\alpha$.

In \cref{sec:proof-rules}, we define the soundness of IRSteps and introduce a set of proof rules that establish sufficient conditions for it.

%%% Local Variables:
%%% TeX-master: "paper"
%%% End:

% LocalWords:  unboundedly

%!TEX root = paper.tex
\section{Quotient Abstraction}
\label{sec:quotient}

%We now present the main result of our reduction framework.
We now define when a collection of IRSteps can be composed, and show that the composition reduces every execution of the object to a sequence of blocks given by its maximal patterns.

\subsection{IRSteps Order.}
\label{sec:irsteps-order}
Atomic IRSteps describe paths within an object's methods that are scheduled to run without interruption.
Larger atomic IRSteps may be composed of smaller ones.
Similarly, the subexpressions $\kexp_1$, $\kexp_2$ and $\kexp_3$ of a cooperative interaction pattern each describe paths executed atomically, and may therefore also be formed out of atomic IRSteps.
We capture these dependencies with a \emph{precedence order} on IRSteps, determined by the structural relation between the constituents of their restriction patterns. We write $\kexp_1 \leq \kexp_2$ whenever $[\![\kexp_1]\!] \subseteq [\![\kexp_2]\!]$.

%they can contribute to other IRSteps by enforcing atomicity patterns of paths occurring in either their moving or non-moving parts.
%
%Grounded in this observation, we define a \emph{precedence order} of IRSteps determined by the inherited structural relation between the constituents of their reduction patterns.

\begin{definition}
Let $\alpha_1 = (\indAct_1, \mathrm{atom}(\kMovR_1 \triangleright \kAnc_1 \triangleleft \kMovL_1))$ be an atomic IRStep, and let $\alpha_2$ be either an atomic or cooperative IRStep. We say that \emph{$\alpha_1$ immediately precedes $\alpha_2$}, written $\alpha_1 \lessdot \alpha_2$, if either of the two following cases hold, depending on where the atom restriction pattern occurs:
\begin{enumerate}[label=(\roman*)]
\item \emph{Anchor}: $\alpha_2 = (\indAct^{\cup}_2, \mathrm{coop}(\kMovR_2 \triangleright \kAnc_{2} \triangleleft \kMovL_2))$ and $\indAct_1 \in \indAct^{\cup}_2$ and $\kMovR_1\kAnc_1\kMovL_1 \leq \kAnc_{2}$
\item \emph{Mover}: $\alpha_2 = (\indAct_2, \mathrm{atom}/\mathrm{coop}(\kMovR_2 \triangleright \kAnc_{2} \triangleleft \kMovL_2))$ and either $\kMovR_1\kAnc_1\kMovL_1 \leq \kMovR_{2}$ or $\kMovR_1\kAnc_1\kMovL_1 \leq \kMovL_{2}$, or $\alpha_2$ is atomic and $\kMovR_1\kAnc_1\kMovL_1 \leq \kAnc_{2}$ 
\end{enumerate}
The \emph{precedence order} $\prec$ is the transitive closure of $\lessdot$.
\end{definition}

When the anchor $\kAnc$ of an atomic IRStep is a single label of $\mathcal{L}$, that is, a primitive action, a primitive test, or an atomic operation, the restriction $T[\kAnc]$ is trivial: every $\kAnc$-path consists of a single event, which always executes without interruption, so $T[\kAnc] = T$ for every trace set $T$.
We call such an atomic IRStep \emph{free}, since its anchor requires no IRStep to be applied before it.
An atomic IRStep whose anchor accesses $XG$ in at most one label of each path is also free, under the conditions of \cref{lem:free-anchor}.

Given a finite collection $\mathcal{A}$ of IRSteps, we assume that the precedence order $\prec$ on $\mathcal{A}$ is acyclic. An \emph{admissible linear extension} $\prec_1$ of $\prec$ is a total order on $\mathcal{A}$ such that the identity map on $\mathcal{A}$ is order-preserving from $(\mathcal{A}, \prec)$ to $(\mathcal{A}, \prec_1)$; acyclicity guarantees such an extension always exists.

Consider the counter IRSteps discussed in Section~\ref{sec:ov}.
The cooperative increment IRStep $\alpha_{\mathit{incF}}$  has two atomic predecessors under the precedence order:
$\alpha_{\mathit{incS}} \prec \alpha_{\mathit{incF}}$ and
$\alpha_{\mathit{decS}} \prec \alpha_{\mathit{incF}}$.
These constraints indicate that the atomic blocks of $\alpha_{\mathit{incS}}$ and
$\alpha_{\mathit{decS}}$ are admissible candidates for anchors in the
reductions induced by $\alpha_{\mathit{incF}}$.
In this way, the precedence order relates the reduction determined by $\alpha_{\mathit{incF}}$ to those induced by $\alpha_{\mathit{incS}}$ and $\alpha_{\mathit{decS}}$, on which it depends.

\subsection{Orthogonality}

\paragraph{Scope of restriction patterns}
The characterization of restriction patterns requires an auxiliary function $\rscope : Red \to KAT$, partially defined for basic patterns as the combination of their sub-expressions.
Intuitively, given a pattern $r$, $\rscope$ extracts the KAT expression representing paths executed by a single thread. However, within an execution, the labels along these paths may nevertheless be interleaved with labels from other threads. 
It is exactly the actions in the scope of a restriction pattern that we focus on when proving a reduction step.
For an atomic pattern, the restriction scope is its KAT expression, while for a cooperative interaction pattern, the restriction scope is given by the sequential composition of its prefix and suffix subexpressions:
\[
  \rscope([k]) \Def k \qquad \rscope(\llangle\kexp_1 [\kexp_2] \kexp_3 \rrangle) \Def \kexp_1 \kexp_3.
 \]

% Orthogonality Property
\paragraph{Orthogonality}
The trace restrictions defined earlier rely on counting occurrences of $r$-factors in a trace, but impose no requirement for disjointness of these factors.
We present here a condition that enforces this property.
For any KAT expression $k$, we write $\fpref(k)$/$\fsuf(k)$ for the nonempty proper prefixes/suffixes of words in $[\![k]\!]$, and $k_1 \kcon k_2$ if a word of $[\![k_1]\!]$ is a factor of a word of $[\![k_2]\!]$; let $\circ$ denote the usual functional composition.

Given two distinct restriction patterns $r_i$ and $r_j$, we say they are \emph{orthogonal}, written $r_i \orthog r_j$, when the following conditions hold:
\begin{enumerate}[label=(\roman*)] 
\item \emph{non-overlapping}:\,\,$ (\fsuf \circ \rscope)(r_i) \cap (\fpref \circ \rscope)(r_j) = \emptyset$, and
  
  \qquad\qquad\qquad\quad$(\fpref \circ \rscope)(r_i) \cap (\fsuf \circ \rscope)(r_j) = \emptyset $
\item \emph{non-factoring}:\,\,
  $ \rscope(r_i) \not\kcon \rscope(r_j) \;\text{and}\; \rscope(r_j) \not\kcon \rscope(r_i) $
\end{enumerate}
Intuitively, orthogonality ensures that distinct restriction patterns are realized in disjoint factors, and consequently, their induced reduction steps do not compete for the same control path.
The first condition requires that any two control-paths subject to two restriction patterns respectively, do not partially overlap, while the second condition excludes cases in which one control-path is subpath of another.
A reader familiar with string rewriting systems may notice the analogy with the sufficient condition for confluence.

In the case of a single restriction pattern $r$, the analogous orthogonality requirement is that distinct occurrences of $r$ do not partially overlap.
We call this the \emph{non-self-overlap} condition and write it $\fselfovl(r) = \emptyset$, where
$$\fselfovl(r) \triangleq (\fsuf \circ \rscope)(r) \cap (\fpref \circ \rscope)(r)$$
is the set of self-overlaps of $r$.

We lift orthogonality to a collection $\mathcal{A}$ of IRSteps equipped with the precedence order $\prec$: $\mathcal{A}$ is \emph{orthogonal} if $\redproj(\alpha_i) \orthog \redproj(\alpha_j)$ for all $\prec$-incomparable $\alpha_i, \alpha_j \in \mathcal{A}$, while for $\alpha_i \prec \alpha_j$, condition (i) holds and $(\rscope \circ \redproj)(\alpha_j) \not\kcon (\rscope \circ \redproj)(\alpha_i)$.
The converse factoring is allowed, since the predecessor's paths are factors of the successor's paths by construction.

\subsection{Main Theorem}
\label{sec:main}

Let $\cobj$ be a concurrent object and let $\mathcal{A}_\cobj$ denote a collection of IRSteps for it, equipped with the precedence order $\prec$. We say that $\mathcal{A}_\cobj$ is \emph{well-formed} if:
\begin{enumerate}[label=(\roman*)]
\item for every cooperative IRStep $\alpha = (\indAct^{\cup}, \mathrm{coop}(R \triangleright N \triangleleft L)) \in \mathcal{A}_\cobj$, there exists a set of atomic IRSteps $C_\alpha \subseteq \mathcal{A}_\cobj$ such that $\forall\;\alpha_a \in C_\alpha.\;\alpha_a \prec \alpha $ and
  \[
    \indAct^{\cup} = \{\indAct \,|\, \exists\,(\indAct, \mathrm{atom}(\ldots)) \in C_\alpha\}\;\wedge\; N = \sum \{(\rscope \circ \redproj)(\alpha_a) \,|\, \alpha_a \in C_\alpha\}
  \]
\item for every IRStep $\alpha = (\_, \mathrm{atom}/\mathrm{coop}(R \triangleright N \triangleleft L)) \in \mathcal{A}_\cobj$, the anchor $N$ of an atomic $\alpha$ and the right-mover $R$ of a cooperative $\alpha$ either contains a single access (read or write) of a global variable, or is $(\rscope \circ \redproj)(\alpha_a)$ for an atomic IRStep $\alpha_a \in \mathcal{A}_\cobj$ with $\alpha_a \prec \alpha$
\item for any two cooperative IRSteps $(\_, \mathrm{coop}(R_1 \triangleright N \triangleleft L_1))$ and $(\_, \mathrm{coop}(R_2 \triangleright N \triangleleft L_2))$ in $\mathcal{A}_\cobj$ sharing the anchor $N$, $R_1 \swaprel R_2$ and $L_1 \swaprel L_2$.
\item for every cooperative $\alpha \in \mathcal{A}_\cobj$ and $\alpha_a \in C_\alpha$, $\redproj(\alpha_a) \orthog \redproj(\gamma)$ for every $\gamma \in \mathcal{A}_\cobj$ with $\gamma \neq \alpha_a$ and $\gamma \not\prec \alpha_a$, and every cooperative $\alpha' \in \mathcal{A}_\cobj$ with $\alpha_a \in C_{\alpha'}$ has the anchor of $\alpha$.
\end{enumerate}
Here, $\kexp_1 \swaprel \kexp_2$ holds if $(x, y) \in I$ and $(y, x) \in I$ for every label $x$ of $\kexp_1$ and $y$ of $\kexp_2$.
The first condition anchors every cooperative reduction in preceding atomic IRSteps, so that its failure scenarios align with concrete successful executions.
The second condition makes the preconditions of the proof rules attainable: each atomic anchor and each cooperative $R$-mover has a single global access or is made atomic by a preceding IRStep.
We explain in \cref{sec:proof-rules} why the $R$-mover requires atomicity, while the $L$-mover can be reasoned about by the rules in Fig~\ref{fig:reductiveness-rules}.
The third condition allows cooperative IRSteps that share an anchor to be merged, as shown below.
The fourth condition keeps anchor paths out of the paths of other IRSteps, and merges cooperative IRSteps whose anchors share an atomic IRStep.

We say that $\mathcal{A}_\cobj$ is \emph{covering} if for each operation implementation $\kexp_{\mathrm{op}}$, there exists $\mathcal{A}_{\mathrm{op}} \subseteq \mathcal{A}_\cobj$ whose maximal IRSteps \emph{cover} it, i.e.,
  \[
    \kexp_{\mathrm{op}} \leq \Big(\sum \{(\rscope \circ \redproj)(\alpha) \,|\, \alpha \in \mathcal{A}_{\mathrm{op}} \text{ is $\prec$-maximal in } \mathcal{A}_\cobj\} + \sum \{N \,|\, (\_, \mathrm{coop}(R \triangleright N \triangleleft L)) \in \mathcal{A}_{\mathrm{op}}\}\Big)^*
  \]
Covering requires every path of the implementation to decompose into the thread-local paths of maximal IRSteps, namely their scopes and, for cooperative IRSteps, their anchors.
Only atomic IRSteps precede others, so every cooperative IRStep is maximal, and atomic IRSteps that precede through an anchor are covered by it.

\paragraph{Canonicalization}
Given a collection of IRSteps, their induced reductions can be applied in sequence.
The sequential composition of two IRSteps is the functional composition of their trace restrictions, $[\![\alpha_1;\alpha_2]\!] = [\![\alpha_2]\!]\circ [\![\alpha_1]\!]$.

% \begin{definition}[Soundness of IRSteps Sequences]
%   Given a concurrent object $\cobj$, a sequence of IRSteps $(\alpha_i)^n_{i=1}$ is \emph{sound} for $T \subseteq Traces(\cobj)$ if the trace sets defined by $T_0 = T$ and $T_{i} = [\![\alpha_i]\!](T_{i-1})$, for $1 \leq i \leq n$, form a chain of reductions $T = T_0 \refordinv T_1 \refordinv \ldots \refordinv T_n$.
% \end{definition}

% In the next section, we present proof rules that establish the soundness of IRSteps sequences compositionally, by reducing them to local proof obligations for individual reduction steps.

Two cooperative IRSteps that share an anchor cannot both be applied: each restriction requires the blocks around an anchor occurrence to contain only its own movers, so a block that mixes both kinds of surrounding paths realizes neither.
We therefore collapse them and apply them as one.
For an anchor $N$, let $\mathcal{C}_N = \{(\indAct_{i_k}^{\cup}, \mathrm{coop}(R_k \triangleright N \triangleleft L_k))\}_{k \in K}$ be the set of cooperative IRSteps of $\mathcal{A}_\cobj$ with anchor $N$, indexed by a finite set $K$.
Its \emph{collapse} is the cooperative IRStep
\[
  \textstyle\bigsqcup \mathcal{C}_N \triangleq \big(\bigcup_{k \in K}\indAct_{i_k}^{\cup},\; \mathrm{coop}(\sum_{k \in K} R_k \triangleright N \triangleleft \sum_{k \in K} L_k)\big).
\]
The \emph{merged collection} of a well-formed collection $\mathcal{A}_\cobj$ keeps its atomic IRSteps and collapses its cooperative IRSteps per anchor:
\[
  \mathcal{A}_m \triangleq \{\alpha \in \mathcal{A}_\cobj \mid \alpha \text{ is atomic}\} \;\cup\; \{\textstyle\bigsqcup \mathcal{C}_N \mid \mathcal{C}_N \neq \emptyset\}.
\]
The merge is sound when its members are derived by \ruleref{Coop} (Lemma~\ref{lem:merge-sound}): condition (iii) makes the right-movers, and respectively the left-movers, of the members swappable, so each surrounding path moves into the block under the guards of its own IRStep.
The precedence order carries over to $\mathcal{A}_m$.
The Anchor case of $\prec$ depends only on the anchor and the induction actions, so every atomic predecessor of a merged IRStep through its anchor precedes the merged IRStep.
The Mover case is preserved, since $R_k \leq \sum_{k \in K} R_k$ for every $k \in K$.

An admissible linear extension $\prec_1$ of the precedence order on $\mathcal{A}_m$ enumerates $\mathcal{A}_m$ as a sequential composition $\alpha_1;\ldots;\alpha_n$, so that every IRStep is applied after all its predecessors.
Its application yields the \emph{canonicalization} of $\cobj$, denoted by $\cobjnf$, whose traces are defined by:
$$Traces(\cobjnf) = [\![\prec_1]\!](Traces(\cobj)).$$

% Now consider now an admissible linear extension $\prec_1$ of the precedence order on $\mathcal{A}_\cobj$.
% Provided that $\prec_1$ is sound for $Traces(\cobj)$, the resulting chain of reductions yield the \emph{canonicalization} of $\cobj$, denoted by $\cobjnf$, whose traces are defined by:
% \[
%   Traces(\cobjnf) = [\![\prec_1]\!](Traces(\cobj)).
% \]

\begin{theorem}[Closed form of the canonical traces]\label{th:main}
Let $\cobj$ be a concurrent object, $\mathcal{A}_\cobj$ a well-formed, covering, and orthogonal collection of sound IRSteps for $\cobj$ (Definition~\ref{def:irstep-sound}), the cooperative ones derived by \ruleref{Coop}, and $\mathcal{A}_m$ its merged collection. Let $r_{1},\ldots,r_{m}$ be the restriction patterns of the $\prec$-maximal IRSteps in $\mathcal{A}_m$. Then, for any admissible linear extension $\prec_1$ of $\prec$ on $\mathcal{A}_m$, the induced canonicalization $\cobjnf$ is a reduction of $\cobj$ and
% If $\prec_1$ is an admissible linear extension of the precedence order on $\mathcal{A}$, then 
$(r_{1} + \cdots + r_{m})^*$ is an abstraction of $\cobjnf$ over complete executions, that is:
\[
Traces(\cobjnf) \reford Traces(\cobj) \;\;\;\text{and}\;\;\; Traces(\cobjnf) \subseteq (r_{1} + \cdots + r_{m})^*.
\]
\end{theorem}

The proof details are in Apx.~\ref{apx:proofs}; we summarize them here.
Let $\alpha_1;\ldots;\alpha_n$ be the enumeration of $\mathcal{A}_m$ given by $\prec_1$, with $T_0 = Traces(\cobj)$ and $T_i = [\![\alpha_i]\!](T_{i-1})$.
Orthogonality places each $T_{i-1}$ among the contexts $\RC_{\alpha}$ of every member $\alpha$ of $\alpha_i$ (\cref{sec:proof-rules}), and since $\prec_1$ applies all predecessors first, well-formedness makes the preconditions hold in $T_{i-1}$, except those that \cref{lem:free-anchor} makes unnecessary.
Soundness of the members of $\alpha_i$, together with the merge argument above, then gives $T_{i-1} \refordinv T_i$, and transitivity of $\refordinv$ yields $Traces(\cobj) \refordinv Traces(\cobjnf)$.
For the closed form, covering carries over to $\mathcal{A}_m$, since a merged scope contains the scopes of the merged IRSteps, and decomposes every path of an operation of $\cobj$ into the scopes and anchors of maximal IRSteps, and orthogonality makes this decomposition unambiguous and non-interfering.
Since restriction patterns are closed under choice and concatenation, every trace of $\cobjnf$ belongs to $(r_1 + \cdots + r_m)^*$.

For convenience, the closed form can be expanded into smaller patterns, one per atomic anchor.
For the counter, $\llangle (R+S)[RIX+SDY](F+G)\rrangle$ expands into $\llangle (R+S)[RIX](F+G)\rrangle + \llangle (R+S)[SDY](F+G)\rrangle$ by the following lemma.

\begin{lemma}[Distribution over anchor choice]\label{lem:dist-seq-over-choice}
For a finite set $\kAnc_\cup$ of KAT expressions and KAT expressions $R$ and $L$,
$\llangle R [\sum_{\kAnc \in \kAnc_\cup} \kAnc] L \rrangle = \sum_{\kAnc \in \kAnc_\cup} \llangle R [\kAnc] L \rrangle$.
\end{lemma}
The lemma follows by unfolding the semantics of cooperative patterns, since concatenation distributes over union.

By well-formedness condition (i), the anchor of each cooperative IRStep in $\mathcal{A}_\cobj$ (and hence of each merged IRStep of $\mathcal{A}_m$, which shares the anchor of its members) is the sum of the scopes of its atomic predecessors.
Applying the lemma to the closed form of \cref{th:main} thus yields $(r_1 + \cdots + r_m)^* = (r'_1 + \cdots + r'_p)^*$, where each $r'_j$ is either the pattern $[R_j N_j L_j]$ of a maximal atomic IRStep, or $\llangle \sum_{k \in K_j}R_k [N_j] \sum_{k \in K_j}L_k \rrangle$, with $K_j$ indexing the cooperative IRSteps merged into a maximal one and $N_j$ the scope of a single atomic IRStep.

Soundness of the canonicalization relies on well-formedness, orthogonality, and the rule premises; covering is used only for the closed form.
Covering and the rule premises decide which objects admit a collection; the other conditions only govern how IRSteps interact.

IRSteps allow for a sound and automated derivation of a quotient expression, which was not possible in prior work~\cite{DBLP:journals/pacmpl/EneaK24}.
Furthermore, the quotient resulting from IRSteps can be refined into an automaton in which control states represent ADT abstract states, and transitions are labeled by IRSteps and are enabled whenever the paths of their atomic IRSteps are feasible.
For lack of space, we refer the reader to~\citet{DBLP:journals/pacmpl/EneaK24} for the relevant quotient automaton definitions.

%%% Local Variables:
%%% TeX-master: "paper"
%%% End:

%!TEX root = paper.tex
%\section{Reduction Proof Rules}
%\label{sec:proof-rules-v2}

\newcommand{\IStable}{\textit{IStable}}
\newcommand{\bk}{\textit{bk}}
\newcommand{\pre}{\textit{pre}}

% Proof rules (use Counter for examples)
\section{Proof Rules}
\label{sec:proof-rules}

Since reductions are defined over trace sets, we formulate the proof rules in terms of the trace restrictions of \cref{sec:irspecs}.
We first define the soundness of IRSteps and then give rules that establish it for atomic and cooperative IRSteps.
Throughout, let $\cobj$ be a concurrent object, $\mathcal{A}_\cobj$ a well-formed collection of its IRSteps, and $\mathcal{A}_m$ its merged collection (\cref{sec:main}).

\paragraph{Trace reduction contexts}
When IRSteps are applied in sequence, each one acts on a trace set already restricted by the IRSteps applied before it.
These need not precede it in the precedence order.
Since trace restrictions are intersections, such a trace set is $Traces(\cobj)$ intersected with the restrictions applied so far.
The IRSteps are applied in merged form, so these restrictions come from $\mathcal{A}_m$.
Let $\mathit{members}(\beta) = \{\beta\}$ for an atomic $\beta \in \mathcal{A}_m$ and $\mathit{members}(\bigsqcup \mathcal{C}_N) = \mathcal{C}_N$, and let $\widehat{\alpha}$ be the IRStep of $\mathcal{A}_m$ with $\alpha \in \mathit{members}(\widehat{\alpha})$.
For $\alpha \in \mathcal{A}_\cobj$, the set of \emph{trace reduction contexts} of $\alpha$ is
\[
  \RC_\alpha \triangleq \Big\{\, Traces(\cobj) \cap \textstyle\bigcap_{\beta \in B} [\![\beta]\!](Traces(\cobj)) \;\Big|\; B \subseteq \mathcal{B}_\alpha\Big\},
\]
\[
  \mathcal{B}_\alpha \triangleq \{\beta \in \mathcal{A}_m \mid \beta \prec \widehat{\alpha} \;\vee\; (\alpha \notin \mathit{members}(\beta) \wedge \forall \beta' \in \mathit{members}(\beta).\; \redproj(\beta') \orthog \redproj(\alpha))\}.
\]
Thus $\mathcal{B}_\alpha$ holds the predecessors of $\widehat{\alpha}$, whose paths factor through its pattern, and IRSteps whose members are orthogonal to $\alpha$.
If $\mathcal{A}_\cobj$ is well-formed and orthogonal, the moves of the proof rules stay in $T \in \RC_\alpha$ (Lemma~\ref{lem:block-pres}).
Quantifying over all subsets of $Traces(\cobj)$ would be too strong: a reduction reorders traces, and an arbitrary trace set need not contain the reordered traces.

\paragraph{Pattern reductions}
For restriction patterns $r_1$ and $r_2$, we write $r_1 \refordinv_\alpha r_2$ if
% \[
%   \forall\, T \in \RC^*_\alpha.\;\; T\langle r_1\rangle \refordinv T\langle r_2\rangle.
% \]
\[
  r_2 = \redproj(\alpha) \;\wedge\; \forall\, T \in \RC_\alpha.\;\; T\langle r_1\rangle = T \;\Rightarrow\; T \refordinv [\![\alpha]\!](T).
\]
The pattern $r_1$ acts as a precondition: the judgment concerns only contexts that already realize $r_1$.
For IRSteps $\alpha_1, \ldots, \alpha_n$, we write $r_1 \refordinv_{\alpha_1,\ldots,\alpha_n} r_2$ if
\[
  r_2 = \textstyle\sum_{i} \redproj(\alpha_i) \;\wedge\; \forall\, T \in \bigcap_{i} \RC_{\alpha_i}.\;\; T\langle r_1\rangle = T \;\Rightarrow\; T \refordinv [\![\alpha_1;\ldots;\alpha_n]\!](T).
\]
By \cref{sec:irspecs}, $[\![\alpha_1;\ldots;\alpha_n]\!](T) = T\langle r_2\rangle$ for atomic $\alpha_i$.
For a trace set $T$, we write $r_1 \refordinv r_2$ if $T\langle r_1\rangle \refordinv T\langle r_2\rangle$.
The rule \textsc{Trans} chains judgments: if $r_1 \refordinv r_2$, $r_2 \refordinv_\alpha r_3$, and $T\langle r_2\rangle \in \RC_\alpha$, then $r_1 \refordinv r_3$, since every trace realizing $r_3 = \redproj(\alpha)$ also realizes the precondition $r_2$.

\begin{definition}[Soundness of IRSteps]\label{def:irstep-sound}
  An atomic IRStep $\alpha = (\indAct, \mathsf{atom}(R \triangleright N \triangleleft L)) \in \mathcal{A}_\cobj$ is \emph{sound} if $[N] \refordinv_\alpha [RNL]$.
  A cooperative IRStep $\alpha = (\indAct^\cup, \mathsf{coop}(R \triangleright N \triangleleft L)) \in \mathcal{A}_\cobj$ is \emph{sound} if $[R + N] \refordinv_\alpha \llangle R[N]L\rrangle$.
\end{definition}
Soundness thus requires a reduction only in contexts that realize the precondition.
Assume that $\mathcal{A}_\cobj$ is orthogonal.
Then, given an admissible linear extension $\prec_1$ of $\prec$ on $\mathcal{A}_m$ (\cref{sec:quotient}) and an IRStep $\beta \in \mathcal{A}_m$, the trace set to which $\prec_1$ applies $\beta$ lies in $\RC_\alpha$ for every $\alpha \in \mathit{members}(\beta)$.
Indeed, each IRStep applied before $\beta$ either precedes $\beta$ or is $\prec$-incomparable with it, and in the latter case its members are orthogonal to $\alpha$.
Moreover, $\prec_1$ applies all predecessors of $\alpha$ before $\beta$, which establishes the precondition of $\alpha$: well-formedness condition (i) isolates the anchor of a cooperative $\alpha$, and condition (ii) the anchor of an atomic $\alpha$ and the right-mover of a cooperative one, unless they have a single global access.
An anchor or right-mover with a single global access needs no precondition:
\begin{lemma}\label{lem:free-anchor}
  Let $\alpha$ be an atomic IRStep whose anchor $\kAnc$, or a cooperative IRStep whose right-mover $\kMovR$, accesses $XG$ in at most one label of each path.
  If the premises of \ruleref{Atom} (resp.\ \ruleref{Coop}) hold for $\alpha$, then $T \refordinv [\![\alpha]\!](T)$ for every $T \in \RC_\alpha$ (resp.\ with $T[\kAnc] = T$).
\end{lemma}
The proof follows those of the rules, but first gathers the other labels of each moved $\kAnc$-path (resp.\ $\kMovR$-path) around its global access: they access only local variables, so they commute with every event of another thread (Apx.~\ref{apx:proofs}).

The proof rules below establish the judgments of Definition~\ref{def:irstep-sound} for IRSteps.
Their contextual semi-commutativity premises for right- and left-moving KAT expressions, $\commRM{(R)_{t}}{Q_{t}}$ and $\commLM{Q'_{t}}{(L)_{t}}$, are detailed in Apx.~\ref{sec:contextual-comm}.
The judgment $\commRM{(R)_{t}}{Q_{t}}$ states that every $R$-path of thread $t$ can be moved to the right, past any fragment of other threads that ends in a state satisfying $Q_t$, and $\commLM{Q'_{t}}{(L)_{t}}$ states symmetrically that every $L$-path can be moved to the left, past any fragment that starts in a state satisfying $Q'_t$.
These judgments are derived compositionally from contextual semi-commutativity facts about primitive actions, by rules that follow the structure of KAT expressions and propagate the guard along sequencing and iteration with Dijkstra's weakest-precondition transformer $\wpre$.

%
%Since our presentation starts from a concrete concurrent implementation and derives progressively reductions for it, we reason upward from less-reduced to more-reduced objects. Accordingly, in the next rules we use an inverse order $\refordinv$, where the less-reduced object (higher degree of interleaving) appears on the left-hand side and the more-reduced object appears on the right-hand side.
% 

\begin{figure}[t]
  \begin{mathpar}
    \inferLC{Atom}
    {\indAct \xleftrightarrow{\;t_i\;} \kMovR \kAnc \kMovL  \quad
      \fselfovl([RNL]) = \emptyset \quad
      \asst{Q_{t_i}} \kAnc_{t_i} \asst{Q'_{t_i}} \quad
      \commRM{(\kMovR)_{t_i}}{Q_{t_i}} \quad
      \commLM{Q'_{t_i}}{(\kMovL)_{t_i}}
    }
    {[\kAnc] \refordinv_\alpha [\kMovR \kAnc \kMovL]}
    {$[\,\forall\; t_i \in \tids\,]$}
    %%%
    \and \\\\
    %%%
    \inferLC{ASeq}
    {[N_i] \refordinv_{\alpha_i} [R_i N_i L_i] \\
      [R_iN_iL_i] \orthog [R_jN_jL_j]
    }
    {
      [\textstyle\sum_{i} N_i] \refordinv_{\alpha_1,\ldots,\alpha_n} [\textstyle\sum_{i} R_i N_i L_i]
    }
    {$[\,\forall\; i \neq j \leq n\,]$}
  \end{mathpar}
  \caption{\label{fig:atom-rules} Proof rules for reductions induced by \emph{Atom} IRSteps.}
\end{figure}

\subsection{Atomic reductions}

The rule \ruleref{Atom} in Figure~\ref{fig:atom-rules} establishes an \emph{atomicity reduction} induced by $\alpha = (\indAct, \mathsf{atom}(\kMovR \triangleright\kAnc \triangleleft\kMovL))$. The variable $t_i$ in the rule is universally quantified.
Intuitively, it captures the fact that all executions in which the control paths represented by $\kMovR \kAnc \kMovL$ are performed by a thread $t_i$ and interleaved with statements from concurrent threads can be simulated by executions in which these paths can be executed in isolation.

%Recall that $\tau|_t$ denotes the projection of a trace $\tau$ onto thread $t$, which preserves the program order of the events of $t$.
%
The premise $\indAct \xleftrightarrow{\;t_i\;} \kMovR \kAnc \kMovL$ is a shorthand for a family of order-preserving bijections $\occfn{\indAct}{\tau|_{t_i}} \to \occfn{\kMovR \kAnc \kMovL}{\tau|_{t_i}}$, for $\tau \in Traces(\cobj)$, which map occurrences of induction action to occurrences of control paths described by $\kMovR \kAnc \kMovL$ in any thread projection.
%
%
%Since $\mathsf{atom}$ reductions express coarse-grained atomicity within each method's implementation, this condition can be argued about through syntactic lenses at the level of the object's methods.
%
Such a family of bijections exists if the following conditions hold (Apx.~\ref{apx:proofs}):
\begin{enumerate}[label=(\roman*)]
\item $\kMovR \kAnc \kMovL \leq \mathrm{Any}_{\neg\indAct} \,\indAct \,\mathrm{Any}_{\neg\indAct}$
\item $\forall\; \alpha' \in \mathcal{A}_\cobj.\; \alpha' \neq \alpha \wedge \alpha \prec \alpha' \Rightarrow (\rscope \circ \redproj)(\alpha') \leq \mathrm{Any}_{\neg\indAct} \,\indAct \,\mathrm{Any}_{\neg\indAct} + \mathrm{Any}_{\neg\indAct}$
\item $\forall\; \alpha' \in \mathcal{A}_\cobj.\; \alpha' \neq \alpha \wedge \alpha \not\prec \alpha' \Rightarrow (\rscope \circ \redproj)(\alpha') \cap (\mathrm{Any}\,\indAct\,\mathrm{Any}) = \emptyset$ 
\end{enumerate}
These conditions require that the induction action $\indAct$ occurs exactly once in the restriction pattern $\kMovR \kAnc \kMovL$, at most once in the scope of any IRStep following $\alpha$ in the precedence order, and it nowhere in the scope of a distinct IRStep unrelated by it.

The premise $\fselfovl([RNL]) = \emptyset$ excludes IRSteps whose restriction pattern $[RNL]$ self-overlaps.
% Specifically, it rules out nonempty proper sequences of labels that are both suffixes and prefixes of $RNL$.
This guarantees that occurrences of the atomic block do not overlap inside a trace.

The triple $\asst{Q_{t_i}} {N_{t_i}}\asst{Q'_{t_i}}$ is called a \emph{grounding Hoare triple}. It is required that $Q_{t_i}$ is a guard that holds in every execution immediately before every occurrence of $N_{t_i}$, and that the triple is a valid Hoare triple.
Our tool takes $Q_{t_i} = \wpre(N_{t_i}, True)$, the weakest condition under which $N_{t_i}$ is enabled, and then $Q'_{t_i} = \spost(N_{t_i}, Q_{t_i})$, the strongest condition holding after executing $N_{t_i}$ from a state satisfying $Q_{t_i}$. By construction, $Q_{t_i}$ meets this requirement and the triple is valid.

\begin{example}\label{ex:atom-counter}
Consider, in the counter example, the atomic IRStep $\alpha_{\mathit{incS}}$ that corresponds to a successful increment of the counter.
In its grounding Hoare triple for thread $t_i$, $Q_{t_i}$ is $c_{t_i} = ctr$, representing states where thread $t_i$ observes a local copy of the global counter,  and $Q'_{t_i}$ is $\exists\,oldCtr.\; ctr = oldCtr + 1 \land c_{t_i} = oldCtr$, indicating that the global counter has been incremented while the local value $c_{t_i}$ observed by thread $t_i$ still reflects the pre-update state.
\end{example}

The rule \ruleref{ASeq} in Figure~\ref{fig:atom-rules} composes $n$ atomic reductions into a single one.
The orthogonality side condition ensures that the atomic patterns do not overlap, so that the reductions can be applied in sequence: restricting a context of $\alpha_j$ by $\alpha_i$ yields again a context of $\alpha_j$.
%Under this assumption, the conclusion combines them by nondeterministic choice.
%Specifically, an execution whose anchor is drawn from $\kAnc_1 + \kAnc_2$ is reduced to the corresponding restriction pattern drawn from $\kMovR_1\kAnc_1\kMovL_1 + \kMovR_2\kAnc_2\kMovL_2$.
Thus, \ruleref{ASeq} expresses composition of orthogonal atomic reductions.

\begin{figure}[t]
  \begin{mathpar}
    \inferLC{Coop}{
      \indAct^{\cup} \xleftrightarrow{\;t_i\;} \kAnc \\
      t_j \neq t_i \\
      Q_{t_j} = \spost((\kMovR)_{t_j}, True) \\
      Q'_{t_j} = \spost((\kAnc)_{t_i}, Q_{t_j}) \\\\
      \IStable(Q_{t_j}, \overline{\bk(N)})\\
      \bk(N) \overset{t_i}{\leftrightarrow} N \\
      Q_{t_j} \Rightarrow \neg\pre((\kMovL)_{t_j}) \\\\
      \fselfovl(\llangle R[N]L\rrangle) = \emptyset \\
      \commRM{(\kMovR)_{t_j}}{Q_{t_j}} \\
      \commLM{Q'_{t_j}}{(\kMovL)_{t_j}} \\
      \kMovR \swaprel \kMovR \\
      \kMovL \swaprel \kMovL
    }
    { [\kMovR + \kAnc] \refordinv_\alpha \llangle\kMovR[\kAnc]\kMovL\rrangle}
    {$[\,\forall\; t_i,t_j \in \tids\,]$}
  \end{mathpar}
  \caption{\label{fig:coop-rules} Proof rules for reduction induced by \emph{Coop} IRSteps}
\end{figure}

\subsection{Cooperative reductions}

For a cooperative IRStep $\alpha = (\indAct^{\cup}, \mathsf{coop}(\kMovR \triangleright \kAnc \triangleleft \kMovL))$, the conclusion of \ruleref{Coop} states that executions where the anchor $N$ and the right-mover $R$ occur atomically can further be normalized into a cooperative block, where an arbitrary number of threads have their $R$-paths and $L$-paths surrounding an $N$-path executed by a distinct thread.
The rule captures the interplay between two universally quantified and distinct threads $t_i$ and $t_j$. The thread $t_j$ executes an $R$-path and is suspended, then the thread $t_i$ executes an anchor $N$-path, after which the thread $t_j$ resumes and continues with an $L$-path. 

The premise $\indAct^{\cup} \overset{t_i}{\leftrightarrow} \kAnc$ requires a bijective correspondence between occurrences of induction actions in the set $\indAct^{\cup}$ and occurrences of $\kAnc$ in the projection of the trace onto thread $t_i$.
As for \ruleref{Atom}, this bijection is obtained piecewise from those of the atomic IRSteps whose patterns form the anchor (well-formedness condition (i)).

The premise $Q_{t_j} = \spost((\kMovR)_{t_j}, True)$ computes the contextual guard $Q_{t_j}$ of right-mover paths via strongest postcondition.
  Recall that for right-mover $R$ to semi-commute to the right up to the anchor, we require that the contextual guard abstract the trace fragments ending before the anchor.
  The argument that $Q_{t_j}$ is a sound abstraction is twofold.
  Firstly, the precondition $[R + N]$ limits the reduction to contexts in which every $R$-path, like every $N$-path, executes without interruption.
  This is the role of $R$ on the left-hand side: it records that the $R$-paths have already been made atomic (this holds in every trace set to which $\prec_1$ applies $\widehat{\alpha}$, see after Definition~\ref{def:irstep-sound}).
  Hence $Q_{t_j}$ holds immediately after every $R$-path.
  The $L$-paths need no such precondition, since $Q'_{t_j}$ is needed only right after the anchor.
  Secondly, the premise $\IStable(Q_{t_j}, \overline{\bk(N)})$ guarantees that, for any thread-indexed path in $R$ that occurs between two occurrences of $N$-paths, $Q_{t_j}$ still holds immediately before the later $N$-path, which justifies commuting the $R$-path into the cooperative block.

The \emph{bijective support} $\bk(N)$ is the set of actions in $N$ whose occurrences in a thread projection are in bijective correspondence with the $N$-paths, as stated by the premise $\bk(N) \overset{t_i}{\leftrightarrow} N$.
Its complement $\overline{\bk(N)}$ contains the remaining actions and tests.
Given a guard $Q_{t_j}$ and a set of actions $Act$, we define the interference stability condition as:
\[
  \IStable(Q_{t_j}, Act) \;\triangleq\; \forall a \in Act,\; t_k \in \tids.\;
  t_k \neq t_j \Rightarrow \{\, Q_{t_j} \wedge \pre(a_{t_k}) \,\}\; a_{t_k}\; \{\, Q_{t_j} \,\},
\]
where $\pre(a_{t_k})$ denotes the state assertion characterizing the precondition under which action $a$ is enabled for thread $t_k$.
Thus, once $Q_{t_j}$ holds between two consecutive $N$-paths, only an action in $\bk(N)$, and hence only an $N$-path, can invalidate it.
The premise $Q_{t_j} \Rightarrow \neg\pre((\kMovL)_{t_j})$, where $\pre((\kMovL)_{t_j})$ is the disjunction of $\pre(a_{t_j})$ over the first labels $a$ of $L$-paths, requires $Q_{t_j}$ to disable $L$.
With $\IStable$, it guarantees that an $N$-path of another thread executes between every $R$-path and the $L$-path that follows it, so every surrounding path has an anchor.

The premise  $Q'_{t_j} = \spost((\kAnc)_{t_i}, Q_{t_j})$ defines the sound guard for thread $t_j$ that observes the effect of the execution of anchor $N_{t_i}$ by thread $t_i$.

\begin{example}\label{ex:coop-counter}
For the counter IRStep $\alpha_{\mathit{incF}}$, $Q_{t_j}$ is $c_{t_j} = ctr$: the local copy of the counter held by $t_j$ is current.
The anchor $N$, executed by another thread $t_i$, is a nondeterministic choice between the paths \lstinline|int c = ctr; cas(ctr, c, c+1); return c| and \lstinline|int c = ctr; cas(ctr, c, c-1); return c|.
Hence $Q'_{t_j} = \spost((N)_{t_i}, Q_{t_j})$ is $ctr = c_{t_j} + 1 \vee ctr = c_{t_j} - 1$: the anchor has moved the counter by one since $t_j$ read it.
This implies $c_{t_j} \neq ctr$, which enables the failing CAS $F$, whereas $Q_{t_j}$ disables it.
See Apx.~\ref{apx:conquoer} for all guards used in the rules for counter.
\end{example}

The premise $\fselfovl(\llangle R[N]L\rrangle) = \emptyset$ plays the same role as in \ruleref{Atom}.
The contextual movers bring the paths of $t_j$ next to the anchor, and $R \swaprel R$ and $L \swaprel L$ let these paths be reordered within the block.

\begin{theorem}[Rule soundness]\label{th:rules-sound}
  The proof rules \ruleref{Atom}, \ruleref{ASeq}, and \ruleref{Coop} are sound.
\end{theorem}
Each rule is proved sound separately in Apx.~\ref{apx:proofs}.

\begin{figure}[t]
  \scriptsize
  \begin{mathpar}
    \inferrule*[left=\textsc{Trans}]
    {\inferrule*{ }{\cobj^* \refordinv [I{+}D]} \\
      \inferrule*[left=\fakeruleref{ASeq}]
      {
        \inferrule*[left=\fakeruleref{Atom}]
        {\commRM{R_{t_i}}{Q_{t_i}} \\ \commLM{Q'_{t_i}}{X_{t_i}} \\ \cdots}
        {[I] \refordinv_{\alpha_{\mathit{incS}}} [RIX]}
        \\
        \inferrule*[left=\fakeruleref{Atom}]
        {\commRM{S_{t_i}}{Q_{t_i}} \\ \commLM{Q'_{t_i}}{Y_{t_i}} \\ \cdots}
        {[D] \refordinv_{\alpha_{\mathit{decS}}} [SDY]}
        \\ \cdots
      }
      {[I{+}D] \refordinv_{\alpha_{\mathit{incS}},\alpha_{\mathit{decS}}} [RIX{+}SDY]}}
    {\cobj^* \refordinv [RIX{+}SDY]}
    \\
    \inferrule*[left=\textsc{Trans}]
    {\inferrule*{ }{[RIX{+}SDY] \refordinv [R{+}RIX{+}SDY]} \\
      \inferrule*[left=\fakeruleref{Coop}]
      {\commRM{R_{t_j}}{Q_{t_j}} \\ \commLM{Q'_{t_j}}{F_{t_j}} \\ \cdots}
      {[R{+}RIX{+}SDY] \refordinv_{\alpha_{\mathit{incF}}} \llangle R[RIX{+}SDY]F\rrangle}}
    {[RIX{+}SDY] \refordinv \llangle R[RIX{+}SDY]F\rrangle}
  \end{mathpar}
  \caption{\label{fig:counter-derivation} Derivations for the counter IRSteps. The derivation for $\alpha_{\mathit{decF}}$ is the same, with $S$ and $G$ in place of $R$ and $F$. The dots elide the remaining premises.}
\end{figure}

\begin{example}[Deriving the counter quotient]\label{ex:counter-derivation}
\Cref{fig:counter-derivation} shows the derivations for the counter.
Let $\cobj^*$ denote the pattern realized by every trace of $\cobj$, so that $T\langle\cobj^*\rangle = T$.
Both derivations chain a trivial reduction with a rule by \textsc{Trans}; $T$ is the trace set produced so far, which lies in the required contexts (see after Definition~\ref{def:irstep-sound}).
The trivial reductions are equalities: a single label is never interrupted, so $[I{+}D]$ restricts nothing, and $[R]$ adds nothing to $[RIX{+}SDY]$.
The top derivation reduces $\cobj^*$ to $[RIX{+}SDY]$ by \ruleref{ASeq}, from one \ruleref{Atom} derivation per successful operation.
The bottom derivation starts from this result and applies \ruleref{Coop} to $\alpha_{\mathit{incF}}$, reducing $[RIX{+}SDY]$ to $\llangle R[RIX{+}SDY]F\rrangle$; the trivial reduction establishes the precondition of \ruleref{Coop}.
Since $\alpha_{\mathit{incF}}$ and $\alpha_{\mathit{decF}}$ share their anchor, the merged collection (\cref{sec:main}) collapses them into $(\{I,D\}, \mathsf{coop}(R{+}S \triangleright RIX{+}SDY \triangleleft F{+}G))$, whose pattern $\llangle (R{+}S)[RIX{+}SDY](F{+}G)\rrangle$ gives the layers of the quotient (\cref{eq:quotient}).
\end{example}

%%% Local Variables:
%%% TeX-master: "paper"
%%% End:

%\input{prelim.tex}

%\input{ind-red-tuples}

%\input{proof-rules}

\section{Implementation}
\label{sec:impl}

The proof rules in Sec.~\ref{sec:proof-rules} reduce IRStep reasoning to obligations that are automation-friendly. We built an end-to-end prototype in OCaml called \Tool{}\footnote{Short for ``Quotient Refiner.'' We plan to publicly release \Tool{}. The \Tool{} source and case study implementations/results are available in the supplement.} that implements all of the automation.
\Tool{} consumes an input object with method implementations written in a C-like source language with arrays, references, and heap-allocated structures (examples in Apx.~\ref{apx:conquoer}). As a first step, statements need to be given identifiers and the program needs to be translated to a KAT-friendly structure. Users can do this manually, or else \Tool{} automatically translates to a labeled version of the source. 
Users then write ASCII IRSteps in a corresponding \texttt{.irspecs} file (we will see an example in Fig.~\ref{fig:msq} and all examples' IRSteps are given in Apx.~\ref{apx:conquoer}).
\Tool{} then performs the following and outputs a detailed report showing each obligation and its result (full output in Apx.~\ref{apx:conquoer}).

{\bf (1) Calculates commutativity guards} (the guards $Q/Q'$ of the \textsf{atom} and \textsf{coop} proof rules) using strongest postcondition and weakest precondition.

{\bf (2) Checks automaton conditions}: bijectivity, orthogonality (non-overlapping and non-factoring), and coverage. \Tool{} translates the programs to automata, constructs the various automaton conditions (prefix/suffix closure, inclusion in $\mathrm{Any}_{\neg \indAct} \indAct \mathrm{Any}_{\neg \indAct}$, etc) and dispatches queries to \texttt{libmata}~\cite{libmata}.

{\bf (3) Verifies semantic conditions}: semi-commutativity (left/right movers), Hoare triples, subsumption (entailments in Fig~\ref{fig:reductiveness-rules} for commutativity of tests), and interference stability.
These semantic conditions are translated to the Veracity language~\cite{DBLP:journals/pacmpl/ChenFKP22} which can verify code commutativity through a reduction to SMT via Servois2~\cite{DBLP:conf/atva/ChenFNPBK23}. 
\Tool{} translates each condition to Veracity \texttt{commute} blocks. 
All thread-local variables of type $\tau$ are translated to \textsf{Array}$(\mathbb{N}, \tau)$ types so they can be thread-indexed.
We extended Veracity's \texttt{commute\_right} primitive with a new \texttt{commute\_right\_ctx} primitive meaning semi-commutativity up to a guard (i.e. Def~\ref{def:cmover}). This allowed right-mover queries $\commRMi{t_j}{\kMovR}{Q}$ to be discharged by constructing a program of the form:\\
$
\texttt{              commute\_right\_ctx} \; (\text{\it global inv}) \;
          \{ \; \kMovR \; \} \;  \{\;  \texttt{havoc}(\text{\it shared memory}_{t_j}) \}
         \; \texttt{context}: \mathit{Q} %^{t_i}_{t_j}
$\\
The right-mover precondition {\it global inv} above involves simple facts about the ADT such as \texttt{Head$\neq$null \&\& Tail$\neq$null} for MSQ. The shared memory and guard operations are re-written so that they are indexed by the appropriate thread IDs (following the proof rules). \Tool{} also generates a Veracity  obligation to verify that all actions preserve {\it global inv}.

\added{We also extended Veracity to support more advanced commutativity reasoning. For lack of space, these are discussed in Apx.~\ref{apx:veracity-extensions} and include:
heap support, 
detecting read-only globals,
a ``past-value read'' statement (denoted \texttt{tloc x $\in$ e;}) which read some value a location
\emph{may} have held,
invariants with reachability relations,
CASes (denoted \texttt{ICAS}) which carry small invariants
and a liveness analysis for dead locals.
}

\emph{Interactivity.} \Tool{}'s automation can guide users (or AI agents) through the process of writing IRSteps by reporting errors that indicate what to fix next. 
\added{For example, 
two coops that have an overlapping prefix can be merged,
a read that fails left-mover could be bracketed with its successor,
or a long control-flow path may fail an Atom check and need to be split.
}
We illustrate this in Sec.~\ref{sec:cases}.

%\red{cut this par? }A user can organize work into two phases. In a first phase, write IRSteps to cover all paths, initially allowing long control-flow paths without worrying about atomic sections. \Tool{} reports uncovered paths as counterexamples and flags bijectivity violations (requiring spec refinement) or orthogonality violations (requiring narrowing). Once coverage is complete, a second phase focuses on semantic conditions, e.g., verifying left/right movers. If a path fails the atomicity check, the user creates a new \textsf{atom} rule. If movers cannot move far enough, the user may revisit the first phase to make control-flow paths more fine-grained.

\newcommand\failct[1]{({-}{#1}) }

\begin{table}[t]\centering\footnotesize\setlength{\tabcolsep}{1.5pt}
\caption{\label{table:eval} Results of applying \Tool{} to verify IRSteps for various canonical object implementations (the counter here does not decrement below 0).}
\vspace{-2mm}
%\input{conquoer_results_20260709_232446}
% ConQuoer benchmark results — generated 20261014_105319
\begin{tabular}{lrr|rrrrrrr|rrrrr|rr}
\toprule
 & &  & \multicolumn{6}{c}{\textbf{Semantic Queries}} &  & \multicolumn{4}{c}{\textbf{Automaton Queries}} &  & \multicolumn{2}{c}{\textbf{Total}} \\
\cmidrule(lr){4-9}\cmidrule(lr){11-14}\cmidrule(lr){16-17}
\textbf{Benchmark} & \textbf{LOC} & \textbf{Specs} & \textbf{HTrp} & \textbf{RMov} & \textbf{LMov} & \textbf{Subs} & \textbf{SGA} & \textbf{IStbl} & \textbf{Time} & \textbf{Cov} & \textbf{NO} & \textbf{NSO} & \textbf{Bij} & \textbf{Time} & \textbf{Queries} & \textbf{Time} \\
\midrule
Treiber & 29 & 6 & 5 & 4 & 4 & 2 & 4 & 10 & 1.1s & 2 & 16 & 6 & 29 & 0.0s & 82 & 1.1s \\
MS-Queue & 51 & 15 & 15 & 22 & 9 & 6 & 13 & 176 & 6.5s & 3 & 180 & 15 & 210 & 0.1s & 650 & 6.5s \\
Counter & 24 & 5 & 4 & 4 & 2 & 2 & 3 & 10 & 0.6s & 2 & 12 & 5 & 21 & 0.0s & 66 & 0.6s \\
Elim-Stack & 100 & 23 & 23 & 38 & 20 & 2 & 16 & 106 & 79.7s & 2 & 498 & 23 & 525 & 0.1s & 1253 & 79.7s \\
RDCSS & 80 & 20 & 20 & 19 & 7 & 8 & 19 & 487 & 6.1s & 1 & 354 & 20 & 387 & 0.1s & 1323 & 6.1s \\
SLS-Queue & 146 & 49 & 45 & 56 & 30 & 17 & 29 & 1458 & 27.9s & 2 & 2062 & 49 & 2256 & 0.3s & 6005 & 27.9s \\
\midrule
\textbf{Total} &  &  & 112 & 143 & 72 & 37 & 84 & 2247 & 121.9s & 12 & 3122 & 118 & 3428 & 0.5s & 9379 & 121.9s \\
\bottomrule
\end{tabular}

\end{table}

\section{Case Studies}
\label{sec:cases}

We evaluated (i) whether IRSteps could be written and (ii) whether the semantic commutativity/Hoare conditions and automaton orthogonality, bijectivity and coverage conditions could be automatically validated. To that end, we used \Tool{} to guide the process of writing and validating IRSteps for several canonical examples from the literature:
\begin{itemize}
\item Treiber's Stack~\cite{IBMTR:Treiber86}. Unboundedly many threads performing push/pop operations.
\item Hendler {\it et al.}~Elimination Stack~\cite{DBLP:conf/spaa/HendlerSY04}. Uses Treiber as a basic object and provides another layer of synchronization where a thread attempting a pop can consume the value arriving from a concurrent thread attempting a push. This involves multiple CAS operations on two arrays (one to announce thread descriptors and another to perform the ``collision'').
\item Michael-Scott Queue~\cite{DBLP:conf/podc/MichaelS96}.  An unbounded, non-blocking queue.
% that supports unboundedly many threads concurrently enqueuing/dequeuing.
\item Harris {\it et al.}~Restricted Double-Compare, Single-Swap (RDCSS)~\cite{DBLP:conf/wdag/HarrisFP02}. A non-blocking object consisting of a Data register and a Control register, with threads attempting to ``write'' by updating the Data register, but only if both Data \& Control have an expected value. Threads may ``help'' if one thread has begun but not completed its write operation.
\item Scherer-Lea-Scott Reservation Queue~\cite{Scherer2006}. An extension of the Michael-Scott Queue where, when the queue is empty, dequeue operations pre-pend \emph{reservation} nodes and then wait until  arriving enqueue operations \emph{fulfill} those reservation (again in FIFO order).
\end{itemize}
Our experiments were performed on an AMD EPYC 7452 32-core machine with 120GB RAM, running Ubuntu 24.04.
%MacBook M1 Pro 2021 with 32 GB of RAM and 10 cores. 
The results are summarized in Table~\ref{table:eval}. For each object, we report lines of code, and the number of IRSteps required. We next report the number of semantic queries  of each type (Hoare triples {\bf HTrp}, {\bf RMov}ers, {\bf LMov}ers, subsumption {\bf Subs}, single-global-access {\bf SGA}, and stability {\bf IStbl}, respectively), along with the total time to perform all of them. We then report the automaton queries (coverage {\bf Cov}, non-overlapping {\bf NO}, non-self-overlapping {\bf NSO}, and bijection {\bf Bij}) total time for them, followed by the total number of queries and time for the object.
%\added{The semantic queries are dispatched to Veracity, which is configured to use CVC5~\cite{DBLP:conf/tacas/BarbosaBBKLMMMN22} with a 120s timeout and, if it returns unknown, we configure Veracity to use Z3~\cite{DBLP:conf/tacas/MouraB08} with a 60s timeout (although timeouts were rare).}

As shown in Table~\ref{table:eval}, \Tool{} verified \emph{all 9,379 queries} automatically and did so within a couple minutes, confirming research question (ii). All objects' IRSteps are given in Apx.~\ref{apx:conquoer} along with \Tool{}'s output. These IRSteps were written using \Tool{} interactively (discussed below) and most objects required at most 23 specs, and the SLS Queue 49, confirming research question (i). 

%Furthermore,  was able to validate the final versions of these IRSteps of all of the objects within a few minutes\red{update}.

%In 8 cases (noted ``(-$n$)'' in the table) the queries went beyond what CVC5 or Z3 or Veracity could support so we manually validated them. In a few cases, SMT solvers reported unknown due to heavy use of quantification and arrays, such as  Elimination Stack which used two-dimensional arrays. MSQ needed to quantify over prior values of Tail.

\usetikzlibrary{shapes.misc, positioning}
\newcommand*\circled[1]{\tikz[baseline=(char.base)]{
            \node[draw,rounded rectangle,fill,inner sep=1pt] (char) {\textcolor{white}{\tt #1}};}}

\begin{figure}[t]

\begin{center}
\lstset{xleftmargin=0.5ex,numbersep=2pt}
\begin{tabular}{|l|l|}
\hline
\begin{minipage}{2.7in}\footnotesize
\begin{lstlisting}[morekeywords={ret,loop,cas},numbers=none]
int enq(int v){ loop {
 `$\circled{a}$`node_t *node=...;
 `$\circled{b}$`tail=Q.tail; `$\circled{c}$`next=tail->next;
 if (`$\circled{d}$`Q.tail==tail) {  
  if (`$\circled{e}$`next==null) {
   if (`$\circled{f}$`CAS(&tail->next,next,node)) `$\circled{g}$`ret 1;
   else `$\circled{h}$`[cas/f] `$\circled{s}$`skip;
  } else `$\circled{j}$`[next!=null] `$\circled{s}$`skip;
 } else `$\circled{k}$`[Q.tail!=tail] `$\circled{s}$`skip; } }
\end{lstlisting}
%let adv = WhileStar(mkSeq [
%      Basic(sym 'Q' "tail=Q.tail;next=tail->next;");
%      If(sym 'R' "next!=null",
%        If(sym 'S' "CAS(&Q->tail,tail,next)/true",
%          Basic(sym 'T' "ret 0"),
%        mkElse (sym 'U' "CAS(&Q->tail,tail,next)/false"),
%          Basic(sym 'V' "skip")
%        ),
%      mkElse (sym 'W' "next==null"),
%        Basic(sym 'X' "skip")
%      )
%])
\begin{lstlisting}[morekeywords={ret,loop,cas},numbers=none]
void adv() { loop {
 `$\circled{i}$`tail=Q.tail;  `$\circled{l}$`next=tail->next;
 if (`$\circled{m}$`next!=null) {
  if (`$\circled{n}$`CAS(&Q->tail,tail,next)) `$\circled{o}$`ret 0;
  else `$\circled{p}$`[cas/f] `$\circled{q}$`skip;
 } else `$\circled{r}$`[next==null] `$\circled{t}$`skip; } }
\end{lstlisting}
\end{minipage}
&
%let deq = WhileStar(mkSeq [
%  Basic(sym 'A' "int pval;head=Q.head;tail=Q.tail;next=head->next;");
%  If(sym 'B' "Q.head==head",
%    If(sym 'C' "head==tail",
%      If(sym 'D' "next==null", (* empty queue*)
%        Basic(sym 'E' "return 0"),
%      mkElse (sym 'F' "next!=null"), (* waiting advancer  *)
%        Basic(sym 'G' "skip")),
%    mkElse (sym 'H' "head!=tail"),
%      Seq(Basic(sym 'I' "pval=next->val"),
%          If(sym 'J' "CAS(&Q->head,head,next)/true",
%              Basic(sym 'K' "ret pval"),
%          mkElse (sym 'L' "CAS(&Q->head,head,next)/false"),
%              Basic(sym 'M' "skip")
%          )
%        )
%    ),
%  mkElse (sym 'N' "Q.head!=head"),
%    Basic(sym 'O' "skip")
%  )
%])
\begin{minipage}{2.3in}\footnotesize
\begin{lstlisting}[morekeywords={ret,loop,cas},numbers=none]
int deq(){ loop {
 `$\circled{A}$`int pval; `$\circled{B}$`head=Q.head;
 `$\circled{C}$`tail=Q.tail; `$\circled{D}$`next=head->next;
 if (`$\circled{E}$`Q.head==head) {
  if (`$\circled{F}$`head==tail) {
   if (`$\circled{G}$`next==null) `$\circled{H}$`ret 0;
   else `$\circled{I}$`[next!=null] `$\circled{J}$`skip;
  } else `$\circled{K}$`[head!=tail] {
    `$\circled{L}$`pval=next->val;
    if (`$\circled{M}$`CAS(&Q->head,head,next))
      `$\circled{N}$`ret pval;
    else `$\circled{O}$`[cas/f] `$\circled{P}$`skip;
  } } }
} else `$\circled{Q}$`[Q.head!=head] `$\circled{R}$`skip;
}
\end{lstlisting}
\end{minipage}\\
%Factored out tail\\
%advancement:\\
%(see notes below)\\
%Moving the tail pointer forward\\
%(done by \code{enq} and \code{deq} in the\\
%original implementation) can be\\
%factored out into helper ``advancer''\\
% thread(s):\\
\hline
\multicolumn{2}{|c|}{\begin{minipage}{\columnwidth}\footnotesize
\[\setlength{\arraycolsep}{2pt}\begin{array}{llllllllllll}
1. & \irsName{aEnqPrep} &=& (a_i\!:\!\texttt{e}, &\mathsf{atom}\{ \texttt{[ab]c} \triangleright \texttt{[de]} \triangleleft \epsilon \})
  & 9. & \irsName{aEmp} &=& (a_i\!:\!\texttt{G}, &\mathsf{atom}\{ \texttt{[}\added{\texttt{AB}}\texttt{]}\added{\texttt{CD}} \triangleright [\added{\texttt{EF}}\texttt{G}] \triangleleft \texttt{H} \})\\
2. & \irsName{aEnqS} &=& (a_i\!:\!\texttt{f}, &\mathsf{atom}\{ \irsName{aEnqPrep} \triangleright \texttt{f} \triangleleft \texttt{g} \})
  & 10. & \irsName{aOne} &=& (a_i\!:\!\texttt{I}, &\mathsf{atom}\{ \texttt{[}\added{\texttt{AB}}\texttt{]}\added{\texttt{CD}} \triangleright [\added{\texttt{EF}}\texttt{I}] \triangleleft \texttt{J} \})\\
3. & \irsName{cEnqF} &=& (a_i\!:\!\texttt{f}, &\mathsf{coop}\{ \texttt{[\irsName{aEnqPrep}]} \triangleright [\irsName{aEnqS}] \triangleleft \texttt{h}\added{\texttt{s}} \})
  & 11. & \irsName{aAdvPrep} &=& (a_i\!:\!\texttt{m}, &\mathsf{atom}\{ \added{\texttt{i}} \triangleright [\texttt{l}\added{\texttt{m}}] \triangleleft \epsilon \})\\
4. & \irsName{cEnqFstale} &=& (a_i\!:\!\texttt{f}, &\mathsf{coop}\{ \texttt{[ab]} \triangleright [\irsName{aEnqS}] \triangleleft \texttt{cdj}\added{\texttt{s}} \})
  & 12. & \irsName{aAdvS} &=& (a_i\!:\!\texttt{n}, &\mathsf{atom}\{ \irsName{aAdvPrep} \triangleright \texttt{n} \triangleleft \texttt{o} \})\\
5. & \irsName{aDeqPrep} &=& (a_i\!:\!\texttt{K}, &\mathsf{atom}\{ \texttt{[}\added{\texttt{AB}}\texttt{]}\added{\texttt{CD}} \triangleright [\added{\texttt{E}}\texttt{KL}] \triangleleft \epsilon \})
  & 13. & \irsName{cAdvF} &=& (a_i\!:\!\texttt{n}, &\mathsf{coop}\{ \irsName{aAdvPrep} \triangleright [\irsName{aAdvS}] \triangleleft \texttt{p}\added{\texttt{q}} \})\\
6. & \irsName{aDeqS} &=& (a_i\!:\!\texttt{M}, &\mathsf{atom}\{ \irsName{aDeqPrep} \triangleright \texttt{M} \triangleleft \texttt{N} \})
  & 14. & \irsName{cAdvF2} &=& (a_i\!:\!\texttt{n}, &\mathsf{coop}\{ \texttt{[ab]} \triangleright [\irsName{aAdvS}] \triangleleft \added{\texttt{cks}} \})\\
7. & \irsName{cDeqF} &=& (a_i\!:\!\texttt{M}, &\mathsf{coop}\{ \irsName{aDeqPrep} \triangleright \irsName{aDeqS} \triangleleft \texttt{O}\added{\texttt{P}} \})
  & 15. & \irsName{aAdv} &=& (a_i\!:\!\texttt{r}, &\mathsf{atom}\{ \added{\texttt{i}} \triangleright [\texttt{l}\added{\texttt{r}}] \triangleleft \texttt{t} \})\\
8. & \irsName{cDeqFH} &=& (a_i\!:\!\texttt{M}, &\mathsf{coop}\{ \texttt{[}\added{\texttt{AB}}\texttt{]} \triangleright [\irsName{aDeqS}] \triangleleft \added{\texttt{CDQR}} \})
\end{array}\]
\end{minipage}} \\
\hline
\end{tabular}
\end{center}
\vspace{-10pt}
\caption{\label{fig:msq} The Michael-Scott Queue and its 15 IRSteps. Recall that brackets \texttt{[$\pi$]} create a sub-requirement that $\pi$ be atomic, which is discharged either by one of the other IRStep rules, or by a check that $\pi$ contains only one global memory access. For simplicity we consider that the read of the \texttt{val} field is not a global access since this can only be written by the creator of the node.}
\vspace{-10pt}
\end{figure}

\newcommand\ttenq{\code{enq}}
\newcommand\ttdeq{\code{deq}}
\newcommand\ttadv{\code{adv}}
\newcommand\ttQtail{\code{Q.tail}}
\newcommand\ttQtailnext{\code{Q.tail->next}}
\newcommand\ttQhead{\code{Q.head}}
\newcommand\ttQheadnext{\code{Q.head->next}}

%\medskip
%\noindent
%{\bf Example user interaction with the MSQ.}
\emph{Example: MSQ.}
Recall the implementation of MSQ shown in the top of Fig.~\ref{fig:msq}. We label statements and conditions with black circles (e.g., $\circled{a}$) to mark key points referenced in the IRSteps. (Some local variable definitions are omitted for brevity.)
The MSQ is a linked list maintained by global pointers \code{Q.head} and \code{Q.tail}. Values are stored in nodes between them, with \ttenq\ adding nodes at \ttQtail\ and \ttdeq\ removing nodes at \ttQhead.

During a successful \ttenq\ CAS at $\circled{f}$, \ttQtailnext\ changes from null to a new node. However, that node cannot be dequeued until \ttadv\ advances \ttQtail\ to point to it. A \ttdeq\ on an empty list (when \ttQhead=\ttQtail) returns immediately; otherwise it advances \ttQhead\ and returns the value. The original MSQ implementation includes the \ttadv\ CAS inline within \ttenq\ and \ttdeq\ loops. For expository purposes, we factor it into a separate \code{adv} method in Fig.~\ref{fig:msq}.

% (* Enqueue happy path *)
% { name="fAEnqS"; fty=Atom; ai="f";      r="abcde";       n="f";      l="g" };
% (* Two related paths: fail the CAS, or fail the "next==null" test *)
% { name="fCEnqF"; fty=Coop; ai="abcdefg";r="((abcde)+(abcd))";n="abcdefg";     l="(h+j)s" };

% (* Dequeue happy path *)
% { name="fADeqS"; fty=Atom; ai="J";      r="ABCHI";       n="J";      l="K" };
% (* - Related deq path that fails the CAS: *)
% (* - Also deq path that finds Q.head!=head *)
% { name="fCDeqF"; fty=Coop; ai="ABCHIJK";r="((ABCHI)+(AN))";   n="ABCHIJK";     l="((LM)+(O))" };
% (* Read-only path when queue is empty *)
% { name="fAEmp"; fty=Atom; ai="D";      r="ABC";       n="D";      l="E" };
% (* Read-only path when queue has 1 element, but need advancer to act *)
% { name="fAOne"; fty=Atom; ai="F";      r="ABC";       n="F";      l="G" };

% (* Advancer *)
% { name="fAAdvS"; fty=Atom; ai="S";      r="QR";       n="S";      l="T" };
% (* - Related path that fails the CAS: *)
% (* - Also a path in Enq that fails due to advancer: *)
% { name="fCAdvF"; fty=Coop; ai="QRST";r="((QR)+(abc))";   n="QRST";     l="((UV)+(ks))" };
% (* Advancer read-only path when nothing to do *)
% { name="fAAdv"; fty=Atom; ai="W";      r="Q";       n="W";      l="X" };

\emph{Interactively writing IRSteps for MSQ.} The 15 IRSteps at the bottom of Fig.~\ref{fig:msq} cover all unbounded thread behaviors of the MSQ. Below we describe how \Tool{} guides a user to write and validate these specs using the proof rules from Sec.~\ref{sec:proof-rules}.

IRStep $\irsName{aEnqS}$ covers the ``happy path'' of an enqueuing thread: the prefix $\circled{a}$-$\circled{e}$ (captured in the previous IRStep $\irsName{aEnqPrep}$), a successful CAS at $\circled{f}$, and return at $\circled{g}$. This IRStep directs induction over all successful CAS $\circled{f}$ instances; for each, we use movers $L$ and $R$ to make $\circled{a}$-$\circled{g}$ atomic.

When a user writes $\irsName{aEnqS}$, \Tool{} follows the \textsf{atom} proof rule and verifies left-/right-mover, a Hoare triple, and  bijection. \Tool{} also verifies orthogonality (trivially true with just one spec) but fails coverage, reporting the path ``$\texttt{abcdehs}$'' as uncovered. This path occurs when a concurrent enqueuer races against the first enqueuer's successful CAS and fails its own CAS operation. The user writes $\irsName{cEnqF}$ to cover the case of CAS failure at $\circled{h}$ and \Tool{} verifies right-mover, Hoare triple, and subsumption conditions. However, a second coverage failure reveals  path ``$\texttt{abcdjs}$'', where a concurrent enqueuer fails even earlier because it observes a stale tail; this is covered by $\irsName{cEnqFstale}$.

The dequeue operation follows a similar pattern. $\irsName{aDeqPrep}$ captures the shared prefix $\circled{A}$-$\circled{D}$ (reads of \code{pval}, \code{head}, \code{tail}, \code{next}) along with checks that \ttQhead\ remains stable and the queue is non-empty (at $\circled{E}$, $\circled{K}$, $\circled{L}$). $\irsName{aDeqS}$ extends this to the successful CAS at $\circled{M}$ and return at $\circled{N}$. Two cooperative specs cover concurrent dequeuer races: $\irsName{cDeqF}$ covers a dequeuer losing the race at $\circled{O}$, and $\irsName{cDeqFH}$ covers a dequeuer that reads head/tail early (at $\circled{A}$, $\circled{B}$) but finds the head already advanced when it re-reads (at $\circled{Q}$), requiring a retry.

% \red{MN- is this next sentence true anymore?}
% If the user omits the $\irsName{aDeqS} \prec \irsName{cDeqF}$ order constraint, \Tool{} reports a bijection condition (ii) violation. 

Further coverage checks reveal uncovered paths (e.g., \texttt{ABCDEFGH}). The user adds $\irsName{aEmp}$ to cover the empty queue case (returns at $\circled{H}$) and $\irsName{aOne}$ to cover a single-element queue where the dequeuer must retry because the tail has not advanced.

The remaining IRSteps cover the helper thread that advances the tail with \code{adv}. $\irsName{aAdvPrep}$ captures the prefix $\circled{i}$ (reading \code{tail}) and the check that \code{next}$\,\neq\,$\code{null} (at $\circled{l}$, $\circled{m}$). $\irsName{aAdvS}$ extends this to the successful CAS at $\circled{n}$ and return at $\circled{o}$. $\irsName{cAdvF}$ covers other advancers losing a race at $\circled{p}$, while $\irsName{cAdvF2}$ covers enqueuers that read early (at $\circled{a}$, $\circled{b}$) and observe the advancer complete before their re-read of \code{next} (at $\circled{c}$) finds \ttQtail\ stale. Finally, $\irsName{aAdv}$ covers the idle case where the advancer finds nothing to do because the tail is not lagged, $\circled{r}$.

{\bf Automatically discharging semantic obligations.}
\Tool{} reports that these 15 IRSteps cover the entirety of MSQ. 
\Tool{} uses sp/wp to calculate guards  ($Q_{t_i}, Q'_{t_i}$ for atomic and $Q_{t_j}, Q'_{t_j}$ for cooperative IRSteps), listed in Apx.~\ref{apx:conquoer} and then 
discharging each IRStep's premises (Sec.~\ref{sec:proof-rules}) reduces to five kinds of semantic checks, all verified automatically.
%: contextual commutativity of \emph{left/right movers}, a \emph{Hoare triple} for the anchor, an \emph{interference-stability} check on the surrounding context, a \emph{subsumption} check (for cooperative IRSteps) linking the referenced atomic event to the interfering thread's path, and preservation of the object's \emph{global invariant}. 
%Contexts (denoted $Q_{t_i}, Q'_{t_i}, C_{t_j}, C'_{t_j}$ in the proof rules in Sec.~\ref{sec:rules}) are calculated using weakest pre / strongest post and those calculated contexts can be seen in the list of obligations in Apx.~\ref{apx:conquoer}.
%These checks are all verified automatically using Veracity~\cite{DBLP:journals/pacmpl/ChenFKP22}. 
%For MSQ, the only exception is that in three RMov conditions, it was necessary to see that a read of \texttt{Tail} could read any possible earlier value, which required reasoning beyond Veracity's current capabilities, so we verified this manually.
We now provide some examples for MSQ, with full details in Apx.~\ref{apx:conquoer}.
%We illustrate each with an example from MSQ; the full contexts we have manually written are in Apx.~\ref{apx:contexts}. (We leave integration with contextual commutativity synthesis tools~\cite{DBLP:journals/pacmpl/ChenFKP22,DBLP:conf/atva/ChenFNPBK23} for future work.)

\emph{Left/right movers.} For $\irsName{aEnqS}$, prefix $\texttt{abcde}$ must be a right-mover up to $\circled{f}$ and suffix $\texttt{g}$ is a left-mover. 
% tail[t]->next == next[t]
For the move of \texttt{abcde} to the right, the precondition guard $Q_{t_i}$ records: $tail_{t_{i}}\rightarrow next = next_{t_i}$ (thread $t_i$'s earlier read matches the current value of tail's next) \added{and that $tail_{t_{i}} = Q.tail$}. 
For the move of \texttt{g} to the left, 
the postcondition $Q_{t_i}'$ records that $tail_{t_{i}}\rightarrow next= node_{t_i}$ (the CAS succeeded). 
For the failing case $\irsName{cEnqF}$, we move failing prefix $\texttt{abcde}$ up to the 
guard $Q_{t_j}$ which describes a concurrent thread $t_j$ that observed $tail_{t_{j}}\rightarrow next = next_{t_j}$ before attempting its CAS. \added{Post-guard $Q_{t_j}'$ describes the failure state $Q.tail\rightarrow next \neq node_{t_j}$ and we move \texttt{hs} left}.
%The coop paths similarly move right/left within $C$ and $C'$.

% \red{Here, we are using $Q.tail\rightarrow next = node_{t_i}$ while the code would imply ; are we using something that we don't mention?}

\emph{Hoare triples.} For $\irsName{aEnqS}$'s anchor $\circled{f}$ (the CAS itself), \Tool{} checks the Hoare triple $\{Q.tail{\rightarrow}next = next_{t_i}\}\;\circled{f}\;\{Q.tail{\rightarrow}next = node_{t_i}\}$: assuming thread $t_i$'s locally-read \code{next} still matches the shared tail's successor, performing the CAS re-links the tail to $t_i$'s freshly-allocated node.

\emph{Interference stability.} The guard $Q_{t_j}$ for $\irsName{cEnqF}$ records that thread $t_j$ has read \code{node}, \code{val}, \code{tail}, \code{next} and observed \code{next}$\,=\,$\code{NULL}. This guard must remain stable when any other thread $t_k$ executes a single statement. For example, a concurrent dequeuer might execute $\circled{B}$ (\code{head=Q.head}) or $\circled{C}$ (\code{tail=Q.tail}). Since these reads touch disjoint global variables, they do not invalidate $Q_{t_j}$.
%\added{The environment may freely mutate global variable that are not observed by the context $C_{t_j}$. The interference stability checks do not make any assumption about the the kind of global access of the actions}

\emph{Subsumption.} For $\irsName{cEnqF}$, we verify that once $t_i$'s $\irsName{aEnqS}$ completes, its postcondition $Q.tail{\rightarrow}next = node_{t_i}$ forces $t_j$ into the failure case. When $t_j$ re-evaluates its CAS guard at $\circled{f}$, it will find that \code{tail->next} no longer equals its locally-read \code{next}, so the CAS fails and $t_j$ takes the failure path $\circled{h}$.

\emph{Global invariant.} MSQ maintains a global invariant:
\[Q.head\neq\mathrm{null} \wedge Q.tail\neq\mathrm{null} \wedge (Q.head=Q.tail \vee Q.head\Rightarrow next\neq\mathrm{null}) \wedge \textsf{reach}(Q.head,Q.tail)\]
This is declared once and checked implicitly as part of every guard. \Tool{} verifies the invariant is preserved by each atomic anchor. For $\irsName{aEnqS}$, the CAS at $\circled{f}$ links a non-\code{null} node, so if $Q.head=Q.tail$ held before, then $Q.head\rightarrow next\neq\mathrm{null}$ now holds, maintaining the invariant.

{\bf Summary of RDCSS, Elimination Stack, SLS Queue.} 
RDCSS used the compare-and-swap variant that returned the previous value in addition to returning a boolean success flag. There are a total of 8 CAS/rCAS instances due to the various possibilities of how a thread (or helping thread) updates the register in two steps.
Elimination Stack had two-dimensional arrays, and some of its right-mover queries required CVC5's ``\texttt{full-saturate-quant}'' option to support extensionality over havoc 
(i.e. the fact that 
\texttt{store(havoc(arr), idx, val) $\supseteq\subseteq$ havoc(arr)}).

Since \Tool{} provides feedback on candidate IRSteps, we tasked 
Claude Opus 5.5 with authoring them by interactively using \Tool{}. Claude was unable to 
create the IRSteps on the first attempt, and needed this interactivity. 
% We refined the specifications iteratively, each draft guided by the tool's output.
When an automaton query fails, \Tool{} outputs concrete words that Claude could consider
such as
%Failed automata queries produce concrete words: 
an execution not covered by
any spec, a word matched by two specs split at different points, or an action
that could not serve as a spec's unique inductive action. 
For semantic obligation failures, \Tool{} outputs 
the failing spec and check (right mover, left mover, anchor triple or
subsumption), often with a counterexample. 

Claude's revisions to the IRSteps 
one such
report from \Tool{}: two coops matching the same path were merged; a read that was not a left
mover on its own was bracketed with the test that follows it; a snapshot
validated by its own atom was no longer repeated as another atom's right mover;
coops whose correctness depended on a failing CAS became atoms; and a spec's
inductive action was moved to an action that only that spec contains. 
Taking SLS for example, 
one iteration found an overlapping failure on the \code{enq} entry path, so Claude merged those into one Coop. It also found a bjiection failure, and adjusted the inductive action. In a final stage, the tool reported that an Atom for a CAS involved an RMov that could not move. Claude found that RMov was already its own Atom (anchored to the validation step) and adjusted the IRStep to keep it separate from the CAS atom. 
Claude also found SLS's invariant needed to be strengthened with \texttt{reach(Head, Tail)}.

In total, the specifications needed seven revisions: three for SLS, three for the elimination stack,
and one for RDCSS.

\section{Related work}

The core contribution of this paper is to show that scenario-based reasoning can be automated through induction-reduction specifications and proof rules that reduce the problem to Hoare logic, contextual commutativity and automaton operations (for orthogonality, bijectivity and coverage). To our knowledge no prior works provide such automation. We here build upon the ``scenario-based'' reasoning of Enea and Koskinen~\cite{DBLP:journals/pacmpl/EneaK24}. Although their work set out key definitions and described manual scenario-based proofs, it did not provide a means of mechanizing such proofs, and the implementation merely produces candidate (unsound) so-called quotient expressions.

Program \emph{logics} for concurrent programs have been studied extensively, as mentioned in Sec.~\ref{sec:intro}. 
Improving on classical Owicki-Gries~\cite{DBLP:journals/cacm/OwickiG76} and Rely-Guarantee~\cite{DBLP:conf/ifip/Jones83} logics, numerous extensions of Concurrent Separation Logic~\cite{DBLP:conf/popl/BornatCOP05,DBLP:conf/concur/Brookes04,DBLP:conf/concur/OHearn04,DBLP:conf/popl/ParkinsonBO07} have been proposed to reason compositionally about different instances of fine-grained concurrency, e.g.~\cite{DBLP:journals/jfp/JungKJBBD18,DBLP:journals/pacmpl/JungLPRTDJ20,DBLP:conf/popl/Ley-WildN13,DBLP:conf/ecoop/PintoDG14,DBLP:conf/esop/SergeyNB15,DBLP:journals/pacmpl/Nanevski0DF19,DBLP:conf/esop/RaadVG15,DBLP:conf/icfp/TuronDB13,conf/cav/DragoiGH13,conf/vmcai/Vafeiadis09,phd/Vafeiadis08,DBLP:journals/pacmpl/KrishnaSW18}. 

Other earlier approaches to concurrent reasoning have also been based on 
the \emph{reduction theory} of Lipton~\cite{DBLP:journals/cacm/Lipton75}, who introduced the concept of left/right \emph{movers} that re-order operations to create atomic blocks of code.
Tools such as 
QED~\cite{DBLP:conf/popl/ElmasQT09} and 
CIVL~\cite{DBLP:conf/cav/HawblitzelPQT15}
expanded upon Lipton's theory and added 
invariant reasoning and refinement layers~\cite{DBLP:conf/cav/KraglQ18,DBLP:conf/concur/KraglQH18}. The reduction theory in CIVL has been formalized~\cite{DBLP:conf/esop/GangamreddypalliEQ26}. The soundness proof uses an induction on non-mover actions in atomic blocks which are determined statically.
Reasoning via simplifying program transformations has also been
used in mechanized proofs~\cite{DBLP:conf/osdi/ChajedKLZ18}.
Inductive sequentialization~\cite{DBLP:conf/pldi/KraglEHMQ20} builds upon this prior
work, and introduces a new scheme for reasoning inductively over unbounded concurrent executions.

Farzan et al.~\cite{pldi22:sound-seq,popl24:parameterized} define an algorithmic verification framework for concurrent programs that includes computing sound reductions. The syntactic representation of these reductions is somewhat complex, which is fine in the context of a fully automated, non-interactive proof. In our paper, we look at classes of reductions which are humanly readable and use simple syntactic constructs.

\section{Conclusion}

We have shown a way of expressing a combination of the powerful reasoning techniques of induction and reduction, and those so-called IRSteps can be validated through known reasoning primitives: Hoare logic, contextual commutativity, and syntactic automaton conditions. A handful of IRSteps allow unbounded thread behavior on a concurrent object to be expressed as a few tangible atom/coop ``scenarios.'' Furthermore the proof rules, embodied in our implementation \Tool{}, allow a user to interactively write IRSteps, receiving feedback when they are incorrect or insufficient. 

\emph{Future work.}
IRSteps reduce an input concurrent object into a far simpler form, where critical algorithm points (e.g. successful CAS operations) are isolated and impacted concurrent threads are organized around those points, making linearizability far more immediate. 
\added{This automatic derivation of a sound quotient was not possible in prior works such as~\citet{DBLP:journals/pacmpl/EneaK24}.} 

\added{In the future, we will extend \Tool{} so that it refines the current starred-union representation of the quotient with an automaton 
(like the one described in~\citet{DBLP:journals/pacmpl/EneaK24}), to obtain a more precise version that takes into account the ADT's abstract state and what transitions are possible. Furthermore, we will integrate \Tool{} with tools for proving Linearizability to extend those tools' reach. We will also explore whether IRSteps can be synthesized.
}

% The resulting reduction is a starred-union of behaviors, which over-approximates the actions that could be possible from a given ADT state.
%  The prior work of~\citet{DBLP:journals/pacmpl/EneaK24} showed a heuristic algorithm for refining this starred-union into a candidate ``quotient automaton'' where control state represented abstractions of ADT states (e.g. one state when $Head=Tail$ and another when $Head \neq Tail$), and transition arcs included only the portion of the quotient's transitions that were feasible from that ADT state. That algorithm provided no soundness guarantee for the generated candidate quotient automaton. In future work we aim to fill this gap by extending \Tool{} to refine the starred-union into a quotient automaton. 

\section{Data-Availability Statement}
The supplemental materials includes the extended version of the paper with appendices. Also included is the source code of the software supporting the results, scripts for reproducing the experiments, and a README with instructions for building and running the tool.

\newpage
\bibliographystyle{ACM-Reference-Format}
\bibliography{biblio,refs-oopsla20,refs-pldi20.bib,dblp,oopsla24,others}

\newpage
\appendix

\section{Contextual Semi-Commutativity}
\label{sec:contextual-comm}

% \commRMiC{t}{x}{Z} \commLMiC{t}{x}{Z}

The coarse definition of the semi-commutativity facts over sets of trace fragments is theoretically appealing, but establishing its validity is intractable. Recall that a pair $(x,Z)$ (resp. $(Z,x)$) is a right (resp. left) semicommutation of $x$ and $Z$ if for any thread $t \in \tids$, it is the case that $\commRMiC{t}{x}{Z}$ (resp. $\commLMiC{t}{Z}{x}$).  
To recover tractability, we introduce predicate-based abstractions that symbolically represent sets of trace fragments.

\begin{definition}[Sound Guard Abstractions]
Let $Z \subseteq \frags$ be a set of trace fragments, and let $P$ and $Q$ be two guards, i.e., assertions over the global state and the local state of some thread.
\begin{itemize}
  \item $P$ is a \emph{sound pre-abstraction} of $Z$, summarizing the reachable configurations from which the fragments in $Z$ can execute, if and only if:
  \[
    \forall C, C' \in \mathcal{C}.\; \forall \tau \in Z.\; Reach(C) \wedge C \overset{\tau}{\tostar} C' \implies st(C) \models P.
  \]
  \item $Q$ is a \emph{sound post-abstraction} of $Z$, summarizing the reachable configurations in which the fragments in $Z$ can terminate, if and only if:
  \[
    \forall C, C' \in \mathcal{C}.\; \forall \tau \in Z.\; Reach(C) \wedge C \overset{\tau}{\tostar} C' \implies st(C') \models Q.
  \]
\end{itemize}
\end{definition}

Since the soundness conditions are closed under unions of sets of trace fragments, largest such sets exist: we write $\{\!|P \triangleright|\!\}$ for the largest set of trace fragments of which $P$ is a sound pre-abstraction, and $\{\!|\triangleright Q|\!\}$ for the largest set of which $Q$ is a sound post-abstraction.
The guard $\textsf{True}$ acts as the least informative abstraction: it is a sound pre-abstraction and post-abstraction of any set of trace fragments, vacuously satisfying the corresponding soundness condition, and thus $\{\!|\textsf{True} \triangleright|\!\} = \{\!|\triangleright \textsf{True}|\!\} = \frags$.

\begin{definition}\label{def:cmover}[Contextual Movers]
Let $x$ be a label, let $t$ be a thread identifier, and let $P$ and $Q$ be two guards.

\begin{itemize}
\item $x_t$ is a \emph{right-mover w.r.t.\ $Q$}, written $\commRM{x_t}{Q}$, if for every reachable $C_1$, every $\tau \in \frags$ with no events of $t$, and all $C_2, C_3 \in \mathcal{C}$:
  \[
    C_1 \xrightarrow{x_t} C_2 \overset{\tau}{\tostar} C_3 \;\wedge\; st(C_3) \models Q \implies \exists C_4.\ C_1 \overset{\tau}{\tostar} C_4 \xrightarrow{x_t} C_3.
  \]
\item $x_t$ is a \emph{left-mover w.r.t.\ $P$}, written $\commLM{P}{x_t}$, if for every reachable $C_1$, every $\tau \in \frags$ with no events of $t$, and all $C_2, C_3 \in \mathcal{C}$:
  \[
    st(C_1) \models P \;\wedge\; C_1 \overset{\tau}{\tostar} C_2 \xrightarrow{x_t} C_3 \implies \exists C_4.\ C_1 \xrightarrow{x_t} C_4 \overset{\tau}{\tostar} C_3.
  \]
\end{itemize}
\end{definition}

This definition requires a thread's action to semi-commute with environment transitions only under a contextual guard: a right-mover must commute across environment fragments that end in a configuration satisfying $Q$, and a left-mover across fragments that start from a configuration satisfying $P$.
The guard is checked per occurrence, on the configuration of the given execution, so each such commutation is a swap of the preorder $\tord$ (\cref{sec:prelims}).
It implies the fragment-level formulation: if $\commRM{x_t}{Q}$, then $x_t$ semi-commutes to the right of $\{\!|\triangleright Q|\!\}$ from every reachable configuration, since every reachable execution of a fragment in $\{\!|\triangleright Q|\!\}$ ends in $Q$; symmetrically for left-movers and $\{\!|P \triangleright|\!\}$.
In \cref{sec:kat-ext}, we lift these contextual mover relations from individual labels to KAT expressions, writing $\commRM{(k)_t}{Q}$ and $\commLM{P}{(k)_t}$ for a KAT expression $k$.

This contextual formulation enables algorithmic verification of semi-commutativity.
For instance, consider a thread executing an atomic compare-and-swap (CAS).
Every trace prefix that ends immediately before a successful CAS terminates in a configuration satisfying the CAS's test, so this test is a sound post-abstraction of all such prefixes.
Moreover, a sound pre-abstraction of all trace fragments following the CAS update can be obtained via a strongest postcondition predicate transformer.
Checking that a label preceding the CAS in program order is a right-mover w.r.t. the former guard (or that a label following the CAS in program order is a left-mover w.r.t. the latter guard) can then be discharged by existing tools, where the effect of environment fragments is encoded as usual by havocking (i.e., existentially quantifying) the global variables and assuming the guard.

\subsection{Extension to KAT}
\label{sec:kat-ext}

We begin by lifting the contextual-mover relation, of \cref{def:cmover}, to KAT expressions.
To this end, we define contextual right KAT-mover terms of the form $\commRM{(\kexp)_t}{Q}$ that relate a thread-indexed KAT expression $\kexp$, representing paths executed by thread $t$, and a contextual guard $Q$. 
Fig.~\ref{fig:reductiveness-rules} presents the set of sound rules used to inductively define this relation.
The contextual left-KAT mover terms $\commLM{P}{(\kexp)_t}$ are defined symmetrically. 
%
%While trace-based (semi-)commutativity allows us to capture when actions within concrete executions may be safely reordered, reasoning at the level of traces is inconvenient for verification, since it abstracts away the syntactic structure of code and the way actions are composed.
%
%Therefore, we lift the notion of contextual semi-commutativity to the language used to describe concurrent object implementations.
%
%We define it inductively over the syntax of KAT expressions, propagating semi-commutativity through sequential composition, choice, and iteration in a manner that respects the trace semantics.

Firstly, we discuss the predicate transformers used in these rules.
To that purpose, we extend the contextual mover relation from single thread-indexed labels to trace fragments $\tau$, that is,  $\commRM{\tau}{Q}$ (resp. $\commLM{P}{\tau}$).
Since $Q$ is a state-predicate we can apply Dijkstra predicate transformers over trace fragments, propagating the guard $Q$ along $\tau$.
There are two types depending on the direction of propagation: weakest precondition for backward moving and strongest postcondition for forward moving.
Specifically, the weakest precondition is applicable for right-movers, while the strongest-postcondition for left-movers.

We assume semantic functions for actions and tests denoted by $[\![a]\!]: S_{XG,XL} \to S_{XG,XL}$ and $[\![b]\!]: S_{XG,XL} \to \mathbb{B}$, respectively, where the action/test are defined over global variables $XG$ and local variables $XL$, and $\mathbb{B}$ is the semantical Boolean domain.
We naturally extend these functions to thread-indexed actions and tests using thread-local variables $XL_t$, leaving the global variables $XG$ unchanged.
Given a finite sequence of events $\tau = e_1e_2\ldots e_n$ that can be executed by distinct threads, its semantic function is their sequential composition $[\![\tau]\!] = [\![e_n]\!]\circ\cdots\circ[\![e_1]\!]$.
Lastly, as expected, for $\tau$, we take the weakest precondition transformer to be defined by $\wpre(\tau, Q)(\sigma) = \;\forall\;\sigma' \in S_{XG,XL}.\sigma' = [\![\tau]\!](\sigma) \Rightarrow Q(\sigma')$, and the strongest postcondition transformer by $\spost(\tau, B)(\sigma') = \;\exists\;\sigma \in S_{XG,XL}. B(\sigma) \wedge [\![\tau]\!](\sigma) = \sigma'$.
%

%Since a relation $\mathcal{U}$ defines semi-commutativity for single actions and KAT expressions represent languages of control paths, we need to lift the relation first to sequences of thread-labeled actions and then to languages of such sequences.
%To this end, we begin by defining Dijsktra predicate transformers over traces, allowing contexts to be propagated along traces and provide reasoning about languages of traces via nondeterministic choice.
%First, in order to be able to propagate contexts we introduce Dijkstra predicate transformers calculi for traces.
%There are two types depending on the direction of propagation: weakest precondition for backward moving and strongest postcondition for forward moving.
%

Then, in order to define when a language of trace fragments $Z$ is a contextual right/left mover, we consider a formulation of predicate transformers in terms of demonic nondeterministic choice of traces in $Z$.
Concretely,
$\wpre(Z, Q) = \bigwedge_{\tau \in Z} \wpre(\tau, Q)$
and
$\spost(Z, P) = \bigvee_{\tau \in Z} \spost(\tau, P)$.
We abuse notation, and use $\wpre((\kexp)_t, Q)$ for $\wpre([\![\kexp]\!]_t, Q)$.

Finally, we introduce rules that extend basic contextual commutativity facts from primitive actions to full KAT expressions.
We assume a given set $\mathcal{M}$ of basic commutativity facts of the form $(\triangleright, a, Q)$ or $(\triangleleft, a, Q)$, indicating that primitive action $a$ is a right-mover or left-mover, respectively, under guard $Q$.

The term $\commRM{(\kexp)_t}{Q_t}$ means that, given a KAT expression $\kexp$, any $\kexp$-path executed by thread $t$ is \emph{right-moving with respect to guard $Q_t$}: any path represented by $\kexp$ can be permuted one event at a time to the right of other threads' events up to the guard $Q_t$. (Recall that $Q_t$ represents a guard projection onto the variables $XL_t \cup XG$.)

The following rules derive right-mover judgments for composite KAT expressions from $\mathcal{M}$:
    
\begin{figure}[t]
  \begin{mathpar}
    \inferHtop{Primitive}
    {(\triangleright, a, Q) \in \mathcal{M}}
    {\commRM{a_t}{Q_t}}
    %%%
    \and
    %%%
    \inferHtop{Test}
    {Q_t \subseteq b_t}
    {\commRM{b_t}{Q_t}}
    %%%
    \and
    %%%
    \inferHtop{Seq}
    {\commRM{(\kexp_2)_t}{Q_t} \\ Q'_t \subseteq \wpre((\kexp_2)_t, Q_t) \\ \commRM{(\kexp_1)_t}{Q'_t}}
    {\commRM{(\kexp_1 \kexp_2)_t}{Q_t}}
    \and
    %%% 
    \inferrule*[left=\textlabel{Choice}{Choice}]
    {\commRM{(\kexp_1)_t}{Q_t} \\ \commRM{(\kexp_2)_t}{Q_t}}
    {\commRM{(\kexp_1 + \kexp_2)_t}{Q_t}}
    %%%
    \and
    %%%
    \inferrule*[left=\textlabel{Star}{Star}]
    {\commRM{(\kexp)_t}{Q_t} \\ Q_t \subseteq \wpre((\kexp)_t, Q_t)}
    {\commRM{(\kexp^*)_t}{Q_t}}
  \end{mathpar}
  \vspace{-20pt}
  \caption{\label{fig:reductiveness-rules} Contextual Semi-Commutativity over KAT expressions, derived from basic facts in $\mathcal{M}$}
\end{figure}

Tests do not modify state, so the Rule \ruleref{Test} establishes that a test $b_t$ is right-moving whenever the guard $Q_t$ entails the test (i.e., $Q_t \subseteq b_t$).
In the case of a sequence $(\kexp_1 \kexp_2)_t$, the Rule \ruleref{Seq} captures a backward reasoning.
The rule relates each expression to its own guard, while the weakest-precondition constraint ensures that the states required for right-commuting $(\kexp_1)_t$ preserve the enabledness of $(\kexp_2)_t$.
The nondeterministic choice Rule $\ruleref{Choice}$ requires that each branch of $(\kexp_1 + \kexp_2)_t$ is right-moving up to the same guard.
Lastly, the case of iteration $(\kexp^*)_t$ is handled in the Rule \ruleref{Star}. It is right-moving with respect to a guard $Q_t$ when each $\kexp_t$ is right-moving to $Q_t$ and all initial states from which $\kexp$ can be executed by thread $t$ are within the same footprint as $Q_t$.

\begin{theorem}[Soundness]
  The rules $\commRM{(\kexp)_t}{Q_t}$ are sound.
\end{theorem}

Soundness follows by a straightforward structural induction.

%%% Local Variables:
%%% TeX-master: "paper"
%%% End:

\section{Proofs}
\label{apx:proofs}

\renewcommand{\trfrgs}{\mathbb{E}^*}
\renewcommand{\interp}[1]{[\![#1]\!]}

\begin{lemma}\label{lem:bijection-atomic}
  Let $\mathcal{A}$ be a well-formed and covering collection of IRSteps for a concurrent object $\cobj$ that is orthogonal, and let $\alpha = (\indAct, \mathsf{atom}(\kMovR \triangleright \kAnc \triangleleft \kMovL)) \in \mathcal{A}$. For each trace $\tau$ and each thread $t$, let
  \[
    f_{\tau,t}: \occfn{\indAct}{\tau|_t} \to \occfn{\kMovR \kAnc \kMovL}{\tau|_t}
  \]
  be an order-preserving bijection.
  Such a family $\{f_{\tau,t}\}_{\tau,t}$ exists provided the following conditions hold:
  \begin{enumerate}[label=(\roman*)]
  \item $\kMovR \kAnc \kMovL \leq \mathrm{Any}_{\neg\indAct} \,\indAct \,\mathrm{Any}_{\neg\indAct}$
  \item $\forall\; \alpha' \in \mathcal{A}.\; \alpha' \neq \alpha \wedge \alpha \prec \alpha' \Rightarrow [\alpha'] \leq (\mathrm{Any}_{\neg \indAct}\,\indAct\,\mathrm{Any}_{\neg \indAct} + \mathrm{Any}_{\neg \indAct}) = 0$
  \item $\forall\; \alpha' \in \mathcal{A}.\; \alpha' \neq \alpha \wedge \alpha \not\prec \alpha' \Rightarrow [\alpha'] \cap (\mathrm{Any}\,\indAct\,\mathrm{Any}) = 0$
  \end{enumerate}
\end{lemma}

\begin{proof}
  The proof is by construction.
  Fix an arbitrary trace subset $T$ in $Traces(\cobj)$.
  Given the two conditions, we define a family of bijections $\forall\,\tau \in T.\forall\;t \in \tids.\;\occfn{\indAct}{\tau|_t} \leftrightarrow \occfn{\kMovR \kAnc \kMovL}{\tau|_t}$ between occurrences of $\indAct$ in the projection of a trace onto thread $t$ and occurrences of control paths represented by the regular expression $\kMovR \kAnc \kMovL$ in the same projection.
  
  Given any word $w$, we define the occurrence functions $\mathrm{occ}$ for a symbol $\indAct$ and a regular expression $\kexp$ as follows:
  \[
    \begin{array}{rcl}
      \occfn{a}{w} &=& \{i \in \mathbb{N}\;|\; w[i] = a\} \\
      \occfn{\kexp}{w} &=& \{(i,j) \in \mathbb{N}^2 \;|\; w[i:j] \in [\![\kexp]\!]\}
    \end{array}
  \]
  As expected, for a symbol $a$, $\occfn{a}{w}$ returns the set of positions at which $a$ occurs in the string $w$, while for a regular expression, $k$, $\occfn{k}{w}$ returns the set of index pairs identifying factors of $w$ in the language of $\kexp$.
  
  Let $\tau$ be an arbitrary trace in $T$, let $t$ be an arbitrary thread ID in $\tids$.
  
  By covering, every path of an operation decomposes into scopes of maximal IRSteps and anchors of cooperative IRSteps, and by condition~(i) of well-formedness, each such anchor is a sum of scopes of atomic IRSteps.
  Together with orthogonality of $\mathcal{A}$, there exists a factorization of the projection of $\tau$ onto thread $t$, $\tau|_t = \tau_0 \tau_1 \cdots $ such that, for every $\tau_k$, there exist an induction-reduction $\alpha_k$ with its reduction pattern $\mathit{pat}_k = [\alpha_k]$ and $\tau_k \in [\![\mathit{pat}_k]\!]_t$.
  That is, $\tau_k$ is in the language defined by the reduction pattern of $\alpha_k$ tagged by thread $t$. 
  Since $\alpha$ is an atomic specification, $[\alpha] = \kMovR \kAnc \kMovL$.
  Therefore, the set $\occfn{\kMovR \kAnc \kMovL}{\tau|_t}$ induces a total interval order. The interval order is defined in the usual way: $(i_1, j_1) \leq (i_2, j_2) \Leftrightarrow j_1 \leq i_2$ and it's strict whenever $j_1 < i_2$.
  
  Define the function $f : \occfn{\kMovR \kAnc \kMovL}{\tau|_t} \to \occfn{\indAct}{\tau|_t}$ by:
  \[
    f((i, j)) = l,\text{ where } i \leq l < j \text{ and } \tau|_t(l) = \indAct
  \]
  We show that $f$ is a bijection.

  From $(i)$ it follows any word in $\kMovR \kAnc \kMovL$ has exactly one occurrence of $\indAct$, that is, $l$ exists and it's unique. That ensures that the function $f$ is well defined.
  It's immediate to see that $f$ is injective, since there is no overlap between $\kMovR \kAnc \kMovL$-factors in $\tau_t$.
  
  To prove surjectivity of $f$ we proceed by contradiction.
  Assume that there exists $l \in \occfn{\indAct}{\tau|_t}$ that lies outside the $\kMovR \kAnc \kMovL$-factors of $\tau|_t$. Let $\tau_l$ be such factor.
  By the factorization of $\tau|_t$, it must be that $\tau_l$ is in the language of the reduction pattern $\mathit{pat}' = [\alpha']$ of some IRStep $\alpha'$ that is distinct from $\alpha$.
  We proceed by case whether $\alpha \prec \alpha'$ or $\alpha \not\prec \alpha'$. Both cases are immediately discharged by contradiction.
  The first contradicts $(ii)$. This requires a case analysis on the structural dependency between the reduction pattern of $\alpha$ and the reduction components of $\alpha'$ that justifies the order between $\alpha$ and $\alpha'$.
  The second contradicts $(iii)$.

  Lastly, $f$ is order-preserving by definition.
\end{proof}

\begin{lemma}
  Let $\mathcal{A}$ be a well-formed and covering collection of IRSteps for a concurrent object $\cobj$ that is orthogonal.
  For any $\alpha = (\indAct^{\cup}, \mathsf{coop}(\kMovR \triangleright \kAnc \triangleleft \kMovL )) \in \mathcal{A}$, there exists a family of trace- and thread-indexed, order-preserving bijections
  \[\{\occfn{\indAct^{\cup}}{\tau|_t} \leftrightarrow \occfn{\kAnc}{\tau|_t}\}_{\tau,t}\]
  provided that
  \begin{enumerate}[label=(\roman*)]
  \item for each $\indAct \in \indAct^{\cup}$, there exists an atomic IRStep $\alpha_a \in \mathcal{A}$ such that $\alpha_a \prec \alpha$
  \item $N = \sum \kexp$ for $ \kexp \in \{R_aN_aL_a \,|\,\exists\,(\indAct_a, \mathrm{atom}(R_a \triangleright N_a \triangleleft L_a)) \prec \alpha \} $
  \item for each $\alpha_a = (\indAct_a, \mathrm{atom}(R_a \triangleright N_a \triangleleft L_a))$ such that $\alpha_a \in \mathcal{A}$ and $\alpha_a \prec \alpha$, there exists a family of trace- and thread-indexed order-preserving bijections $\{f_{\tau,t}: \occfn{\indAct_a}{\tau|_t} \leftrightarrow \occfn{R_a N_a L_a}{\tau|_t}\}_{\tau,t}$.
  \end{enumerate}
\end{lemma}

\begin{proof}
  Fix a trace $\tau$ and a thread $t$.
  
  The set $\occfn{\indAct^{\cup}}{\tau|_t}$ admits a partition $\bigcup_{\indAct_a \in \indAct^{\cup}} \occfn{\indAct_a}{\tau|_t}$.
  
  Let $N_\cup = \{R_aN_aL_a \,|\, \exists\,(\indAct_a, \mathrm{atom}(R_a \triangleright N_a \triangleleft L_a)) \prec \alpha \}$. 
  By the condition \textit{(ii)}, i.e., $N = \sum R_aN_aL_a$, and orthogonality $\mathcal{A}$, it must be that
  $\occfn{N}{\tau|_t}$ admits a partition $\bigcup \occfn{R_aN_aL_a}{\tau|_t}$.

  By assumption \textit{(iii)}, for each predecessor atomic IRStep $\alpha_a = (\indAct_a, \mathrm{atom}(R_a \triangleright N_a \triangleleft L_a))$ there is an order-preserving bijection $\occfn{\indAct_a}{\tau|_t} \leftrightarrow \occfn{R_aN_aL_a}{\tau|_t}$.
  We can define a global bijection from the family of corresponding partitions related by componentwise order-preserving bijections, and this concludes the proof.
\end{proof}

\paragraph{Blocks and owners}
Fix a well-formed and orthogonal collection $\mathcal{A}_\cobj$ with merged collection $\mathcal{A}_m$.
For $\beta \in \mathcal{A}_m$ and a trace $\tau$, a \emph{$\beta$-block} of $\tau$ is a factor of $\tau$ that belongs to $(\!|\redproj(\beta)|\!)$.
A trace realizes $\redproj(\beta)$ exactly when every path of the scope of $\beta$ in a thread projection lies in a $\beta$-block.
A \emph{segment} of a block is a maximal factor executed by a single thread: an atomic block is one segment, and a cooperative block consists of its $R$-paths, its anchor, and its $L$-paths.
For a thread $s$ with events in a block $\varphi$, the \emph{$s$-path} of $\varphi$ is the concatenation of the segments of $s$ in $\varphi$.
It is a factor of $\tau|_s$, since $\varphi$ is contiguous.
Its \emph{owner} is the IRStep of $\mathcal{A}_\cobj$ whose scope contains it: a member of $\beta$, or, for the anchor of a cooperative block, an atomic IRStep $\alpha_a \in C_{\beta'}$ of a member $\beta'$ of $\beta$ (well-formedness condition (i)).

We use a fact about occurrences of words: two factors of a word that share a position are nested, or a nonempty proper suffix of one is a prefix of the other.
Hence, if two paths of a thread projection share an event and their owners $\gamma \neq \gamma'$ satisfy $\redproj(\gamma) \orthog \redproj(\gamma')$, we reach a contradiction.
If $\gamma \prec \gamma'$, orthogonality of $\mathcal{A}_\cobj$ leaves only the case where the path of $\gamma$ is a proper factor of the path of $\gamma'$.
If $\gamma = \gamma'$ is atomic and the premises of \ruleref{Atom} hold for it, the two paths coincide: non-self-overlap excludes a partial overlap, and two nested paths contain the same induction action, which the bijection premise maps to a single path.

\begin{lemma}[Block preservation]\label{lem:block-pres}
  Let $\mathcal{A}_\cobj$ be well-formed and orthogonal, $\alpha \in \mathcal{A}_\cobj$ an IRStep whose rule premises hold, $T \in \RC_\alpha$, and $\tau \in T$.
  Let $\pi$ be an occurrence in $\tau|_t$ of a path of the scope of $\alpha$; if $\alpha$ is cooperative, let $\nu$ be an anchor occurrence of another thread, executed without interruption, that lies between the $R$-part and the $L$-part of $\pi$.
  Let $\tau' \in Traces(\cobj)$ be obtained from $\tau$ by relocating events of $\pi$, preserving the order of the events of each thread and of the events that are not relocated, so that the relocated events
  \begin{enumerate}[label=(\alph*)]
  \item become adjacent to events of $\pi$, forming with them a factor of $\pi$ that is contiguous in $\tau'$; or
  \item for cooperative $\alpha$, become adjacent to $\nu$: the $R$-part, contiguous, immediately before $\nu$, and the $L$-part, contiguous, immediately after $\nu$.
  \end{enumerate}
  Then $\tau' \in T$.
  The same holds when contiguous $R$-paths (resp.\ $L$-paths) of distinct threads that are adjacent to each other and to $\nu$ are permuted.
\end{lemma}

\begin{proof}
  By definition, $T = Traces(\cobj) \cap \bigcap_{\beta \in B} [\![\beta]\!](Traces(\cobj))$ for some $B \subseteq \mathcal{B}_\alpha$, and $\tau' \in Traces(\cobj)$.
  The relocation preserves every thread projection, so $\tau'|_s = \tau|_s$ for every $s$, and it suffices to show that every $\beta$-block $\varphi$ of $\tau$, for $\beta \in B$, is still a factor of $\tau'$ with the same sequence of events.
  Events that are not relocated keep their relative order, and relocated events land next to events of $\pi$, next to $\nu$, or between paths adjacent to $\nu$.
  Hence $\varphi$ can be affected only if it contains an event of $\pi$, or contains events on both sides of a landing position, and then it contains an event of $\nu$ or of an adjacent $R$- or $L$-path.
  Note that $\beta \neq \widehat{\alpha}$, since $\widehat{\alpha} \notin \mathcal{B}_\alpha$.

  \emph{Case $\varphi$ shares an event with $\pi$.}
  Let $\sigma$ be the $t$-path of $\varphi$, with owner $\gamma$, so $\sigma$ and $\pi$ share an event.
  \begin{itemize}
  \item $\gamma = \alpha$. If $\gamma$ is a member of $\beta$, then $\beta = \widehat{\alpha}$, a contradiction. Otherwise $\alpha$ is atomic and anchors $\varphi$, and $\sigma = \pi$ by the fact above. The anchor segment $\sigma$ is contiguous in $\tau$, so the relocation moves no event of $\pi$, and $\varphi$ is unchanged.
  \item $\gamma$ and $\alpha$ are $\prec$-incomparable. Then $\redproj(\gamma) \orthog \redproj(\alpha)$, a contradiction.
  \item $\gamma \prec \alpha$. Then $\gamma$ is atomic and $\sigma$ is a proper factor of $\pi$. If $\gamma$ anchors $\varphi$, well-formedness condition (iv) gives $\redproj(\gamma) \orthog \redproj(\alpha)$, since $\alpha \not\prec \gamma$, a contradiction. Otherwise $\varphi = \sigma$ is an atomic block, contiguous in $\tau$. If $\alpha$ is cooperative, $\sigma$ lies within the $R$-part or within the $L$-part of $\pi$: a contiguous $\sigma$ containing the last event of the $R$-part and the first event of the $L$-part would leave no room for $\nu$. Each move relocates the events of a part of $\pi$ in order, next to the rest of that part, so an event of $\sigma$ that is relocated lands next to its neighbors in $\sigma$, and $\sigma$ remains contiguous.
  \item $\alpha \prec \gamma$. Then $\pi$ is a proper factor of $\sigma$. If $\gamma$ is a member of $\beta$, then $\beta \not\prec \widehat{\alpha}$ and $\redproj(\gamma) \orthog \redproj(\alpha)$ fails by non-factoring, contradicting $\beta \in \mathcal{B}_\alpha$. Otherwise $\gamma$ anchors $\varphi$, so $\sigma$ is contiguous in $\tau$, hence so is $\pi$, and the relocation moves no event of $\pi$.
  \end{itemize}

  \emph{Case $\varphi$ shares an event with $\nu$} ($\alpha$ cooperative, with $\nu$ executed by $t_i$ and owned by $\alpha_\nu \in C_\alpha$).
  Let $\sigma$ be the $t_i$-path of $\varphi$, with owner $\gamma$.
  If $\gamma \neq \alpha_\nu$ and $\gamma \not\prec \alpha_\nu$, condition (iv) gives $\redproj(\alpha_\nu) \orthog \redproj(\gamma)$, a contradiction.
  If $\gamma \prec \alpha_\nu$, then $\sigma$ is a proper factor of $\nu$; its neighbors in $\tau$ are events of $\nu$, so $\varphi = \sigma$ lies strictly inside $\nu$ and no event lands inside it.
  If $\gamma = \alpha_\nu$, then $\sigma = \nu$ by the fact above.
  If $\varphi = \sigma$ is atomic, events land only outside $\nu$.
  Otherwise $\nu$ is the anchor of $\varphi$, and $\alpha_\nu \in C_{\beta'}$ for a member $\beta'$ of $\beta$; by condition (iv), $\beta'$ has the anchor of $\alpha$, so $\beta' \in \mathit{members}(\widehat{\alpha})$ and $\beta = \widehat{\alpha}$, a contradiction.

  \emph{Case $\varphi$ shares no event with $\pi$ or $\nu$, but contains events on both sides of a landing position.}
  Such a position lies between $\nu$ and a path adjacent to it, or between two paths adjacent to $\nu$, so $\varphi$ contains a path $\rho$ adjacent to $\nu$, owned by a member $\delta$ of $\widehat{\alpha}$, and a segment of another thread next to it.
  Hence $\varphi$ is cooperative, and $\rho$ contains a segment of $\varphi$.
  If that segment is the anchor of $\varphi$, its owner is an atomic IRStep whose path is part of the path of $\delta$, which contradicts condition (iv), since a cooperative $\delta$ precedes no IRStep.
  Otherwise the segment is a surrounding path of $\varphi$, and the anchor of $\varphi$ lies on the side of $\nu$ that $\varphi$ extends to.
  Between $\rho$ and $\nu$, $\tau$ contains only paths adjacent to $\nu$, and $\varphi$ does not contain $\nu$, so the anchor of $\varphi$ is one of these paths, which contradicts condition (iv) as before.
  The same argument applies to the permutation of adjacent $R$-paths or $L$-paths.

  In every case, $\varphi$ remains a factor of $\tau'$ with the same sequence of events, so $\tau' \in T$.
\end{proof}

\begin{lemma}[\cref{lem:free-anchor}]
  Let $\alpha$ be an atomic IRStep whose anchor $\kAnc$, or a cooperative IRStep whose right-mover $\kMovR$, accesses $XG$ in at most one label of each path.
  If the premises of \ruleref{Atom} (resp.\ \ruleref{Coop}) hold for $\alpha$, then $T \refordinv [\![\alpha]\!](T)$ for every $T \in \RC_\alpha$ (resp.\ with $T[\kAnc] = T$).
\end{lemma}

\begin{proof}
  A label that accesses only $XL_t$ commutes with every event of another thread in both directions, since the two events access disjoint variables.
  The proofs of \ruleref{Atom} and \ruleref{Coop} below use the precondition only for the moved path: in \ruleref{Atom}, the $\kAnc$-part of the selected path $\pi$ must be contiguous, and in \ruleref{Coop}, the $\kMovR$-part of each surrounding path.
  For an atomic $\alpha$ whose anchor has a global access $g$, we combine the moves of the \ruleref{Atom} proof with the local labels of the $\kAnc$-part: the labels before $g$ move to the right and those after $g$ to the left, so the whole path $\pi$ becomes contiguous around $g$.
  The guard $Q_{t}$ then holds where the moved $\kMovR$-part ends, since the contiguous $\kAnc$-part executes from there.
  For a cooperative $\alpha$ whose right-mover has a global access $g$, we first move the other labels of the $\kMovR$-part to $g$, which makes it contiguous at the position of $g$, and then proceed as in the \ruleref{Coop} proof.
  If a path has no global access, we gather it at its first label.
  Each move is of kind (a) in \cref{lem:block-pres}, so the moved trace stays in $T$, and the rest of each proof is unchanged.
\end{proof}

\begin{lemma}[\ruleref{Atom} Soundness]
  Let $\mathcal{A}_\cobj$ be a collection of IRSteps for a concurrent object $\cobj$, and $\alpha = (\indAct, \mathrm{atom}(R \triangleright N \triangleleft L)) \in \mathcal{A}_\cobj$.
  If the premises of rule~\ruleref{Atom} hold for $\alpha$, then $[N] \refordinv_\alpha [RNL]$.
\end{lemma}

\begin{proof}

%The limit of this chain therefore consists of representative traces of equivalence classes that are maximal with respect to the preference determined by the reduction; namely, they consist of all reduction blocks $r$ interspersed with unconstrained trace fragments.

Let $\alpha = (\indAct, \mathrm{atom}(R \triangleright N \triangleleft L))$ be an atomic IRStep.
Its restriction pattern is $r = \redproj(\alpha) = [RNL]$.
Fix a context $T \in \RC_\alpha$ that realizes the precondition, $T[N] = T$, so that the paths in $N$ execute in isolation in every trace of $T$.
We show $T \refordinv [\![\alpha]\!](T) = T[r]$.

Define $T^\alpha_0 = T$ and for any $k \geq 1$, let $T^\alpha_k$ denote the following restriction
\[ T^{\alpha}_k =  T \;\cap\; (\;(\bigcup_{0 \leq j \leq k-1} (\mathsf{Any}_{\neg r}  (\!|r|\!))^j \mathsf{Any}_{\neg r}) \;\cup\; (\mathsf{Any}_{\neg r} (\!|r|\!))^k \mathsf{Any}\;)\]
consisting of traces that admit a factorization $\tau_0\tau_{r_1}\tau_1\cdots\tau_{r_j}\tau_{j}$ for $j \leq k$ with $\tau_{r_i} \in (\!|r|\!)$, where $(\!|r|\!) = \bigcup_{t \in \tids}[\![R N L]\!]_{t}$.

The proof has two steps.
We begin with showing by induction that $\forall\;k \geq 0.\; T \refordinv T^\alpha_k$. This will let us infer that $T \refordinv \mathit{inf}_{k \geq 0} T^\alpha_k$, that is there is a reduction from $T$ to the greatest lower bound, i.e., $\mathit{inf}$ of all $T_k^{\alpha}$.
Then we demonstrate that $\mathit{inf}_{k \geq 0} T^\alpha_k$ coincides with $T[r] = [\![\alpha]\!](T)$.
Since $T$ is an arbitrary context of $\alpha$ realizing $[N]$, this gives $[N] \refordinv_\alpha [RNL]$.

\paragraph{Step 1.} We show by induction on $k$ that $T \refordinv T^\alpha_k$ for all $k \geq 0$.

\paragraph{Base case ($k =0$) } Since $T = T_0^{\alpha}$, the base case hold trivially.

\paragraph{Inductive step. } Assume that $T \refordinv T^\alpha_k$. We must prove $T \refordinv T^\alpha_{k+1}$.

Observe that by the definition of $T_k^{\alpha}$ it is the case that $T^\alpha_k \supseteq T^\alpha_{k+1}$.
Furthermore, if we can establish that for any $\tau \in T^\alpha_k$ there exists $\tau' \in T^\alpha_{k+1}$ such that $\tau \leq \tau'$, then we can infer that $T_k^{\alpha} \refordinv T_{k+1}^{\alpha}$. By transitivity of $\refordinv$ and the induction hypothesis we can conclude that $T \refordinv T^\alpha_{k+1}$.

Let $\tau$ be an arbitrary trace in $T_k^{\alpha}$. We proceed by case analysis on the number of occurrences of $\indAct$ in $\tau$.
  We use $\#(\indAct, \tau)$ to denote the function that inductively calculates such occurrences.
  We count only the occurrences of $\indAct$ that lie on a completed $\kMovR\kAnc\kMovL$-path, which the bijection premise matches with these paths; an occurrence on an unfinished path has no path to gather, and realization does not constrain it.
  % Note that the bijection between the occurrences of $\indAct$ and occurrences of $\pi_\kMovR \pi_\kAnc \pi_\kMovL \in \interp{\kMovR \kAnc \kMovL }$ in $\tau$ allows us to retrieve the corresponding $(\pi_\kAnc)_{t_i}$, for some $t_i \in \tids$, of any $\indAct$ in $\tau$.

  \paragraph{Case $\#(\indAct, \tau) \leq k$.}
  The proof is immediate by choosing $\tau' = \tau$.
  The condition of $\tau' \in T_{k+1}^{\alpha}$ holds, since for any $l \leq k$, the trace $\tau$ has the first $l$ occurrences of paths $\pi$ in ${\kMovR \kAnc \kMovL}$ already arranged in canonical form, and for $(k+1)^{th}$ the condition holds vacuously.

  \paragraph{Case $\#(\indAct, \tau) \geq (k+1)$.}
  We show how to derive a trace $\tau' \in T_{k+1}^{\alpha}$ from $\tau$ such that $\tau \leq \tau'$.
  Let $(\indAct)_t$ be the $(k+1)^{th}$ occurrence of $\indAct$ in $\tau$; the subscript $t$ indicates the thread ID that executes it.
  By the existence of an bijective map between $\occfn{\indAct}{\tau|_t}$ and $\occfn{\kMovR \kAnc \kMovL}{\tau|_t}$ we know that there is a trace fragment $\pi_t \in [\![\kMovR \kAnc \kMovL]\!]_t$ in the projection of the trace onto thread $t$, denoted by $\tau|_t$, that corresponds to $(\indAct)_t$.
  We write $\pi_t = (\pi(i):t)_{i=1}^{|\pi|}$ as a shorthand for pointwise tagging the control path $\pi$ with the thread identifier $t$. Furthermore, $\pi_t$ admits a factorization $\pi_t = (\pi_{\kMovR})_{t}(\pi_\kAnc)_t(\pi_\kMovL)_t$, where $\pi_\kMovR \in [\![\kMovR]\!]$, $\pi_\kAnc \in [\![\kAnc]\!]$, and $\pi_\kMovL \in [\![\kMovL]\!]$.
  
  Since $\tau \in T$ and $T[N] = T$, then it must be that $\tau$ admits the factorization $\tau_0\tau_{N_1}\tau_1\tau_{N_2}\cdots$, where for all $i$, $\tau_{N_i} \in [\![\kAnc]\!]_{t_i}$ for some $t_i \in \tids$.
  Therefore we can infer that $\tau$ admits also the following factorization:
  \[
    \exists\; \tau_1\;\tau_2 \in \evs^*.\; \tau = \tau_1\,(\pi_\kAnc)_{t}\,\tau_2
  \]
  such that the events in $(\pi_\kMovR)_t$ occur in $\tau_1$ and are interleaved with actions from other threads, and similarly, the events in $(\pi_\kMovL)_t$ are interleaved with other actions in $\tau_2$.
  
  % We instantiate the rule $\ruleref{Atom}$ for the thread $t$ and we apply the premise that gives us the pre- and post-contexts of the path $(\pi_\kAnc)_t \in [\![\kAnc]\!]$ executed by $t$:
  % \[
  %   (\pi_\kAnc)_{t} = B_{t} (\pi_\kAnc)_{t} B'_{t}
  % \]
  We instantiate the rule~\ruleref{Atom} for the thread $t$ and we apply the premise giving us the guards $Q_t$ and $Q'_t$ from the grounding Hoare triple for the path $(\pi_\kAnc)_t \in [\![\kAnc]\!]$ executed by $t$:
  \[
    \{Q_t\}(\pi_N)_t \{Q'_t\}
  \]
  Since $Q_t$ holds immediately before every occurrence of $\kAnc_t$, the fragment that $(\pi_\kMovR)_t$ crosses ends in a state satisfying $Q_t$; since the triple is valid, the fragment that $(\pi_\kMovL)_t$ crosses starts in a state satisfying $Q'_t$.
  Each move is checked on the configurations of the given execution, as the guards of contextual movers are (Apx.~\ref{sec:contextual-comm}).

By the definition of the contextual right mover, $\commRM{(R)_t}{Q_t}$, and the fact that $\pi_R \in [\![R]\!]$, we infer that:
\begin{equation}
\exists\;\tau_1' \in \evs^*.\; \tau \leq \tau_1'(\pi_\kMovR)_t(\pi_\kAnc)_t\tau_2
\end{equation}

Similarly, by the definition of $\commLM{Q'_t}{(L)_t}$ and the fact that $\pi_L \in [\![L]\!]$:
\begin{equation}
\exists\;\tau_1',\tau_2' \in \evs^*.\; \tau \leq \tau_1'(\pi_\kMovR)_t(\pi_\kAnc)_t(\pi_\kMovL)_t\tau'_2
\end{equation}

  Take $\tau' = \tau_{1}'(\pi_{\kMovR})_t(\pi_\kAnc)_t(\pi_\kMovL)_t\tau_2'$.
  
  The final step of our induction step is to show that $\tau' \in T^\alpha_{k+1}$.
  Each of the two moves relocates a part of $\pi_t$ next to $(\pi_\kAnc)_t$, so by \cref{lem:block-pres}(a) the reordered trace $\tau'$ stays in $T$.

  First, by the fact that the bijections $\forall\;t \in \tids. \occfn{\indAct}{\tau|_t} \leftrightarrow \occfn{\kMovR \kAnc \kMovL}{\tau|_t}$ are also order-preserving, we infer that the first $k$ occurrences of paths $\pi \in [\![\kMovR \kAnc \kMovL]\!]$ must occur in the prefix $\tau_1$ of $\tau$. That it, $\tau$ admitted the factorization
  \[
    \tau = \tau_{10}(\pi_1)_{t_1}\tau_{11}(\pi_2)_{t_2}\tau_{12}\cdots(\pi_k)_{t_k}\tau_{1k}(\pi_N)_t\tau_2, \text{ where } \forall\; j \leq k. \pi_j \in [\![RNL]\!] 
  \]
  We proceed by case analysis on whether there exists $j \leq k$, s.t. $t_j = t$.
  \paragraph{Case ($\nexists\; j \leq k.\;t_j = t$).} Then all previous $(\pi_{RNL})_{t_j}$ occur in the prefix $\tau_1'$ of $\tau'$, since their actions were not selected during the previous rewritings of constructing the witness $\tau'$. This concludes this case
  \paragraph{Case $\exists; j \leq k.\;t_j = t$}.
  We prove by contradiction that the trace fragment $(\pi_{j})_{t_j}$ in $\tau_1$ has not been affected by the previous rewritings.
  Let $a_t$ be the first action encountered when traversing $(\pi_R)_t$ in reverse that occurs in $(\pi_{RNL})_{t_j}$.
  This implies that suffix of $(\pi_j)$ and prefix of $(\pi_R\pi_N\pi_L)$ overlap.
  However this contradicts the non-self-overlap condition $\fselfovl([RNL]) = \emptyset$ of the rule.

  This proves that $\tau'$ admits a factorization:
  \[
    \tau' = \tau'_{10}(\pi_1)_{t_1}\tau'_{11}(\pi_2)_{t_2}\tau'_{12}\cdots(\pi_k)_{t_k}\tau'_{1k}(\pi_R\pi_N\pi_L)_t\tau'_2
  \]
  where for all $j \leq k$ it is the case that $\pi_j \in [\![RNL]\!]$ and $(\pi_R \pi_N \pi_L) \in [\![RNL]\!]$.
  This concludes the proof that $\tau' \in T^\alpha_{k+1}$.

  \paragraph{Step 2.} We prove that $T \refordinv T[r] = [\![\alpha]\!](T)$.
  First, $T[r] \subseteq T$.
  Let $\tau \in T$ and $n = \#(\indAct, \tau)$.
  Applying the construction of Step~1 for $k = 0, \ldots, n-1$ yields $\tau \tord \tau_n$ with $\tau_n \in T$, in which the $n$ counted $\kMovR\kAnc\kMovL$-paths execute without interruption, since each step preserves the blocks formed before it.
  By the bijection premise, these are all the completed $\kMovR\kAnc\kMovL$-paths of every thread projection, so $\tau_n$ realizes $r$ and $\tau_n \in T[r]$.

  This concludes our proof.
\end{proof}
\vfill

\begin{lemma}[\ruleref{ASeq} Soundness]
  Let $\mathcal{A}_\cobj$ be a collection of IRSteps for a concurrent object $\cobj$, and $\alpha_i = (\indAct_i, \mathrm{atom}(R_i \triangleright N_i \triangleleft L_i)) \in \mathcal{A}_\cobj$ for $1 \leq i \leq n$.
  If the premises of rule~\ruleref{ASeq} hold, then $[\sum_i N_i] \refordinv_{\alpha_1,\ldots,\alpha_n} [\sum_i R_iN_iL_i]$.
\end{lemma}
\begin{proof}
Let $P_i \triangleq R_i N_i L_i$, and fix $T \in \bigcap_i \RC_{\alpha_i}$ with $T[\sum_i N_i] = T$.
Let $T_0 = T$ and $T_i = T_{i-1}[P_i]$ for $1 \leq i \leq n$.
We show by induction on $i$ that $T \refordinv T_i$, $T_i \in \bigcap_{j > i} \RC_{\alpha_j}$, and $T_i[N_j] = T_i$ for $j > i$.
For $i = 0$, the last two claims hold since $T[\sum_j N_j] = T[N_1]\cdots[N_n] \subseteq T[N_j] \subseteq T$ by \cref{sec:irspecs}.
For $i \geq 1$, the induction hypothesis gives $T_{i-1} \in \RC_{\alpha_i}$ and $T_{i-1}[N_i] = T_{i-1}$, so the premise $[N_i] \refordinv_{\alpha_i} [P_i]$ gives $T_{i-1} \refordinv T_i$, and $T \refordinv T_i$ by transitivity.
Moreover, $T_i = T_{i-1} \cap [\![\alpha_i]\!](Traces(\cobj))$, and the premise $[P_i] \orthog [P_j]$ places $\alpha_i$ in $\mathcal{B}_{\alpha_j}$, so $T_i \in \RC_{\alpha_j}$ for $j > i$.
Finally, restrictions commute, so $T_i[N_j] = T_{i-1}[N_j][P_i] = T_i$.

For $i = n$, $T \refordinv T_n = T[P_1]\cdots[P_n] = [\![\alpha_1;\ldots;\alpha_n]\!](T)$, and by \cref{sec:irspecs} this set equals $T[\sum_i P_i]$.
Since $T$ was arbitrary, $[\sum_i N_i] \refordinv_{\alpha_1,\ldots,\alpha_n} [\sum_i P_i]$.
\end{proof}

\begin{lemma}[\ruleref{Coop} Soundness]
  Let $\mathcal{A}_\cobj$ be a well-formed collection of IRSteps for a concurrent object $\cobj$, with merged collection $\mathcal{A}_m$, and $\alpha = (\indAct^{\cup}, \mathrm{coop}(R \triangleright N \triangleleft L)) \in \mathcal{A}_\cobj$.
  If the premises of rule~\ruleref{Coop} hold for $\alpha$, then $[R + N] \refordinv_\alpha \llangle R[N]L\rrangle$.
\end{lemma}

\begin{proof}

Fix a cooperative IRStep $\alpha = (\indAct^{\cup}, \mathrm{coop}(R \triangleright N \triangleleft L))$.
As in the previous proof, we fix a context $T \in \RC_\alpha$ that realizes the precondition, $T[R + N] = T$, so that the paths in $R$ and in $N$ execute in isolation in every trace of $T$.
We need to prove that the premises of the rule establish $T \refordinv [\![\alpha]\!](T) = T[r]$, where $r = \redproj(\alpha) = \llangle R[N]L \rrangle$. 

We again introduce the restriction $T^\alpha_k$, where $T_0^\alpha = T$ and for $k\geq1$ it is defined as follows:
\[ 
T^{\alpha}_k =  T \;\cap\; (\;(\bigcup_{0 \leq j \leq k-1} (\mathsf{Any}_{\neg r}  (\!|r|\!))^j \mathsf{Any}_{\neg r}) \;\cup\; (\mathsf{Any}_{\neg r} (\!|r|\!))^k \mathsf{Any}\;)
\]
Recall that the semantics of the cooperative restriction pattern $r = \llangle R [N] L \rrangle$ is given by:
\[
  (\!|\llangle R  [N]  L \rrangle|\!) = \bigcup_{t \in \tids} \bigcup_{J \subseteq \tids \backslash \{t\}}(\overrightarrow{\mathrm{\Pi}}_{t_j \in J}[\![\kMovR]\!]_{t_j})[\![\kAnc]\!]_t(\overleftarrow{\mathrm{\Pi}}_{t_j \in J}[\![\kMovL]\!]_{t_j})
\]
The proof has two parts, following a similar strategy as seen previously in the proof of Rule~\ruleref{Atom}.
The first part shows the induction on $k$ that $\forall\; k \geq 0.\; T \refordinv T^\alpha_k$.
The key difference from the previous proof of Rule~\ruleref{Atom} is the interplay between the thread executing the actions in $N$ and the other threads executing the paths represented by $R$ and $L$. 
To this point, at each inductive step, we must show that it exists a subset of threads running the paths in $R$ and $L$ and which interfere with the thread executing a control path in $N$.
It turns out that we can define it by scanning the trace interval between two subsequence occurrences of $N$-paths.
The second part is as before to show that the greatest lower bound of restrictions $T^\alpha_k$ coincides with $T[r] = [\![\alpha]\!](T)$.
Since $T$ is an arbitrary context of $\alpha$ realizing $[R + N]$, this gives $[R + N] \refordinv_\alpha \llangle R[N]L\rrangle$.

\paragraph{Step 1.} We show by induction on $k$ that $T \refordinv T^\alpha_k$ for all $k \geq 0$.

\paragraph{Base case ($k =0$) } Since $T = T_0^{\alpha}$, the base case hold trivially.

\paragraph{Inductive step. } Assume that $T \refordinv T^\alpha_k$. We must prove $T \refordinv T^\alpha_{k+1}$.
By definition of $T^\alpha_k$ we get that $T^\alpha_{k} \supseteq T^\alpha_{k+1}$.
Next we prove that $\forall\; \tau \in T^\alpha_k.\;\exists\; \tau' \in T_{k+1}^\alpha.\; \tau \leq \tau'$.

Let $\tau$ be an arbitrary trace in $T_k^\alpha$.

We use the same notation for the number of occurrences of the induction action $\indAct^{\cup}$ in a trace, only this time, since the induction component $\indAct^{\cup}$ is a set of actions, the helper function $\#(\indAct^{\cup}, \tau)$ scans for any $\indAct \in \indAct^{\cup}$ in a trace restriction.
We proceed by case analysis on $\#(\indAct^{\cup}, \tau)$.

\paragraph{Case $\#(\indAct^{\cup}, \tau) \leq k$.}
The proof is immediate by taking $\tau' = \tau$.

\paragraph{Case $\#(\indAct^{\cup}, \tau) \geq (k+1)$.}
We show next how to derive $\tau' \in T^\alpha_{k+1}$ such that $\tau \leq \tau'$.
We begin by identifying the $k$-th and $(k+1)$-th occurrences of an (possibly different) action in $\indAct^{\cup}$ in $\tau$, and then using the bijective maps $f_{\tau,t_k}$ and $f_{\tau,t_i}$, where $t_k$ and $t_i$ are the threads executing the $k$-th and the $(k+1)$-th occurrences of an (possibly different) action in $\indAct^{\cup}$, respectively, to obtain the following factorization of $\tau$:
\[
\tau = \tau_1(\pi_{N_k})_{t_k}\tau_2(\pi_{N_i})_{t_i}\tau_3
\]
where $(\pi_{N_{k}})_{t_{k}}$, $(\pi_{N_{i}})_{t_{i}}$ are the paths represtented by $N$ corresponding to $(\indAct')_{t_{k}}$, and $(\indAct'')_{t_i}$, respectively, with $\indAct', \indAct'' \in \indAct^{\cup}$.

We introduce some additional notation. For any trace $\tau=e_0e_1\ldots e_n$, we write $t[i]$ for the event at index $i$, $\tau[i:j]$ for the trace fragment $e_ie_{i+1}\ldots e_{j-1}$, $\tau[:i]$ for the prefix $e_0\ldots e_{i-1}$, and $\tau[j:]$ for the suffix $e_j\ldots e_n$. We also use the following auxiliary functions. Given a regular expression $\kexp$ over an alphabet $\Sigma$, we define $first(\kexp) \subseteq \Sigma$ and $last(\kexp) \subseteq \Sigma$ to be the sets of symbols that can appear, respectively, as first and last symbol of any word in the language of $\kexp$. For any trace $\tau$, let $suf(\tau) \subseteq Ev^*$ (resp. $pref(\tau) \subseteq Ev^*$) denote the set  of all prefix (resp. suffix) subtraces of $\tau$.

Let $k_1, k_2, i_1, i_2$ be indices such that $\tau[k_1:k_2] = (\pi_{N_k})_{t_k}$ and $\tau[i_1:i_2] = (\pi_{N_i})_{t_i}$.
For $k = 0$, there is no $k$-th occurrence, and we take $k_1 = k_2 = 0$.
It follows from the factorization of $\tau$ and that empty word is not in $N$ that $k_1 < k_2 < i_1 < i_2$.

Next, we define the following set of thread identifiers:
\[
    J = \left\{ t_j \;\middle|\;\begin{array}{l}
      \exists\; m \in \{k_2,\ldots,i_1-1\}.\;\\
      \qquad \tau[m] \in (\{t_j\} \times last(R)) \;\wedge\; suf(\tau[:i_1]|_{t_j}) \cap [\![R]\!]_{t_j} \neq \emptyset \\
      \wedge \\
      \forall\; m' \in \{k_2,\ldots,i_1-1\}.\; \\
      \qquad \tau[m'] \notin (\{t_j\} \times first(L))\\
      \wedge \\
      pref(\tau[i_2:]|_{t_j}) \cap [\![L]\!]_{t_j} \neq \emptyset
    \end{array}\right\}
\]
and show that it characterizes precisely the threads contributing to the $(k+1)$-th cooperative block of events represented by $\mathsf{coop}\{R,N,L\}$.

A thread $t_j$ satisfies the defining property of $J$ if it executes a path $\pi$ which can be decomposed as $\pi = \pi_R\pi_L$, where $(\pi_R)_{t_j}$ is executed before $(\pi_{N_i})_{t_i}$ and $(\pi_L)_{t_j}$ is executed after. Moreover $\pi_R \in [\![R]\!]$ and $\pi_L \in [\![L]\!]$.
We define the existence of such a path split by the presence of an occurrence, within $\tau_R$, of the last event of some path in $R$, and by the absence, within $\tau_L$, of any occurrence of a first action of a path in $L$.
Note that this condition excludes paths $\pi$ where the last action in $\pi_R$ coincides with the first action in $\pi_L$, since such a split would be ambiguous.

We prove that for every $t_j \in J$, there exists a trace $\tau'$ with the following factorization:
\[
  \tau' = \tau_1'(\pi_{N_k})_{t_k}\tau_2'(\pi_R)_{t_j}(\pi_N)_{t_i}(\pi_L)_{t_j}\tau_3'  
\]
such that $\tau \leq \tau'$, where $(\pi_R)_{t_j} \in [\![R]\!]_{t_j}$ and $(\pi_L)_{t_j} \in [\![L]\!]_{t_j}$.

Let $t_j$ be an arbitrary thread identifier in $J$. 

We proceed by instantiating the Rule~\ruleref{Coop} for the threads $t_i$ and $t_j$.

%By the premise $\wkht{B_{t_i}}{N_{t_i}}{B'_{t_i}}$ we obtain the pre- and post- predicate contexts of the anchor $N$. 

By the defining property of $t_j$, there exists a path $\pi = \pi_R\pi_L$ executed by thread $t_j$ such that all events in $(\pi_R)_{t_j}$ are interleaved with actions of other threads and executed before $(\pi_{N_i})_{t_i}$, while all events of $(\pi_L)_{t_j}$ are executed after $(\pi_{N_i})_{t_i}$ and are also interleaved with other threads' actions. Moreover $\pi_R \in [\![R]\!]$ and $\pi_L \in [\![L]\!]$.

According to the rule premises, the guards $Q_{t_j} = \spost((\kMovR)_{t_j}, True)$ and $Q'_{t_j} = \spost((\kAnc)_{t_i},Q_{t_j})$ summarize the effect of the surrounding paths executed by thread $t_j$.
Namely, $Q_{t_j}$ characterizes the states reachable after executing a path in $\kMovR$, while $Q'_{t_j}$ characterizes the states reached after the anchor executes from a state satisfying $Q_{t_j}$.

Since $T[R] = T$, the path $(\pi_R)_{t_j}$ executes without interruption, so $Q_{t_j}$ holds for the state immediately after its last action.

Consider now the last action, say $c$, in $\pi_R$, and the first action, say $d$, in $\pi_L$, both executed by $t_j$. This will give us the factorization:
\[
  \tau = \tau_1(\pi_{N_k})_{t_k}\tau_{21}(c_{t_j})\tau_{22}(\pi_N)_{t_i}\tau_{31}(d_{t_j})\tau_{32}  
\]

Observe that any actions in $\tau_{22}$ are executed by threads in the environment, different from both $t_i$ and $t_j$.
Furthermore, no action in  $\bk(N)$ can occur in the $\tau_{22}$.
Indeed, suppose for contradiction, that there exists such an action occurring in $\tau_{22}$.
Since $T[N] = T$, traces in $T$ execute $N$-paths in isolation,
and $\bk(N) \overset{t_i}{\leftrightarrow} N$, it must be that any action in $\bk(N)$ can arise only from such paths.
Therefore, such action would have to belong to another isolated occurrence of an $N$-path.
By the bijection $\indAct^{\cup} \overset{}{\leftrightarrow} N$, there would be an additional occurrence of an
action from $\indAct^{\cup}$ strictly between the $k$-th and the $(k+1)$-th ones, contradicting the choice
of $(\pi_{N_i})_{t_i}$ as the $(k+1)$-th occurrence.

Hence, $\tau_{22}$ is free of synchronization primitives from $\bk(N)$.
By the premise $\IStable(Q_{t_j}, \overline{\bk(N)})$,
the guard $Q_{t_j}$ is therefore preserved through this interval, that is $Q_{t_j}$ holds before executing the path $(\pi_N)_{t_i}$, and $Q'_{t_j}$ holds immediately after it.

% Next, we assume a predicate context $C_{t_j}$, such that, in every reachable configuration in which thread $t_j$ has completed the execution of $\pi_R$ and thread $t_i$ is about to execute $(\pi_N)$, the projection of the state onto $L_{t_j} \cup G$ satisfies $C_{t_j}$. The post-context $C'_{t_j}$ is defined by the formula in the rule in terms of the strongest postcondition of $N_{t_i}$ for $C_{t_j} \wedge B_{t_i}$.

%Then, the Hoare-style premise $\{C_{t_j}\}N_{t_i} \{C'_{t_j}\}$ states that execution of the anchor $(\pi_N)$ by thread $t_i$ transforms the context $C_{t_j}$ to the one from which the fallback path $\pi_L$ is enabled for thread $t_j$.

We can now exploit the contexts for the commutativity movers over KAT.
By the definition of the contextual right mover, $\commRM{(R)_{t_j}}{Q_{t_j}}$, applied to the fragment between $(\pi_R)_{t_j}$ and $(\pi_{N_i})_{t_i}$, which ends in a state satisfying $Q_{t_j}$, and the fact that $\pi_R \in [\![R]\!]$, we infer that:
\begin{equation}
\exists\;\tau_1', \tau_2' \in Ev^*.\; \tau \leq \tau_1'(\pi_{N_k})_{t_k}\tau_2'(\pi_R)_{t_j}(\pi_N)_{t_i}\tau_3 
\end{equation}
Similarly, by the definition of $\commLM{Q'_{t_j}}{(L)_{t_j}}$, applied to the fragment between $(\pi_{N_i})_{t_i}$ and $(\pi_L)_{t_j}$, which starts in a state satisfying $Q'_{t_j}$, and the fact that $\pi_L \in [\![L]\!]$:
\begin{equation}
\exists\;\tau_1',\tau_2',\tau_3' \in Ev^*.\; \tau \leq \tau_1'(\pi_{N_k})_{t_k}\tau_2'(\pi_R)_{t_j}(\pi_N)_{t_i}(\pi_L)_{t_j}\tau_3'
\end{equation}

Therefore we must have:
\[
  \forall\;t_j \in J.\;\exists\;\tau_1',\tau_2',\tau_3' \in Ev^*.\; \tau \leq \tau_1'(\pi_{N_k})_{t_k}\tau_2'(\pi_R)_{t_j}(\pi_N)_{t_i}(\pi_L)_{t_j}\tau_3'
\]

Assume that $J = \{t_{j_1}, \ldots, t_{j_m}\}$ such that $t_{j_1} < \ldots < t_{j_m}$.
The condition $R \swaprel R$ (resp. $L \swaprel L$) states that every path in $R$ (resp. $L$) consists of commutative actions, and consequently, we can rearrange them in increasing (resp. decreasing) order of their thread identifiers, it follows that:
\[
  \tau \leq \tau_1'(\pi_{N_k})_{t_k}\tau_2'(\pi_{R_1})_{t_{j_1}}\ldots(\pi_{R_m})_{t_{j_m}}(\pi_N)_{t_i}(\pi_{L_m})_{t_{j_m}}\ldots(\pi_{L_1})_{t_{j_1}}\tau_3'
\]
for some $\tau_1', \tau_2', \tau_3'$. Let $\tau'$ denote this reordered trace.
For brevity of notation, we write:
\[
    \tau' = \tau_1'(\pi_{N_k})_{t_k}\tau_2'\overrightarrow{(\pi_{R_J})}_{t_J}(\pi_{N_i})_{t_i}\overleftarrow{(\pi_{L_J})}_{t_J}\tau_3'
\]

The last step of this inductive step is to show that $\tau' \in T^\alpha_{k+1}$.
Each move places an $R$-path immediately before $(\pi_{N_i})_{t_i}$ or an $L$-path immediately after it, and the reordering permutes adjacent $R$-paths and $L$-paths, so $\tau'$ stays in $T$ by \cref{lem:block-pres}(b).

By the fact that the bijections $\forall\;t \in \tids. \occfn{\indAct^{\cup}}{\tau|_t} \leftrightarrow \occfn{\kAnc}{\tau|_t}$ are also order-preserving, we infer that the first $k$ occurrences of trace fragments $\pi \in [\![N]\!]$ must occur in the prefix of $\tau$ up to the occurrence of $(\pi_{N_i})_{t_i}$. That it, $\tau$ admitted the factorization
  \[
    \tau = \tau_{10}\,\tau_1\,\tau_{11}\,\tau_2\,\tau_{12}\,\cdots\,(\tau_k)\,\tau_{1k}\,(\pi_{N_i})_{t_i}\,\tau_3 
  \]
  where for any $ l \leq k$ there exists $t_l$ and $J_l \subseteq \tids \backslash \{t_l\}$ such that:
\[
\tau_{l} \in (\overrightarrow{\mathrm{\Pi}}_{t_j \in {J_l}}[\![\kMovR]\!]_{t_j})[\![\kAnc]\!]_{t_l}(\overleftarrow{\mathrm{\Pi}}_{t_j \in {J_l}}[\![\kMovL]\!]_{t_j})
\]
We show next that the first $k$ canonical groups of events have not been affected by the construction of $\tau'$.
The proof is by case analysis on whether there exists $l \leq k$, s.t. $J_l \cap J \neq \emptyset$.
That is, whether there exists at least one thread $t_j$ that contributes to both an early $\tau_l$ and also to the cooperative block corresponding to $(k+1)$-th occurrence of $\indAct$.
\paragraph{Case $\nexists\; l \leq k.\; J_l \cap J  \neq \emptyset$.}
Then all trace fragments $(\tau_l)$ occur in the prefix $\tau_1'(\pi_{N_k})_{t_k}\tau_2'$ of $\tau'$, since their actions were not actively involved during the rewritings that constructed $\tau'$. This concludes this case.
\paragraph{Case $\exists\; l \leq k.\; J_l \cap J  \neq \emptyset$.}
Let $t_\xi$ be some thread that is in both $J$ and $J_l$.
We prove by contradiction that the trace fragment $\tau_l$ in $\tau$ has not been affected by the construction.
We focus on the projection of the trace $\tau'$ onto $t_\xi$.
Suppose it is affected, and let $a$ be the first action in the path $\pi_{R_a}\,\pi_{L_a}$ within the earlier $\tau_l$ that occurs also in the path $\pi_{R_b}\,\pi_{L_b}$ contributing to the $(k+1)$-th cooperative block.
This implies that the suffix $\pi_{R_a}\,\pi_{L_a}$ and prefix of $\pi_{R_b}\,\pi_{L_b}$ overlap.
However this contradicts the non-self-overlap premise of $\alpha$.

It follows that $\tau'$ admits a factorization:
  \[
    \tau' = \tau_{10}\,\tau_1\,\tau_{11}\,\tau_2\,\tau_{12}\,\cdots\,(\tau_k)\,\tau_{1k}\,\tau_2'\overrightarrow{(\pi_{R_J})}_{t_J}(\pi_{N_i})_{t_i}\overleftarrow{(\pi_{L_J})}_{t_J}\tau_3'
  \]
  where for all $l \leq k$ it is the case that $\tau_l \in (\!|\llangle R[N]L \rrangle |\!)$.
  This concludes the proof that $\tau' \in T^\alpha_{k+1}$.

\paragraph{Step 2.} We prove that $T \refordinv T[r] = [\![\alpha]\!](T)$.
First, $T[r] \subseteq T$.
We use the following claim.

\emph{Claim.} Let $\tau \in T$, and let a thread $t_j$ execute a path $\pi_R\pi_L$ with $\pi_R \in [\![R]\!]$ and $\pi_L \in [\![L]\!]$ in $\tau$. Then an $N$-path of a thread $t_i \neq t_j$ occurs in $\tau$ between the last event of $(\pi_R)_{t_j}$ and the first event of $(\pi_L)_{t_j}$.
Indeed, $Q_{t_j}$ holds immediately after $(\pi_R)_{t_j}$, and $t_j$ executes no event before $(\pi_L)_{t_j}$.
If no action of $\bk(N)$ occurred in between, then by $\IStable(Q_{t_j}, \overline{\bk(N)})$ the guard $Q_{t_j}$ would still hold before the first label of $\pi_L$, which the premise $Q_{t_j} \Rightarrow \neg\pre((\kMovL)_{t_j})$ disables, a contradiction.
So an action of $\bk(N)$ occurs in between, executed by a thread other than $t_j$.
By $\bk(N) \overset{t_i}{\leftrightarrow} N$, it lies on an $N$-path, which executes without interruption since $T[N] = T$; this path contains no event of $t_j$, so it lies entirely in between.

Let $\tau \in T$ and $n = \#(\indAct^{\cup}, \tau)$.
Applying the construction of Step~1 for $k = 0, \ldots, n-1$ yields $\tau \tord \tau_n$ with $\tau_n \in T$, in which each counted anchor lies in a block of $(\!|r|\!)$ with the surrounding paths of the threads in its set $J$, and each step preserves the blocks formed before it.
The moves do not relocate anchors, nor change the order of the events of a thread relative to the anchors.
Let $t_j$ execute a completed path $\pi_R\pi_L$ in $\tau$.
By the claim, an anchor lies between $\pi_R$ and $\pi_L$; let the $(k+1)$-th anchor be the first one after the last event of $\pi_R$.
Then $t_j$ belongs to the set $J$ of step $k+1$: the last event of $\pi_R$ lies between the $k$-th and the $(k+1)$-th anchors, and $\pi_L$ starts after the $(k+1)$-th.
Hence $\pi_R\pi_L$ lies in the $(k+1)$-th block of $\tau_n$.
So $\tau_n$ realizes $r$, and $\tau_n \in T[r]$.

  This concludes our proof.
\end{proof}

% \begin{theorem}[Closed form of the quotient]
%   Let $\cobj$ be a concurrent object and let $\mathcal{A}$ be a collection of induction-reduction tuples that are covering and orthogonal for it.
%   Then, assuming an admissible linear extension $\prec_1$ of the precedence order on $\mathcal{A}$, the following holds
%   \[
%     [O]_{\prec_1} \quad\reford\quad (r_{m_1} + \cdots + r_{m_l})^*
%   \]
%   where each $r_{m_i}$ represents the reduction component of a maximal $\alpha_{m_i} \in Max \mathcal{A}$.
% \end{theorem}

\begin{lemma}[Merge soundness]\label{lem:merge-sound}
  Let $\mathcal{A}_\cobj$ be well-formed and orthogonal, let $\mathcal{C}_N = \{\alpha_k\}_{k \in K}$ with $\alpha_k = (\indAct^{\cup}_k, \mathrm{coop}(R_k \triangleright N \triangleleft L_k))$ be its cooperative IRSteps with anchor $N$, each derived by \ruleref{Coop}, and let $\alpha = \bigsqcup \mathcal{C}_N$ with pattern $r = \llangle \sum_k R_k [N] \sum_k L_k \rrangle$.
  Then $T \refordinv [\![\alpha]\!](T)$ for every $T \in \bigcap_{k} \RC_{\alpha_k}$ with $T[\sum_k R_k + N] = T$.
\end{lemma}
\begin{proof}
  The proof follows that of \ruleref{Coop}, with the following changes.
  Since $R_k \leq \sum_k R_k$, every $R_k$-path executes without interruption in $T$.
  The anchor occurrences are counted through the bijection premise of a fixed member, since all members share the anchor $N$.
  A surrounding path $\pi_R\pi_L$ of a thread $t_j$ belongs to the scope of exactly one member $\alpha_k$: distinct members are $\prec$-incomparable, so their scopes are orthogonal, and non-factoring excludes a common path.
  The set $J$ of step $k+1$ collects the threads whose path, for its own member $\alpha_k$, has the $R_k$-part ending between the $k$-th and the $(k+1)$-th anchors and the $L_k$-part starting after the $(k+1)$-th.
  Each such path is moved into position by the premises of its own member: the guards $Q^k_{t_j}$ and $Q'^k_{t_j}$, the stability premise, and the contextual movers of $\alpha_k$.
  These moves stay in $T$ by \cref{lem:block-pres}(b) applied to $\alpha_k$, since $T \in \RC_{\alpha_k}$ and $\widehat{\alpha_k} = \alpha$.
  The $R$-paths are then sorted by thread identifier: two paths of the same member swap by its premise $R_k \swaprel R_k$, and two paths of distinct members by well-formedness condition (iii), $R_k \swaprel R_l$; the $L$-paths are sorted likewise.
  The claim of Step~2 holds for each member with its own premises, so every surrounding path of every member joins the block of the first anchor that follows its $R_k$-part.
  Hence the construction yields, for every $\tau \in T$, a trace $\tau_n \in T[r]$ with $\tau \tord \tau_n$, and $T \refordinv T[r] = [\![\alpha]\!](T)$.
\end{proof}

\begin{theorem}[\cref{th:main}]
Let $\cobj$ be a concurrent object, $\mathcal{A}_\cobj$ a well-formed, covering, and orthogonal collection of sound IRSteps for $\cobj$, the cooperative ones derived by \ruleref{Coop}, and $\mathcal{A}_m$ its merged collection. Let $r_{1},\ldots,r_{m}$ be the restriction patterns of the $\prec$-maximal IRSteps in $\mathcal{A}_m$. Then, for any admissible linear extension $\prec_1$ of $\prec$ on $\mathcal{A}_m$, $Traces(\cobjnf) \reford Traces(\cobj)$, and every trace of $\cobjnf$ of a complete execution belongs to $(r_{1} + \cdots + r_{m})^*$, modulo invocations and responses.
\end{theorem}

\begin{proof}
\emph{Part 1: reduction.}
Let $\alpha_1;\ldots;\alpha_n$ be the enumeration of $\mathcal{A}_m$ given by $\prec_1$, with $T_0 = Traces(\cobj)$ and $T_i = [\![\alpha_i]\!](T_{i-1})$, so $T_{i-1} = Traces(\cobj) \cap \bigcap_{j < i} [\![\alpha_j]\!](Traces(\cobj))$.
Fix $i$ and a member $\alpha$ of $\alpha_i$.
For $j < i$, either $\alpha_j \prec \alpha_i = \widehat{\alpha}$, or $\alpha_j$ and $\alpha_i$ are $\prec$-incomparable.
In the latter case, every member of $\alpha_j$ is $\prec$-incomparable with $\alpha$, since the precedence order carries over to $\mathcal{A}_m$ and $\prec_1$ is admissible, so its pattern is orthogonal to that of $\alpha$.
Hence $\alpha_j \in \mathcal{B}_\alpha$ for every $j < i$, and $T_{i-1} \in \RC_\alpha$.

Next, $T_{i-1}$ realizes the precondition of $\alpha$, up to \cref{lem:free-anchor}.
If $\alpha$ is atomic, its anchor is the scope of an atomic predecessor, applied in $T_{i-1}$, or has a single global access and is handled by \cref{lem:free-anchor} (condition (ii)).
If $\alpha$ is cooperative, its anchor is the sum of the scopes of the atomic IRSteps in $C_\alpha$ (well-formedness condition (i)), which precede $\alpha_i$ and are applied in $T_{i-1}$, so every anchor path executes without interruption; its right-mover is the scope of an atomic predecessor, applied in $T_{i-1}$, or has a single global access and is handled by \cref{lem:free-anchor} (condition (ii)).

If $\alpha_i$ is atomic, or cooperative with a single member, Definition~\ref{def:irstep-sound} or \cref{lem:free-anchor} gives $T_{i-1} \refordinv T_i$.
Otherwise \cref{lem:merge-sound} gives it.
Transitivity of $\refordinv$ yields $Traces(\cobj) \refordinv T_n = Traces(\cobjnf)$.

\emph{Part 2: closed form.}
Let $\tau \in Traces(\cobjnf)$ be the trace of a complete execution.
Invocations and responses are never reordered and belong to no pattern, so we ignore them.
Call \emph{owners} the members of the maximal IRSteps of $\mathcal{A}_m$ and the atomic IRSteps in the sets $C_\alpha$, and \emph{blocks} the factors of $\tau$ in $(\!|r_1|\!) \cup \cdots \cup (\!|r_m|\!)$.
Note that the patterns of two distinct owners are orthogonal.
Two maximal IRSteps of $\mathcal{A}_\cobj$ are $\prec$-incomparable.
An atomic $\alpha_a \in C_\alpha$ has no successor other than cooperative IRSteps with $\alpha_a$ in their set $C$, and no predecessor that is an owner, so condition (iv) makes its pattern orthogonal to that of every other owner.

\emph{Every event of $\tau$ lies in a block.}
Since the execution is complete, every thread projection $\tau|_s$ is a sequence of complete paths of operations.
By covering, each of them decomposes into paths of the scope of a maximal IRStep, or of the anchor of a cooperative one.
A scope path of a maximal IRStep $\gamma$ lies in a block, since $\tau$ realizes $\redproj(\widehat{\gamma})$ and the scope of $\widehat{\gamma}$ contains that of $\gamma$.
By well-formedness condition (i), an anchor path is a scope path of some $\alpha_a \in C_\alpha$; since $\tau$ realizes $\redproj(\alpha_a)$, it lies in an $\alpha_a$-block, which coincides with it by the occurrence fact before \cref{lem:block-pres}.
So the anchor path executes without interruption, and it is a block of $\redproj(\widehat{\alpha})$ with $J = \emptyset$.

\emph{Two overlapping blocks are nested.}
Let $\varphi_1$ and $\varphi_2$ be blocks sharing an event of a thread $s$, and let $\sigma_1$ and $\sigma_2$ be the $s$-paths of $\varphi_1$ and $\varphi_2$, with owners $\gamma_1$ and $\gamma_2$.
If $\gamma_1 \neq \gamma_2$, their patterns are orthogonal, which contradicts the shared event.
So $\gamma_1 = \gamma_2 = \gamma$.
If $\gamma$ is atomic, then $\sigma_1 = \sigma_2$ by the occurrence fact.
For a maximal atomic $\gamma$, this gives $\varphi_1 = \sigma_1 = \sigma_2 = \varphi_2$.
Otherwise $\sigma_1$ is the anchor of both blocks, which belong to the patterns of maximal cooperative IRSteps with the same anchor (condition (iv)), hence to the same merged IRStep.
If $\gamma$ is cooperative, $\sigma_1$ and $\sigma_2$ are surrounding paths.
Non-self-overlap excludes a partial overlap, so one, say $\sigma_1$, is a factor of the other.
The $R$-part and the $L$-part of $\sigma_2$ are contiguous, and an anchor separates the two parts of $\sigma_1$, so the $R$-part of $\sigma_1$ ends where the $R$-part of $\sigma_2$ ends, and its $L$-part starts where that of $\sigma_2$ starts: otherwise $\varphi_1$, being contiguous, would contain a further event of $s$ next to a segment of $s$.
The anchor of $\varphi_1$ thus lies in the fragment between the two parts of $\sigma_2$, which consists of surrounding paths of $\varphi_2$ and its anchor; by condition (iv), it is the anchor of $\varphi_2$.
In both cases, the two blocks share their anchor.
A block with a given anchor consists of the anchor, the $R$-paths immediately before it, and the $L$-paths immediately after it, so of two such blocks one contains the other.

Hence the blocks that are maximal for inclusion are pairwise disjoint, and they cover $\tau$.
So $\tau$ is their concatenation, and $\tau \in (r_1 + \cdots + r_m)^*$.
\end{proof}
\newpage

%%% Local Variables:
%%% TeX-master: "paper"
%%% End:

\section{Veracity extensions for advanced commutativity}
\label{apx:veracity-extensions}

The existing implementation of Veracity~\cite{DBLP:journals/pacmpl/ChenFKP22} provided a 
good starting point, but had to be extended in several ways. In some cases this also involed extending the underlying commutativity solver Servois2~\cite{DBLP:conf/atva/ChenFNPBK23}.

\subsection{Programming Language}

\emph{Heap.}
Veracity had arrays but not heap objects, so we extended Veracity's language and commutativity verification to support the heap structures including linked-lists, two-dimensional arrays, and arrays of pointers to descriptors. This included heap-cell type declarations. Fragments of code using such heap structures can now have their commutativity verified by Veracity.

\emph{Past-value read.}
We added the concept of a ``past-value read'' statement (\texttt{T x $\in$ e}), which read some value a location \emph{may} have held, sound because it over-approximates the real read. 

\subsection{Assertion Language}

\emph{Left/right movers.}
Veracity supported \texttt{commute} blocks for (symmetric commutativity), but not left/right movers. 

\emph{Contextual commutativity.}
As discussed above, we added \texttt{commute\_right\_ctx} blocks for commutativity up to a context. 

\emph{ICAS.}
We also added guarded CASes (\texttt{ICAS}) which carry small invariants that are proved by the invariant check and assumed everywhere else. 

\emph{Reachability.} Invariants can include expressions using a reachability relation
\texttt{reach(x,y)}. 

\subsection{Analyses}

\emph{Thread-local facts.} These are associated with thread-local statements and include:
pointer differs from a cell still unpublished, a read of a
monotone field stays valid, a copy of a list-pointer global is never that
global's successor, and a field is never written after allocation keeps its value.

\emph{Read-only globals.} An analysis that detects which globals are never written, only read.

\emph{Liveness analysis.} A liveness analysis was added that ignores dead locals when comparing
execution orders, and an independence rule for reads that are immediately
tested. 

\vfill

% We added a \emph{guarded} environment, in which another thread performs
% exactly one shared write, replacing an arbitrary havoc of the globals. The
% interference-stability check $\{C\}\,a\,\{C\}$ uses only the part of the context
% that the coop's left movers can use. 

%, and a vacuity probe re-checks every proved triple against $\mathit{false}$ to catch unsatisfiable preconditions.

%IRSteps themselves gained atomic brackets anywhere in the $R$, $N$ or $L$ component. 

\pagebreak
%%%%%%%%%%%%%%%%%%%%%%%%%%%%%%%%%%%%%%%%%%%%%%%%%%%%%%%%
% Appendix from ConQuoer

\definecolor{okcolor}{HTML}{1a6b1a}
\definecolor{failcolor}{HTML}{8b1010}

\lstdefinelanguage{QCL}{
  morekeywords={tloc,bool,int,void,while,if,else,return,assume,new,NULL,CAS,true,false,atom,coop,ind,red,EPS},
  sensitive=true,
  morecomment=[l]{//},
  morecomment=[s]{/*}{*/},
}

\lstset{
  language=QCL,
  basicstyle=\ttfamily\small,
  breaklines=true,
  keepspaces=true,
  columns=fullflexible,
  frame=single,
  backgroundcolor=\color{gray!7},
  rulecolor=\color{gray!40},
  keywordstyle=\bfseries,
  commentstyle=\itshape\color{gray!60},
  xleftmargin=6pt,
  xrightmargin=6pt,
  aboveskip=6pt,
  belowskip=4pt,
  escapeinside={(*@}{@*)},
}

\newcolumntype{F}{>{\RaggedRight\ttfamily\small}p{9cm}}

\section{Results of applying \Tool{} to the benchmarks}
\label{apx:conquoer}

\end{document}